\documentclass[11pt]{article}
\usepackage[T1]{fontenc}
\usepackage[utf8]{inputenc}
\usepackage[margin=1in]{geometry}
\usepackage{amsmath,amssymb,amsthm,mathtools}
\usepackage{newtxtext,newtxmath}
\usepackage{microtype}
\usepackage{graphicx,booktabs,array}
\usepackage{tikz}
\usetikzlibrary{arrows.meta,calc}
\usepackage[round,authoryear]{natbib}
\usepackage[hidelinks]{hyperref}
\usepackage{aliascnt}
\usepackage[nameinlink,noabbrev]{cleveref}
\usepackage{enumitem}
\usepackage{caption}
\usepackage{placeins}
\setlist[enumerate]{label=(\roman*),leftmargin=*,itemsep=4pt,topsep=5pt}
\allowdisplaybreaks[2]
\numberwithin{equation}{section}
\newtheorem{theorem}{Theorem}[section]
\newaliascnt{proposition}{theorem}
\newtheorem{proposition}[proposition]{Proposition}
\aliascntresetthe{proposition}
\newaliascnt{lemma}{theorem}
\newtheorem{lemma}[lemma]{Lemma}
\aliascntresetthe{lemma}
\newaliascnt{corollary}{theorem}
\newtheorem{corollary}[corollary]{Corollary}
\aliascntresetthe{corollary}
\theoremstyle{definition}
\newaliascnt{definition}{theorem}
\newtheorem{definition}[definition]{Definition}
\aliascntresetthe{definition}
\newaliascnt{remark}{theorem}

\aliascntresetthe{remark}

\crefname{theorem}{Theorem}{Theorems}
\crefname{proposition}{Proposition}{Propositions}
\crefname{lemma}{Lemma}{Lemmas}
\crefname{corollary}{Corollary}{Corollaries}
\crefname{definition}{Definition}{Definitions}
\crefname{remark}{Remark}{Remarks}
\crefname{assumption}{Assumption}{Assumptions}
\crefname{section}{Section}{Sections}
\crefname{figure}{Figure}{Figures}
\newcommand{\R}{\mathbb R}
\newcommand{\Pp}{\mathbb P}
\newcommand{\Ee}{\mathbb E}
\newcommand{\Var}{\operatorname{Var}}

\newcommand{\dist}{\operatorname{dist}}
\newcommand{\argmax}{\operatorname*{arg\,max}}
\newcommand{\argmin}{\operatorname*{arg\,min}}
\newcommand{\ones}{\mathbf 1}
\newcommand{\ind}{\mathbf 1}
\newcommand{\bPhi}{\overline\Phi}
\newcommand{\mh}{\widehat m}
\newcommand{\emult}{\mathfrak m}
\newcommand{\Csim}{C_{\mathrm{sim}}}
\newcommand{\Cgap}{C_{\mathrm{gap}}}
\newcommand{\Ccond}{C_{\mathrm{cond}}}
\newcommand{\Chyb}{C_{\mathrm{hyb}}}
\newcommand{\Clsi}{C_{\mathrm{LSI}}}
\newcommand{\Czoom}{C_{\mathrm{Zoom}}}

\newcommand{\pto}{\xrightarrow{\Pp}}
\newcommand{\calK}{\mathcal K}
\hypersetup{pdftitle={Adapting to effective multiplicity in the winner's curse problem},pdfauthor={}}

\newcommand*\samethanks[1][\value{footnote}]{\footnotemark[#1]}

\title{Adapting to effective multiplicity in the winner's curse problem}
\author{Kaining Shi\thanks{Department of Statistics, University of Chicago}\and Rina Foygel Barber\samethanks}
\date{}

\begin{document}

\maketitle

\begin{abstract}
Consider a high-dimensional estimation problem, where given data $X=(X_1,\dots,X_d)$ with mean $\theta=(\theta_1,\dots,\theta_d)$, we identify the largest observation $X_J$, and aim to perform inference on the corresponding unknown mean $\theta_J$. The problem of `winner's curse' occurs when the same data is used for selecting the winner (the largest $X_j$) and then re-used for performing inference on its mean, which can lead to substantial selection bias. Simultaneous confidence intervals (such as a Bonferroni correction) ensure that inference on the winner is valid even after selection, but can be unnecessarily wide when only a few coordinates have appreciable chances of winning. Working in the setting of multivariate Gaussian data, we formalize this phenomenon by examining the `effective multiplicity' of the data, and propose the Cumulative-Gap confidence interval, which adapts to the effective multiplicity and returns a confidence interval that is no wider than needed when effective multiplicity is low. 
\end{abstract}

\section{Introduction}\label{sec:intro}
When multiple treatments, policies, subgroups, or prediction rules are compared through noisy estimates of their effectiveness, we are often particularly interested in performing inference on the unknown mean corresponding to the largest observed value, since in many problems this corresponds to the most favorable selection. For instance, when comparing multiple treatments, we may be interested in identifying the most effective treatment, and performing inference on its effectiveness. Inference for this selected alternative---the `winner'---must account for the noise that helped it win. This problem is commonly described as the `winner's curse', where, due to selection bias, a naive estimate of the winner's parameter is often an overestimate; see, for example, \citet{andrews2024} and \citet{fuentes2018}. 

Throughout most of this paper, we consider the independent unit-variance model $X\sim N(\theta,I_d)$, and write
\[
 J=J(X)=\argmax_{i\in[d]}X_i
\]
to denote the index of the winner, where $[d]=\{1,\ldots,d\}$. (Note that the winner $J$ is unique almost surely.) The target is the selected mean $\theta_J$. If each $i\in[d]$ corresponds to a particular treatment and $\theta_i$ represents the true effectiveness of the $i$th treatment, then selecting the apparent best treatment $J$, and performing inference on $\theta_J$, means that we are asking: what is the effectiveness of the selected treatment?

In this setting, a common approach is to use a Bonferroni correction, which protects against the possibility that any of the many noisy estimates is selected, and therefore pays for the full number of alternatives; this is because a Bonferroni correction is a form of simultaneous inference, where we construct simultaneously-valid confidence intervals for \emph{all} parameters $\theta_i$, $i\in[d]$, in order to be assured that our inference on $\theta_J$ is valid despite selection bias. This can be unnecessarily conservative when only a small group is realistically capable of winning---that is, a small number of treatments have high mean, while the remaining majority are extremely unlikely to be selected as the winner. In such cases, the relevant multiplicity is closer to the size of the competitive group than to the ambient dimension.

Our goal is to construct a confidence interval $C(X)$ for $\theta_J$ that adapts to the number of plausible winners. In particular, when the winner is overwhelmingly likely to belong to a fixed set of $k$ coordinates, we seek the precision of simultaneous inference over those $k$ coordinates, regardless of the ambient dimension $d$---we would like to pay the price of the `effective multiplicity' $k$, rather than the worst-case multiplicity $d$.

\subsection{Existing methods}\label{sec:existing}
In this section, we briefly describe some existing methods for inference on $\theta_J$, where $J=\argmax_i X_i$ is the winner. Each of these methods constructs a confidence interval $C(X)$ for $\theta_J$, with $1-\alpha$ coverage. Later on, we will compare our proposed approach to these methods empirically and theoretically. (In Section~\ref{sec:related} below, we will also discuss existing methods that perform inference on related targets.)

The first existing method is a simultaneous inference procedure, that operates by offering simultaneous coverage of each $\theta_i$ ($i\in[d]$), and consequently returns wide intervals when the ambient dimension $d$ is large.
\paragraph{Simultaneous inference \citep{sidak1967}.}
Let $\Phi$ denote the standard normal distribution function. For $m\geqslant1$ and $0<a<1$, define
\begin{equation}\label{eq:sim-radius}
 s_m(a)=\Phi^{-1}\left\{\frac{1+(1-a)^{1/m}}2\right\}.
\end{equation}
This is the exact simultaneous radius for $m$ independent standard normal errors---that is, for $Z\sim N(0,I_m)$, we have $\Pp\{\|Z\|_\infty\leqslant s_m(a)\}=1-a$. In particular, the confidence interval
\begin{equation}\label{eq:sim}
 \Csim(X)=X_J\pm s_d(\alpha)
\end{equation}
has coverage at least $1-\alpha$ for $\theta_J$, since $\Pp\{\max_i |X_i-\theta_i|\leqslant s_d(\alpha)\} = 1-\alpha$. 
(This construction is similar to the familiar Bonferroni interval, which instead uses a slightly wider radius $\Phi^{-1}(1-\alpha/(2d))$.)

\bigskip

The next two methods offer much more precise inference in settings where there is one clear winner, by leveraging conditional distributions.
\paragraph{Conditional selective inference \citep{lee2016}.}
Conditional on the event $J=j$ and on the non-winning observations $X_{-j} = (X_i)_{i\in[d]\setminus \{j\}}$, the conditional distribution of $X_J$ is given by the $N(\theta_j,1)$ distribution, restricted to the interval $[\max_{i\neq j}X_i, \infty)$---that is, a truncated Gaussian distribution. Inverting this truncated law gives a confidence interval for $\theta_J$, denoted by $\Ccond(X)$.
The resulting interval can be strongly affected by how close the winner is to the runner-up (i.e., the value $\max_{i\neq J}X_i$): if $X_J-\max_{i\neq J}X_i$ is very small, the interval may be arbitrarily wide, while if this gap is very large then the interval is substantially narrower than simultaneous inference.

\paragraph{Hybrid inference \citep{andrews2024}.}
The Hybrid method combines conditional selective inference with simultaneous inference. First, fixing some $\beta\in(0,\alpha)$, with probability $1-\beta$ it holds that $\max_i |X_i - \theta_i| \leqslant s_d(\beta)$. Next, the method constructs the conditional distribution of $X_J$, conditioning on the event that $J=j$ and on $X_{-j}$ (as in conditional selective inference) and additionally on the event $|X_j-\theta_j|\leqslant s_d(\beta)$. Inverting this conditional distribution, and taking a union bound over the two methods that have been combined, yields a confidence interval at level $1-\alpha$, denoted by $\Chyb(X)$. By construction, the resulting confidence interval can never be wider than $2s_d(\beta)$; and, if the gap $X_J-\max_{i\neq J}X_i$ is large, then the interval again may be substantially narrower than simultaneous inference.

\bigskip

The final two methods aim to be adaptive to scenarios where most values $\theta_i$ are unlikely to lead to a winner, and are thus closest in spirit to the aim of our work (i.e., the aim of adapting to effective multiplicity).

\paragraph{Locally simultaneous inference \citep{zrnic2024}.}
Locally simultaneous inference (LSI) first identifies coordinates that remain plausible selections in a neighborhood of the data and then applies simultaneous inference only to this candidate set. In the setting of standard Gaussian noise, the candidate set is
\[
 \widehat\Gamma_\nu(X)=\{i:X_i\geqslant X_J-4s_d(\nu)\},
\]
for some parameter $\nu\in(0,\alpha)$. The size of this set, $|\widehat\Gamma_\nu(X)|$, essentially determines the number of coordinates that might plausibly contain the winner, and the confidence interval is then given by \[\Clsi(X) = X_J \pm \min\big\{s_{|\widehat\Gamma_\nu(X)|}(\alpha-\nu), s_d(\alpha)\big\}.\]
Thus LSI can reduce the effective number of simultaneous comparisons when the data clearly rule out many coordinates.

\paragraph{Zoom test \citep{zrnic2025}.}
The Zoom test constructs simultaneous tests whose coordinatewise tolerances depend on candidate mean gaps and then inverts those tests to obtain an interval for the selected mean. Concretely, for any $\theta$, the method defines a tolerance region of the form $A(\theta) = \big[\theta_1 \pm r_1\big] \times\dots\times\big[\theta_d\pm r_d\big]$, where $r_i$ is a non-decreasing function of the suboptimality gap $\max_j \theta_j - \theta_i$ for the $i$th coordinate. Constructing $A(\theta)$ to contain $1-\alpha$ probability, and then inverting this region, leads to a confidence interval $\Czoom(X)$. Since coordinates with low values $\theta_i$ receive larger tolerances $r_i$, these coordinates therefore contribute less to the multiplicity correction.

\subsection{Adapting to effective multiplicity: a preview in the block-signal setting}\label{sec:em-intro}
When only $k$ coordinates have appreciable winning probabilities, the natural benchmark is the $k$-coordinate simultaneous width $2s_k(\alpha)$, regardless of the ambient dimension $d$. We seek confidence intervals that approach this benchmark as the remaining coordinates become increasingly separated from the leaders, while maintaining uniform coverage. (\Cref{sec:em-criteria} will formalize this goal.)

To illustrate the behavior of existing methods with respect to this goal, as well as to preview the adaptivity properties of our proposed Cumulative-Gap method, we consider a simple simulation. Consider a block-signal setting in which $k$ coordinates share the same non-negative mean, while the remaining coordinates have mean zero:
\[\theta = \big(\underbrace{c \cdot \Phi^{-1}(1-1/d), \dots, c \cdot \Phi^{-1}(1-1/d)}_{\textnormal{$k$ times}} ,\underbrace{ 0, \dots, 0}_{\textnormal{$d-k$ times}} \big).\]
To explain this scaling, if $c>1$ then this choice of $\theta$ corresponds to a setting where the winner will almost certainly lie within the first $k$ coordinates as $d\to \infty$, and so we would ideally like to pay a price of multiplicity $k$ rather than $d$.
We fix $d=5000$ and $\alpha=0.1$, take $k\in\{1,5\}$, and vary $c$ from $0$ to $7$. (See Section~\ref{sec:simulations} for details on the implementation of each of the methods.) 

\begin{figure}[tbp]
\centering
\includegraphics[width=\textwidth]{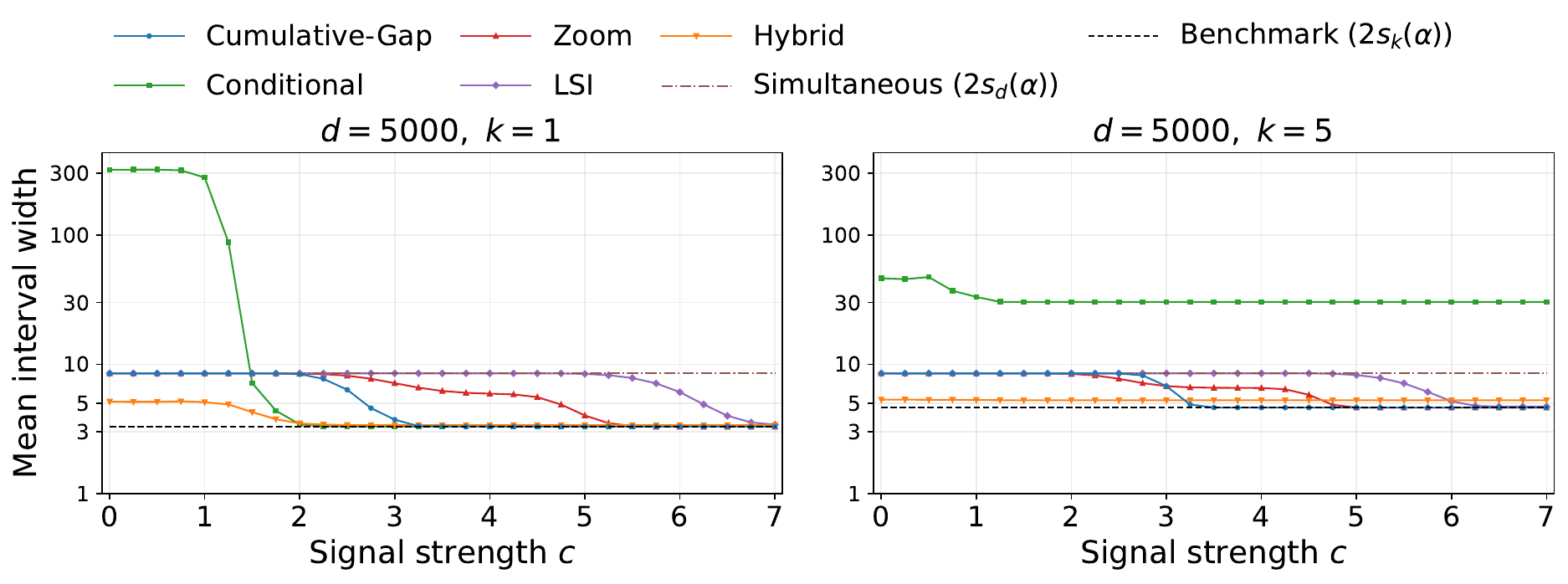}
\caption{Mean interval width under the block-signal setting described in \Cref{sec:em-intro}, with $d=5000$, $\alpha=0.1$, and $k\in\{1,5\}$, as the signal strength $c$ varies. Results are averaged over 300 replications. The $k$-coordinate benchmark has width $2s_k(\alpha)$. The vertical axis uses a logarithmic scale.}
\label{fig:width-comparison}
\end{figure}

Figure~\ref{fig:width-comparison} plots the empirical mean interval width for each method. For comparison, the figure also displays the $k$-coordinate benchmark $2s_k(\alpha)$; this is the confidence interval width that we might hope to achieve, if we are able to identify that the effective multiplicity of the problem is $k$ rather than $d$. In both panels, we see that the width of our Cumulative-Gap interval approaches the benchmark at substantially lower signal strengths $c$ than Zoom and LSI. In contrast, the widths of the conditional selective and Hybrid intervals decrease more rapidly once $c>1$ than our method when $k=1$, but fail to approach the benchmark even as $c\to\infty$ when $k=5$. (This is due to the fact that both of these methods are constructed to perform particularly well when there is a large gap $X_J-\max_{i\neq J}X_i$ between the winner and the runner-up, and thus are well suited for the $k=1$ setting specifically.) 

We will return to this simulation setting, and will compare the various methods in more detail, later on (see Section~\ref{sec:block-comparison} for a theoretical comparison, and Section~\ref{sec:simulations} for an empirical comparison).

\subsection{Our contributions}\label{sec:contributions}
In this work, we propose the Cumulative-Gap method, which constructs a confidence interval that directly targets effective multiplicity. The construction compares the observed winner with successively lower observations through cumulative gaps: the gap $X_J - \max_{i\neq J}X_i$ that compares the winner to the runner-up (2nd place), but also the gap that compares $X_J$ to the values in 3rd place, 4th place, etc. If the $m$th gap (the gap between $X_J$ and the $(m+1)$st place observation) is sufficiently large, this provides evidence that the winning probability is concentrated on a fixed set of at most $m$ coordinates. This allows us to form a data-dependent estimate $\mh(X)$ of the effective multiplicity, and then plug it directly into the simultaneous radius, reporting
\[
 [X_J-s_{\mh(X)}(\alpha),\ X_J+s_{\mh(X)}(\alpha)].
\]

\paragraph{Organization of paper.} After formally defining effective multiplicity in Section~\ref{sec:em-framework}, in Section~\ref{sec:independent} we show that, under independence, the Cumulative-Gap interval has uniform coverage, is pointwise no wider than the simultaneous inference interval, and provably offers adaptation to effective multiplicity. In \Cref{sec:general}, we then extend the construction to unequal marginal variance bounds and general Gaussian dependence---the main procedure there requires only marginal variance information and remains valid when the off-diagonal covariance structure is unknown. Technical proofs, and some additional results, are deferred to the Appendix.

\subsection{Additional related work}\label{sec:related}
In this work, we focus on the inference problem of providing a confidence interval for the target $\theta_J$, where $J=\argmax_i X_i$. As mentioned above, in the setting of comparing multiple treatments, this can be interpreted as selecting the treatment $J$ with best empirical results, and then performing inference on its effectiveness $\theta_J$. All of the related methods described above in Section~\ref{sec:existing} address the same inference problem.

In the selective inference literature, there are also many works that study related inference targets. For example, we may wish to perform inference on the index $\argmax_i\theta_i$, i.e., the problem of identifying the best treatment. Alternatively, we might be interested in inference on $\max_i\theta_i$, i.e., the maximum effectiveness across all treatments. These two inference targets are closely related to the problem studied in this paper: under independence, the Cumulative-Gap interval also provides a valid confidence interval for the population maximum, and the same estimate of effective multiplicity can be used to construct a confidence set for the population maximizing index (see \Cref{sec:discussion}). Works relating to these alternative inference targets include \citet[Section~5]{kim2025}, who study split-sample screening for minimum-value inference together with confidence sets for optimal indices, and \citet{zhang2024winners}, who construct confidence sets for population minimizing indices using cross-validation and exponential weighting.

Another line of work concerns inference after selection based on only part of the available information: that is, inference on $\theta_J$, where the selected index $J$ is chosen based on a subsampled or randomized version of the data $X$. This type of approach allows for more direct inference calculations for $\theta_J$. (For example, if each $X_i$ is a sample mean of many observations under treatment $i$, we can split the sample and produce two independent estimates $X_i^{(0)},X_i^{(1)}$; if we choose $J=\argmax_i X_i^{(0)}$, then $X_J^{(1)}$ provides an unbiased estimate of $\theta_J$, but loses power due to reduced sample size.) Examples of works in this area include \citet{garciarasines2023}, who study randomized splitting for Gaussian data, and \citet{leiner2025}, who develop data fission, which extends information splitting to a single observation. \citet{bakshi2026} use adaptive exponential randomization to select winners and perform inference conditional on the selection. These approaches perform inference on a somewhat different target than our work, since here we are specifically interested in $\theta_J$ for $J$ selected as the winner from the complete available data.

\section{Effective multiplicity and inferential goals}\label{sec:em-framework}

In this section, we formalize the goal of adapting to a small group of potential winners, and then compare our proposed Cumulative-Gap method against existing methods with respect to several criteria.

\subsection{Defining effective multiplicity}\label{sec:define-em}
We begin by defining a notion of effective multiplicity. At a high level, we aim to capture the following intuition: if the data $X$ is high dimensional, with $X\in\R^d$, but the `winner' is overwhelmingly likely to be found within a low-dimensional subvector of dimension $k$, then we can think of $k$ as the effective multiplicity of this problem.

To formalize this intuition, consider a random vector $X\sim N(\theta, I_d)$. For $0\leqslant t<1$, define the \emph{effective multiplicity} as
\begin{equation}\label{eq:em}
 \emult_t(\theta)
 =\min\bigl\{|S|:S\subseteq[d],\
 \Pp_\theta\{J\in S\}\geqslant1-t\bigr\}\textnormal{ where }J = \argmax_{i\in[d]}X_i,
\end{equation}
where $\Pp_\theta\{\dots\}$ denotes that probability is taken with respect to $X\sim N(\theta,I_d)$.
In other words, if $\emult_t(\theta)\leqslant k$, then some fixed set $S$ of at most $k$ coordinates, $|S|\leqslant k$, accounts for at least $1-t$ of the winning probability. (In the setting $X\sim N(\theta,I_d)$, the index $J=J(X)$ of the winner is unique almost surely since $X$ is continuously distributed, but more generally, to be fully precise we define $J(X)$ as breaking ties using the ordering of the indices---e.g., if $X_i=X_j$ are tied for the winner, we choose $J=\min\{i,j\}$.) 

\subsection{Three inferential goals}\label{sec:em-criteria}
We seek confidence intervals $C(X)$ satisfying three requirements. The first is \emph{uniform coverage}:
\begin{equation}\label{eqn:goal_valid}
 \Pp_\theta\{\theta_J\in C(X)\}\geqslant1-\alpha
 \qquad\text{for every }d\geqslant1\text{ and }\theta\in\R^d,
\end{equation}
where $X\sim N(\theta,I_d)$. In other words, the confidence interval needs to provide coverage at level $\geqslant 1-\alpha$ for $\theta_J$, uniformly over any $\theta\in\R^d$---we do not want to place any assumptions on $\theta$, and in particular, validity must hold whether the true effective multiplicity is high or low.

The second is \emph{pointwise improvement over simultaneous inference}:
\begin{equation}\label{eqn:goal_pointwise}
 C(x)\subseteq[x_{J(x)}-s_d(\alpha),\ x_{J(x)}+s_d(\alpha)]
 \qquad \text{for every } x\in\R^d.
\end{equation}
In other words, $C(X)$ must be contained in the simultaneous interval $\Csim(X)$. This is because we do not want to be subject to a trade-off, where improved performance for some values of $\theta$ (i.e., $\theta$ with low effective multiplicity, such as if $\theta_1 \gg \max_{i\geqslant 2}\theta_i$) comes at the cost of degraded performance for other scenarios.

The third requirement concerns adaptation to the number of coordinates that can plausibly win.
We require that $C(X)$ \emph{adapts to effective multiplicity}, meaning that for every fixed $k\geqslant1$,
\begin{equation}\label{eq:adapt-goal}
 \lim_{t\downarrow0}\ \sup_{d\geqslant k}\
 \Bigg\{\sup_{\substack{\theta\in\R^d\\ \emult_t(\theta)\leqslant k}}
 \Pp_\theta\!\big\{
 C(X)\nsubseteq[X_J-s_k(\alpha),\ X_J+s_k(\alpha)]\big\} \Bigg\}=0.
\end{equation}
The supremum is taken over all mean vectors $\theta$ with effective multiplicity bounded by $k$, at tolerance level $t$.
Thus, whenever the winning probability becomes concentrated on at most $k$ coordinates (i.e., as $t\to 0$), the interval should attain the $k$-coordinate simultaneous benchmark with probability tending to one. Note that the supremum over $d$ ensures that this adaptation holds uniformly over the ambient dimension.

\Cref{tab:method-comparison} compares our proposed Cumulative-Gap interval with the existing methods described in Section~\ref{sec:existing}: simultaneous inference \citep{sidak1967}, conditional selective inference \citep{lee2016}, Hybrid inference \citep{andrews2024}, locally simultaneous inference (LSI) \citep{zrnic2024}, and the Zoom test \citep{zrnic2025}. We evaluate these methods according to the three inferential goals above: uniform coverage, pointwise improvement over simultaneous inference, and effective-multiplicity adaptation as defined in \eqref{eq:adapt-goal}.

All methods have uniform coverage. LSI and Zoom also satisfy pointwise improvement over simultaneous inference, while conditional selective inference and Hybrid inference do not (for conditional selective inference, this is visible in the results of Figure~\ref{fig:width-comparison}; for Hybrid inference, we can see this in the construction of the method as described in Section~\ref{sec:existing}, where the interval cannot be wider than $2s_d(\beta)$, but since $\beta<\alpha$ this is wider than the simultaneous interval at coverage level $1-\alpha$).

\begin{center}
\begin{minipage}{0.96\linewidth}
\centering
\renewcommand{\arraystretch}{1.17}
\setlength{\tabcolsep}{5pt}
\begin{tabular}{@{}lccc@{}}
\toprule
Method & Uniform coverage~\eqref{eqn:goal_valid} & \begin{tabular}{@{}c@{}}Pointwise improvement over\\ simultaneous inference~\eqref{eqn:goal_pointwise}\end{tabular} & \begin{tabular}{@{}c@{}}Adaptation to\\effective multiplicity~\eqref{eq:adapt-goal}\end{tabular} \\
\midrule
\textbf{Cumulative-Gap} & $\checkmark$ & $\checkmark$ & $\checkmark$ \\
\midrule
Simultaneous & $\checkmark$ & $\checkmark$ & $\times$ \\
Conditional & $\checkmark$ & $\times$ & $\times$ \\
Hybrid & $\checkmark$ & $\times$ & $\times$ \\
LSI & $\checkmark$ & $\checkmark$ & $\times$ \\
Zoom & $\checkmark$ & $\checkmark$ & $\times$ \\
\bottomrule
\end{tabular}
\captionof{table}{Comparison under the independent Gaussian model. A checkmark ($\checkmark$) denotes satisfaction of the corresponding requirement in \Cref{sec:em-criteria}; a cross ($\times$) indicates that the requirement may fail in general.}
\label{tab:method-comparison}
\end{minipage}
\end{center}

Notably, only the Cumulative-Gap interval achieves adaptation to effective multiplicity, in the sense of~\eqref{eq:adapt-goal}. To see why this is the case, we next turn to a specific example, which illustrates the potential failure of adaptation for the other methods.

\subsection{A theoretical comparison in the block-signal setting}\label{sec:block-comparison}
To illustrate the performance of the various methods in terms of adaptation to effective multiplicity, we return to the block-signal setting, which we previewed empirically in Section~\ref{sec:em-intro}.

We fix $k\geqslant1$ and consider the block-signal model
\begin{align}\label{eq:block}
\theta_{c,d} = \big(\underbrace{c \cdot \Phi^{-1}(1-1/d), \dots, c \cdot \Phi^{-1}(1-1/d)}_{\textnormal{$k$ times}} ,\underbrace{ 0, \dots, 0}_{\textnormal{$d-k$ times}} \big),
\end{align}
as before.
For any fixed $0\leqslant c<1$, the winner belongs to the null block with probability tending to one as $d\to\infty$ (while $k$ and $c$ are fixed). By symmetry, $\emult_t(\theta_{c,d})/d\to1-t$ for every fixed $t\in(0,1)$, and so the effective multiplicity is proportional to $d$.

In contrast, for any fixed $c>1$, all signal observations exceed all null observations with probability tending to one as $d\to\infty$. Consequently, the winner lies in the signal block with probability tending to one, and $\emult_t(\theta_{c,d})=k$ eventually for every fixed $t\in(0,1/k)$.
Consequently, for adaptation to effective multiplicity~\eqref{eq:adapt-goal} to hold, we need a confidence interval that satisfies
\begin{equation}\label{eqn:adapt_goal_block_example}\lim_{d\to\infty} \Pp_{\theta_{c,d}}\left\{C(X) \subseteq [X_J - s_k(\alpha), X_J+ s_k(\alpha)]\right\}= 1\textnormal{ for any $c>1$}.\end{equation}

For any $c>1$, the Cumulative-Gap interval is contained in $[X_J-s_k(\alpha), X_J+s_k(\alpha)]$ with probability tending to one as $d\to\infty$ (this follows as a consequence of Theorem~\ref{thm:identity}, which establishes that Cumulative-Gap satisfies adaptation to effective multiplicity~\eqref{eq:adapt-goal}).

The other procedures have different limitations in this block-signal setting, which we can summarize as follows:
\begin{itemize}
    \item Simultaneous inference does not adapt to effective multiplicity, by construction; its width is always equal to $2s_d(\alpha)$.
    
     \item For conditional selective inference, which is designed specifically to be effective in the setting $k=1$ (i.e., when the first gap $X_{(1)}-X_{(2)}$ is large),
     \begin{itemize}
         \item For $k\geqslant 2$, the confidence interval may be arbitrarily wide (i.e.,~\eqref{eqn:adapt_goal_block_example} fails entirely).
         \item If $k=1$, then the confidence interval endpoints do converge to $X_J\pm s_1(\alpha)$, but exact containment fails for every finite $d>1$ (i.e.,~\eqref{eqn:adapt_goal_block_example} is only satisfied in a weaker sense).
     \end{itemize}
     
    \item Similarly, for Hybrid inference, which is also designed specifically to be effective in the setting $k=1$,
    \begin{itemize}
         \item For $k\geqslant 2$, the confidence interval may be arbitrarily wide (i.e.,~\eqref{eqn:adapt_goal_block_example} fails entirely).
         \item If $k=1$, then the radius of the confidence interval converges to $s_1(\frac{\alpha-\beta}{1-\beta})>s_1(\alpha)$ (i.e.,~\eqref{eqn:adapt_goal_block_example} is only satisfied in a weaker sense).
     \end{itemize}

    \item For LSI, 
    \begin{itemize}
        \item For $1<c<5$, the radius of the confidence interval diverges (i.e.,~\eqref{eqn:adapt_goal_block_example} fails entirely).
        \item In contrast, if $c>5$, then the radius of the confidence interval converges to $s_k(\alpha-\nu)>s_k(\alpha)$ (i.e.,~\eqref{eqn:adapt_goal_block_example} is only satisfied in a weaker sense).
    \end{itemize}

    \item Similarly, for Zoom inference, 
    \begin{itemize}
        \item For $1<c<\sqrt{17}$, the confidence interval may be arbitrarily wide with nonvanishing probability (i.e.,~\eqref{eqn:adapt_goal_block_example} fails entirely). 
        \item In contrast, if $c>\sqrt{17}$, then for any $\varepsilon>0$, the interval is contained in $X_J \pm (s_k(\alpha) + \varepsilon)$ with probability tending to $1$ (i.e.,~\eqref{eqn:adapt_goal_block_example} is only satisfied in a weaker sense).
    \end{itemize}
    \end{itemize}
Formal statements and proofs of these findings are given in \Cref{app:comparison}.

\section{Cumulative-Gap inference under independence}\label{sec:independent}
We are now ready to define the Cumulative-Gap method, for the setting of independent Gaussian noise, $X\sim N(\theta,I_d)$. 
Write $X_{(1)}\geqslant\cdots\geqslant X_{(d)}$ to denote the order statistics of $X = (X_1,\dots,X_d)$, and define
\begin{equation}\label{eq:ind-gap}
 \mathsf{Gap}_m(X)=\frac{X_{(1)}-X_{(m+1)}}{\sqrt2},\qquad 1\leqslant m<d.
\end{equation}
(Here the denominator provides normalization, as $\sqrt{2}$ is the standard deviation of a pairwise contrast $X_i-X_j$.) This `cumulative gap' $\mathsf{Gap}_m(X)$ compares the winner, $X_J$, with the first observation beyond its $m-1$ closest competitors; a large value of $\mathsf{Gap}_m(X)$ suggests that the coordinates \emph{not} among the top $m$ observed values lie far below the winner, but the leading $m$ observations may still be close to one another.

Next, we select thresholds $0\leqslant b_1\leqslant b_2\leqslant\dots$, which are chosen so that the event \(\mathsf{Gap}_m(X)\geqslant b_m\) is unlikely when effective multiplicity is greater than $m$ (we will give details below). Thus, \(\mathsf{Gap}_m(X)\geqslant b_m\) provides evidence that the effective multiplicity is at most \(m\), and allows us to use $s_m(\alpha)$ to determine the width of our confidence interval: specifically, we define
\begin{equation}\label{eq:stop}
 \mh(X)=\min\bigl(\{m<d:\mathsf{Gap}_m(X)\geqslant b_m\}\cup\{d\}\bigr)
\end{equation}
as an estimate of the effective multiplicity, and return the confidence interval
\begin{equation}\label{eq:ind-ci}
 \Cgap(X)=X_J\pm s_{\mh(X)}(\alpha).
\end{equation}
Note that when every gap test fails (i.e., $\mathsf{Gap}_m(X)<b_m$ for each $m=1,\dots,d-1$), then $\mh(X)=d$ and so our method simply returns the simultaneous interval $X_J\pm s_d(\alpha)$.

\subsection{Choosing the thresholds}\label{sec:ind-threshold-choice}
As described above, the construction of the Cumulative-Gap confidence interval requires choosing thresholds, $(b_m)_{m \geqslant 1}$, that determine the width of the interval that is returned. Here we discuss how these thresholds are chosen (with all technical details deferred to the appendix). 

Our goal is to select the thresholds in such a way that $\mh(X)$ will provide an \emph{upper confidence bound} on the true effective multiplicity---that is, if we compute $\mh(X)=m$, then we are confident that the true effective multiplicity of $\theta$ is indeed $\leqslant m$. To make this precise, though, we need to specify what we mean by ``effective multiplicity'' (that is, if we express the statement that ``the effective multiplicity of $\theta$ is $\leqslant m$'' via the inequality $\emult_t(\theta)\leqslant m$, we need to specify a value $t$).

Concretely, for $\alpha\in(0,\frac12]$, we fix any strictly decreasing sequence $\sqrt{1-\alpha}-(1-\alpha)= u_1>u_2>\dots>0$, and writing $\mathbf{u}=(u_1,u_2,\dots)$, we define
\[
 \emult_{\mathbf{u}}(\theta)=\min\{m\geqslant1:\emult_{u_m}(\theta)\leqslant m\}.
\]
We then construct $b_1,b_2,\dots$ to satisfy the property
\begin{equation}\label{eqn:b_m_satisfies__setup_for_theorem}
\Pp_\theta\{\mh(X)<m\}\leqslant\sqrt{1-\alpha}-(1-\alpha)-u_m\textnormal{ \ for all $d\geqslant m\geqslant1$ and $\theta\in\R^d$ with $\emult_{\mathbf{u}}(\theta)=m$}.
\end{equation} 
A precise construction of these thresholds $b_1,b_2,\dots$ is provided in Appendix~\ref{app:boundary-choice}. 

\begin{figure}[t]
\centering
\includegraphics[width=\textwidth]{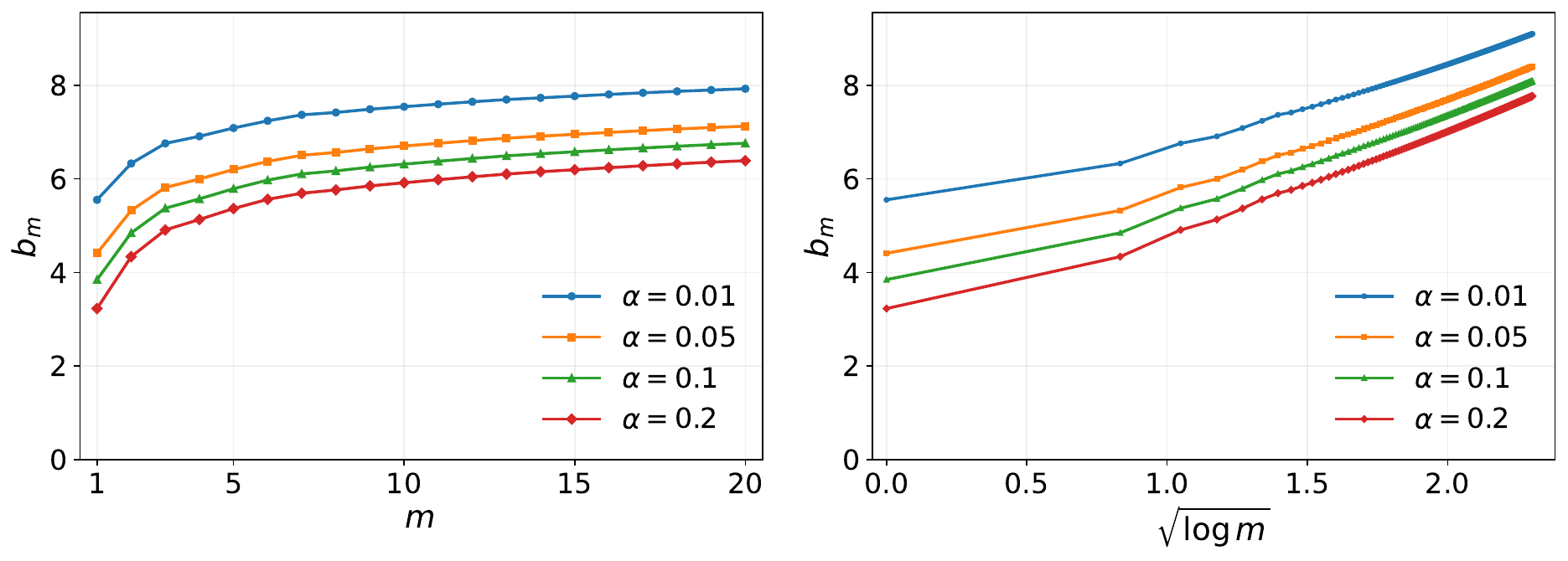}
\caption{Thresholds $b_m$ across a range of values of $m$ (in the setting of independent noise), for four choices of $\alpha$. The figure on the left plots $b_m$ versus $m$ for $m=1,\dots,20$, while the figure on the right plots $b_m$ versus $\sqrt{\log m}$ for $m=1,\dots,200$ to verify the asymptotic scaling $b_m\asymp \sqrt{\log m}$.}
\label{fig:ind-thresholds}
\end{figure}

Here, we remark on several important properties of these thresholds.
First, note that the thresholds depend only on $\alpha$ and on the choice of the sequence $\mathbf{u}$ (in particular, the $b_m$'s do not depend on $d$).
Figure~\ref{fig:ind-thresholds} illustrates the values of $b_m$, for several different choices of $\alpha$ (choosing the sequence $\mathbf{u}$ as $u_m=\frac{\sqrt{1-\alpha}-(1-\alpha)}{\sqrt{m}}$); for example, at $\alpha=0.1$, we have $b_1\approx3.85$ and $b_{20}\approx6.76$.
Moreover, for this choice of $\mathbf{u}$, the thresholds satisfy $b_m\asymp\sqrt{\log m}$, as illustrated in the figure. 
This scaling is optimal in the sense that $b_m=\Omega(\sqrt{\log m})$ is necessary to bound the probability of the event $\mh(X)<\emult_t(\theta)$, uniformly away from one over all $d$ and $\theta$, for any fixed $t\in(0,\frac{1}{2})$ (see Proposition~\ref{prop:bm_scaling_optimal}).

\subsection{Theoretical guarantee}

Our first main result establishes that the Cumulative-Gap confidence interval satisfies the desired inference properties, in this setting of independent noise.
\begin{theorem}\label{thm:identity}
Fix any $\alpha\in(0,\frac{1}{2}]$ and any sequence of thresholds $0\leqslant b_1\leqslant b_2\leqslant\dots$.
Then the confidence interval $\Cgap(X)$ constructed in \eqref{eq:ind-ci} has the following properties.
\begin{enumerate}
\item \emph{Uniform coverage:} 
Suppose the thresholds $b_1,b_2,\dots$ satisfy~\eqref{eqn:b_m_satisfies__setup_for_theorem}.
For every $d\geqslant1$ and $\theta\in\R^d$,
\[
 \Pp_\theta\{\theta_J\in\Cgap(X)\}\geqslant1-\alpha.
\]
\item \emph{Pointwise improvement over simultaneous inference:} For every $d\geqslant1$ and every $x\in\R^d$,
\[
 \Cgap(x)\subseteq \Csim(x) = [x_{J(x)}-s_d(\alpha),\ x_{J(x)}+s_d(\alpha)].
\]
\item \emph{Adaptation to effective multiplicity:} For every $d>k\geqslant1$ and every $t\in(0,1)$,
\begin{equation}\label{eq:ind-adapt}
\textnormal{For all $\theta\in\R^d$ with $\emult_t(\theta)\leqslant k$,}\;\ \Pp_\theta\{\mh(X)>k\}
 \leqslant\Phi\{\Phi^{-1}(t)+b_k\sqrt{2k}\}.
\end{equation}
Consequently, for any fixed $k\geqslant1$, we have
\[
 \lim_{t\downarrow0}\ \sup_{d\geqslant k}\
 \Bigg\{\sup_{\substack{\theta\in\R^d\\ \emult_t(\theta)\leqslant k}}
 \Pp_\theta\!\left\{
 \Cgap(X)\nsubseteq[X_J-s_k(\alpha),\ X_J+s_k(\alpha)]\right\}
 \Bigg\}
 \leqslant \lim_{t\downarrow 0} \Phi\{\Phi^{-1}(t)+b_k\sqrt{2k}\} =0,
\]
i.e., the Cumulative-Gap method adapts to effective multiplicity as defined in~\eqref{eq:adapt-goal}.
\end{enumerate}
\end{theorem}
\noindent The three parts of this theorem verify that the Cumulative-Gap method satisfies all three of our inferential goals, as described in Section~\ref{sec:em-criteria} and summarized in Table~\ref{tab:method-comparison}.

\section{Unequal variance bounds and unknown covariance}\label{sec:general}
We now extend the Cumulative-Gap method to the setting of general Gaussian noise. Let
\[
 X\sim N(\theta,\Sigma),\]
 for a mean vector $\theta\in\R^d$ and covariance $\Sigma\in\R^{d\times d}$. We will assume that, for some fixed value $\kappa\geqslant 1$, it holds that
 \begin{equation}\label{eqn:assume_sigmas}\Sigma_{ii}\leqslant\sigma_i^2\ \ \forall \ i\in[d], \quad \frac{\max_i \sigma_i}{\min_i \sigma_i}\leqslant \kappa,
\end{equation}
for some values $\sigma_1,\dots,\sigma_d>0$. In particular, these bounds $\sigma_i^2$ on the marginal variances $\Sigma_{ii}$ are assumed to be known (as is the ratio bound $\kappa$), as these quantities will be used in the construction of the confidence interval.

As before, our goal is to perform inference on $\theta_J$, where  $J=\argmax_{i\in[d]}X_i$. We write $\emult_t(\theta,\Sigma)$ for the effective multiplicity:
\[\emult_t(\theta,\Sigma) = \min\bigl\{|S|:S\subseteq[d],\
 \Pp_{\theta,\Sigma}\{J\in S\}\geqslant1-t\bigr\}\textnormal{ where }J = \argmax_{i\in[d]}X_i,\]
 where $\Pp_{\theta,\Sigma}\{\dots\}$ denotes that probability is taken with respect to $X\sim N(\theta,\Sigma)$.

As in \Cref{sec:independent}, we use cumulative gaps to identify a small group of plausible winners. Under \eqref{eqn:assume_sigmas},
\[
 \Var(X_i-X_j)\leqslant(\sigma_i+\sigma_j)^2.
\]
We normalize each gap by an upper bound on its standard deviation: for $1\leqslant m<d$, define
\begin{equation}\label{eq:general-gap}
 \mathsf{Gap}_m(x)=\text{the $m$th smallest value in }
 \left\{\frac{x_{J(x)}-x_i}{\sigma_{J(x)}+\sigma_i}:i\ne J(x)\right\}.
\end{equation}
The winner is still determined by the original observations. When $\sigma_i=\sigma$ for all $i\in[d]$, this reduces to $\mathsf{Gap}_m(X)=(X_{(1)}-X_{(m+1)})/(2\sigma)$.

We are now ready to construct the Cumulative-Gap confidence interval for this more general setting. Fix $\alpha\in(0,\frac12]$ and a sequence of thresholds $0\leqslant b_1\leqslant b_2\leqslant\dots$.
Using these thresholds and the gaps \eqref{eq:general-gap}, we define $\mh(X)$ as
 \[\mh(X)=\min\bigl(\{m<d:\mathsf{Gap}_m(X)\geqslant b_m\}\cup\{d\}\bigr)\]
(exactly as in \eqref{eq:stop}), and report
\begin{equation}\label{eq:general-ci}
 \Cgap(X)=[X_J-\sigma_Js_{\mh(X)}(\alpha),\ X_J+\sigma_Js_{\mh(X)}(\alpha)].
\end{equation}
The corresponding simultaneous interval is
\begin{equation}\label{eq:general-sim}
 \Csim(X)=[X_J-\sigma_Js_d(\alpha),\ X_J+\sigma_Js_d(\alpha)],
\end{equation}
which has coverage at least $1-\alpha$ under arbitrary Gaussian dependence \citep{sidak1967}.

\subsection{Choosing the thresholds}\label{sec:general-threshold-choice}
As in Section~\ref{sec:ind-threshold-choice}, we need to choose the thresholds so that $\mh(X)$ provides an upper confidence bound on the effective multiplicity. This construction is similar to the earlier definitions in Section~\ref{sec:ind-threshold-choice}, but somewhat more technical due to the complexities introduced by the unknown covariance.

Concretely, for any $\alpha\in(0,\frac12]$ and $\kappa\geqslant 1$, we write $\bPhi=1-\Phi$ and define
\begin{equation}\label{eq:define_Em}
 E_m=\min\left\{(m+1)\bPhi(s_m(\alpha)),\;
 -\frac12\log(1-\alpha)+\left(1+\frac12\log(1-\alpha)\right)
       \{\bPhi(s_m(\alpha))-\bPhi(\kappa s_m(\alpha))\}\right\}
\end{equation}
for each $m\geqslant 2$. 
We then fix any sequence $\mathbf{u}=(u_1,u_2,\dots)$ satisfying
\begin{equation}\label{eq:general-calibration}
 \min\left\{\alpha-E_2,\frac{\sqrt{1-\alpha}-(1-\alpha)}{2}\right\}= u_1>u_2>\dots>0,
\end{equation}
and let
\[
 \emult_{\mathbf{u}}(\theta,\Sigma)=\min\{m\geqslant1:\emult_{u_m}(\theta,\Sigma)\leqslant m\}.
\]
We then construct $b_1,b_2,\dots$ to satisfy the following property: fixing $\alpha$ and $\kappa$, we require that
\begin{multline}\label{eqn:b_m_satisfies__setup_for_theorem__general_Sigma}
 \textnormal{For all $d\geqslant m\geqslant 2$ and $\sigma_1,\dots,\sigma_d>0$, for all $\theta\in\R^d$ and positive semidefinite $\Sigma\in\R^{d \times d}$ satisfying~\eqref{eqn:assume_sigmas},}\\\textnormal{if $\emult_{\mathbf{u}}(\theta,\Sigma)=m$ then }\Pp_{\theta,\Sigma}\{\mh(X)<m\}\leqslant\alpha-E_m-u_m.
\end{multline}
A precise construction of such thresholds $b_1,b_2,\dots$ is provided in Appendix~\ref{app:general-thresholds}.

\begin{figure}[t]
\centering
\includegraphics[width=\textwidth]{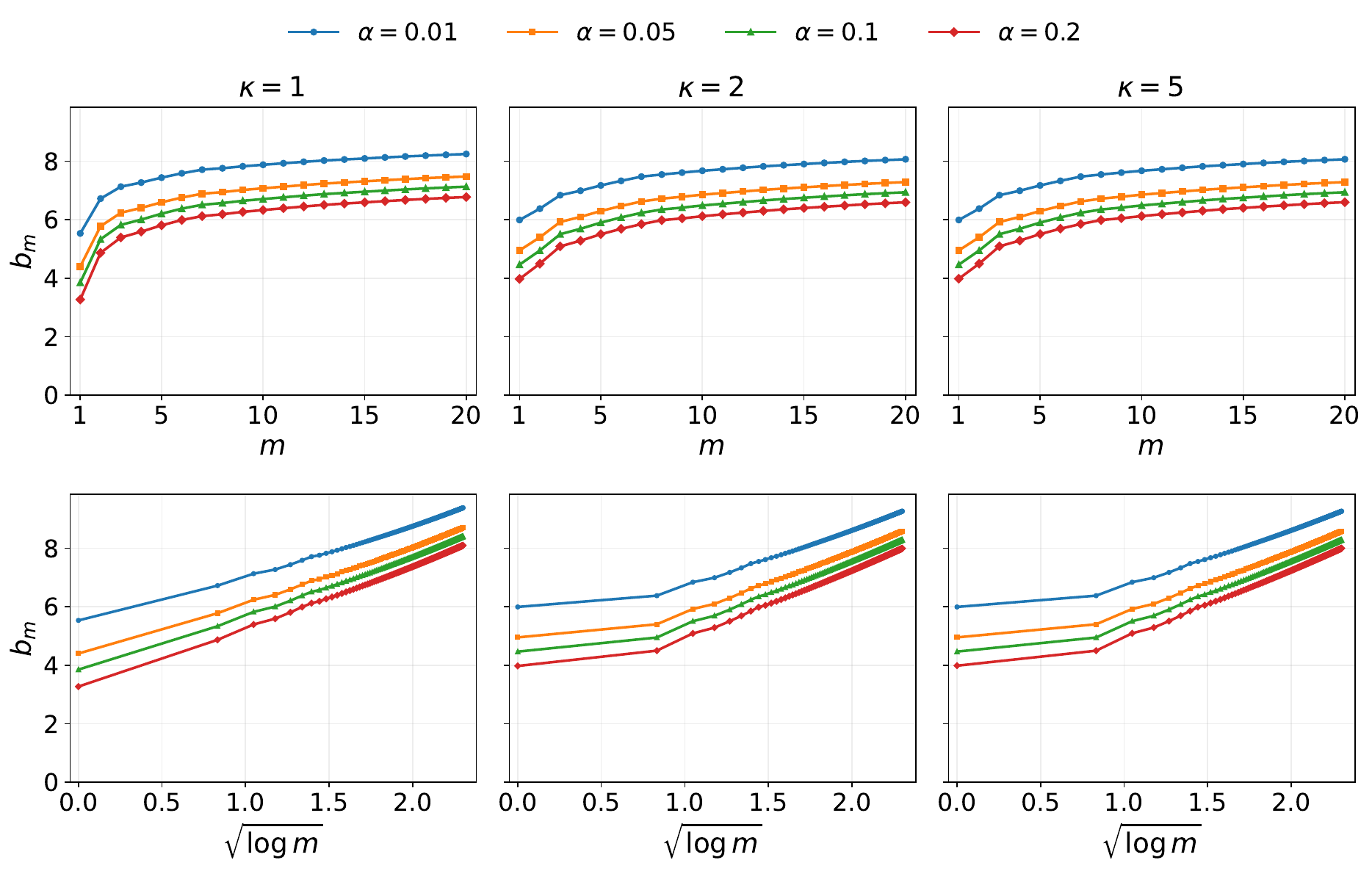}
\caption{Thresholds $b_m$ under general Gaussian covariance, for four choices of $\alpha$ and three choices of $\kappa$. The top row plots $b_m$ versus $m$ for $m=1,\dots,20$, while the bottom row plots $b_m$ versus $\sqrt{\log m}$ for $m=1,\dots,200$ to verify the asymptotic scaling $b_m\asymp\sqrt{\log m}$.}
\label{fig:general-thresholds}
\end{figure}

The thresholds $b_m$ depend only on $\alpha$, $\kappa$, and the choice of the sequence $\mathbf{u}$ (in particular, the $b_m$'s do not depend on $d$ or on the $\sigma_i$'s). Figure~\ref{fig:general-thresholds} illustrates the values of $b_m$ for the same four choices of $\alpha$ as before and for $\kappa\in\{1,2,5\}$ (with $u_m=\min\{\alpha-E_2,\frac{\sqrt{1-\alpha}-(1-\alpha)}{2}\}/\sqrt{m}$). Moreover, for this choice of $\mathbf{u}$, the thresholds satisfy $b_m\asymp\sqrt{\log m}$, as illustrated in Figure~\ref{fig:general-thresholds}. (This scaling is optimal in the same sense as in Section~\ref{sec:ind-threshold-choice}.)

\subsection{Theoretical guarantee}
We next present a theoretical guarantee for the general covariance setting. We will see that the Cumulative-Gap method satisfies the same three desired properties as before: uniform coverage, pointwise improvement over simultaneous inference, and adaptation to effective multiplicity. However, for this last property to hold, we will need one additional condition on the covariance: for any fixed $d\geqslant 1$, $\kappa\geqslant 1$, $\rho>0$ and $\sigma=(\sigma_1,\cdots,\sigma_d)\in(0,\infty)^d$, we define the set
\begin{align}\label{eq:contrast-lower}
    \calK(\kappa,\rho; \sigma)= \left\{\Sigma\in\R^{d\times d} : \text{\eqref{eqn:assume_sigmas} holds},\; \Sigma\succeq 0,\; a^\top\Sigma a\geqslant\rho\sum_{i=1}^d\sigma_i^2a_i^2
 \;\;\text{for every }a\in\R^d\text{ with }\ones^\top a=0\right\}.
\end{align}
 This condition prevents degenerate variance on contrasts (i.e., on the random variable $a^\top X$ for any vector $a\neq 0$ with $\ones^\top a=0$).

\begin{theorem}\label{thm:general}
Fix any $\alpha\in(0,\frac12]$ and $\kappa\geqslant 1$, and any sequence of thresholds $0\leqslant b_1\leqslant b_2\leqslant\dots$. 
Then the confidence interval $\Cgap(X)$ constructed in \eqref{eq:general-ci} has the following properties:
\begin{enumerate}
\item \emph{Uniform coverage:} Suppose the thresholds $b_1,b_2,\dots$ satisfy~\eqref{eqn:b_m_satisfies__setup_for_theorem__general_Sigma}. For every $d\geqslant 1$ and $\theta\in\R^d$, for every $\sigma_1,\dots,\sigma_d>0$ and  positive semidefinite $\Sigma\in\R^{d\times d}$ for which~\eqref{eqn:assume_sigmas} holds,
\[
 \Pp_{\theta,\Sigma}\{\theta_J\in\Cgap(X)\}\geqslant1-\alpha.
\]
\item \emph{Pointwise improvement over simultaneous inference:} For every $d\geqslant1$, every $\sigma_1,\dots,\sigma_d>0$, and every $x\in\R^d$,
\[
 \Cgap(x)\subseteq\Csim(x).
\]
\item \emph{Adaptation to effective multiplicity:} For every $d>k\geqslant1$ and every $t\in(0,1)$, for any $\rho>0$:
\begin{multline*}
\textnormal{For all $\theta\in\R^d$, $\sigma\in(0,\infty)^d$ and $\Sigma\in\calK(\kappa,\rho;\sigma)$,} 
\\\textnormal{if $\emult_t(\theta,\Sigma)\leqslant k$, then} \;\ \Pp_{\theta,\Sigma}\{\mh(X)>k\}
 \leqslant\Phi\{\Phi^{-1}(t)+2\kappa b_k\sqrt{k/\rho}\}.
\end{multline*}
Consequently, for any fixed $k\geqslant1$ and $\rho>0$, we have
\begin{multline*}
 \lim_{t\downarrow0}\ \sup_{d\geqslant k}\
 \Bigg\{\sup_{\substack{\theta\in\R^d,\; \sigma\in(0,\infty)^d\\ \Sigma\in\calK(\kappa,\rho;\sigma),\;\emult_t(\theta,\Sigma)\leqslant k}}
 \Pp_{\theta,\Sigma}\!\left\{
 \Cgap(X)\nsubseteq[X_J-\sigma_Js_k(\alpha),\ X_J+\sigma_Js_k(\alpha)]\right\}
 \Bigg\} \\
 \leqslant \lim_{t\downarrow 0} \Phi\{\Phi^{-1}(t)+2\kappa b_k\sqrt{k/\rho}\} =0,
\end{multline*}
i.e., the Cumulative-Gap method adapts to effective multiplicity.
\end{enumerate}
\end{theorem}

In this result, the confidence interval is constructed to provide coverage without any assumptions on $\Sigma$ beyond knowing bounds on the marginal variances. We remark that additional covariance information can provide sharper bounds on contrast standard deviations and hence smaller intervals, using the same thresholds; see \Cref{app:covariance}.

\section{Experiments}\label{sec:experiments}

\subsection{Simulations}\label{sec:simulations}

We consider two simulation settings under the independent Gaussian model $X\sim N(\theta,I_d)$, with $\alpha=0.1$. We compare the Cumulative-Gap interval with conditional inference, Hybrid, Zoom, LSI, and simultaneous inference.\footnote{The specific choice of thresholds $b_m$ used in our experiments is specified in Appendix~\ref{app:boundary-choice} for the independent case (as for the simulated data), and Appendix~\ref{app:general-thresholds} for the general case (which we use for the climate application in Section~\ref{sec:climate}).} We set $\beta=0.01$ for Hybrid and $\nu=0.01$ for LSI. We compare the resulting interval widths to the benchmark $2s_{\emult_{0.01}(\theta)}(\alpha)$, where the effective multiplicity is computed numerically from the true Gaussian winning probabilities---that is, if $\emult_{0.01}(\theta)=m$, then we would hope to adapt to effective multiplicity $m$.

\paragraph{Two-layer signals.}
We first revisit the block-signal model \eqref{eq:block}, in which $k$ coordinates have mean $c\Phi^{-1}(1-1/d)$ and the remaining $d-k$ coordinates have mean zero. We take $k\in\{1,2,5\}$, $d\in\{100,500,1000,5000\}$, and vary $c$ from $0$ to $8$ in increments of $0.25$.

\begin{figure}[p]
\centering
\includegraphics[
    width=\linewidth,
    height=0.86\textheight,
    keepaspectratio
]{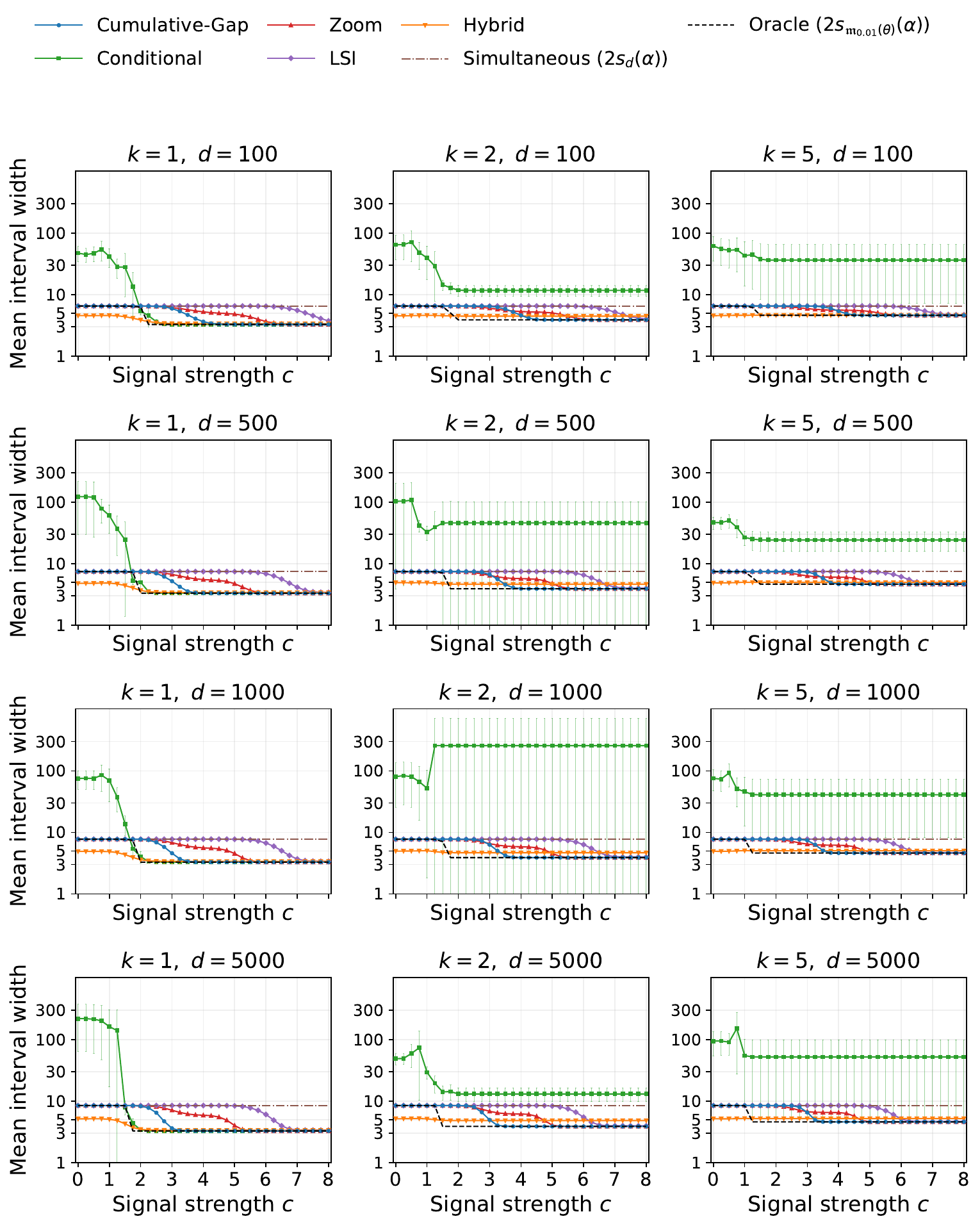}
\caption{Empirical mean interval width under the two-layer signal model (see Section~\ref{sec:simulations}),
with $\alpha=0.1$, $k\in\{1,2,5\}$, and $d\in\{100,500,1000,5000\}$, as the signal strength $c$ varies. The benchmark is $2s_{\emult_{0.01}(\theta)}(\alpha)$. All results are averaged over $1000$ independent trials, and error bars represent $1.96$ times the Monte Carlo standard errors.}
\label{fig:sim-two-layer}
\end{figure}

\Cref{fig:sim-two-layer} shows that the Cumulative-Gap interval
approaches the benchmark at substantially smaller signal strengths than Zoom and LSI, particularly for larger $d$. For $k=1$, Hybrid and conditional inference achieve short intervals earlier than the Cumulative-Gap procedure; Hybrid also yields considerably shorter intervals than simultaneous inference at weak signals. However, for $k=2$ and $5$, conditional inference remains substantially wider because the leading coordinates continue to compete closely, even when the winner is almost certain to belong to the leading block. LSI improves much more slowly and approaches the width $2s_k(\alpha-\nu)$ at large signal strengths, remaining above the $k$-coordinate benchmark. These results echo the comparison discussed in Section~\ref{sec:em-intro}: conditional inference and Hybrid may outperform Cumulative-Gap when the effective multiplicity is $k=1$, but fail to adapt to higher effective multiplicity $k\geqslant 2$, while LSI and Zoom may instead be unable to adapt to effective multiplicity if the signal strength is weak.

\paragraph{Power decay.}
Next, we consider a power-decay mean vector,
\[
\theta_i=-(i-1)^p\delta,\qquad i=1,\ldots,d,
\]
with $p\in\{1/2,1,5\}$, $d\in\{100,500,1000,5000\}$, and $\delta$ varying from $0$ to $8$ in increments of $0.25$.

\begin{figure}[p]
\centering
\includegraphics[
    width=\linewidth,
    height=0.86\textheight,
    keepaspectratio
]{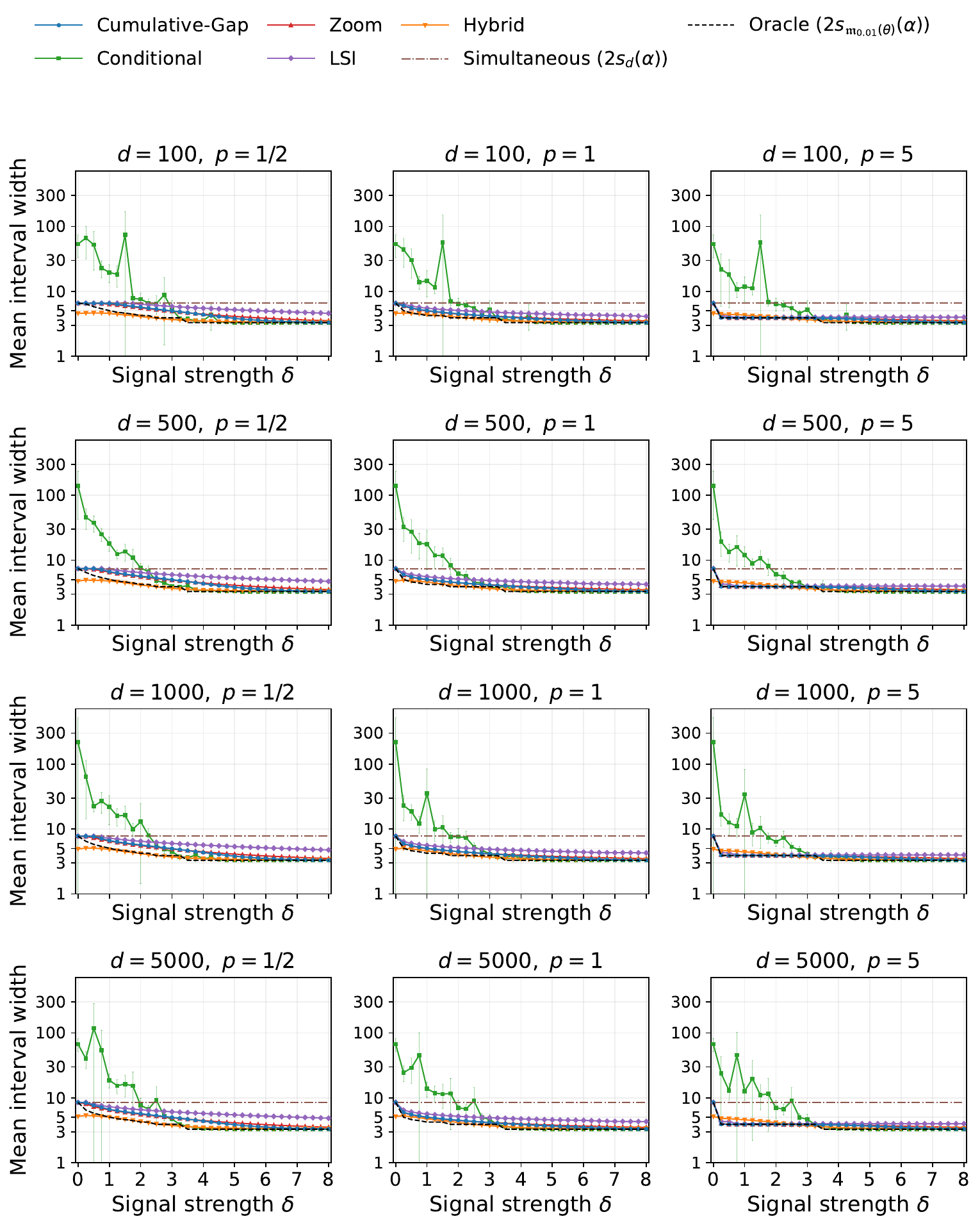}
\caption{Empirical mean interval width under the power-decay model (see Section~\ref{sec:simulations}), with $\alpha=0.1$, $p\in\{1/2,1,5\}$, and $d\in\{100,500,1000,5000\}$, as the signal strength $\delta$ varies. The benchmark is $2s_{\emult_{0.01}(\theta)}(\alpha)$. All results are averaged over $1000$ independent trials, and error bars represent $1.96$ times the Monte Carlo standard errors.}
\label{fig:sim-power-decay}
\end{figure}

\Cref{fig:sim-power-decay} shows that the effective multiplicity decreases as the gaps between successive means increase. The Cumulative-Gap interval closely tracks the declining benchmark across the different dimensions and decay rates, approaching the single-coordinate width $2s_1(\alpha)$ at large $\delta$. For this experiment setting, Zoom performs comparably to Cumulative-Gap. Hybrid produces narrower intervals for the $p=1/2$ setting, particularly at weak signal strengths, but is comparable to Cumulative-Gap for $p=1$ and $p=5$. LSI tends to produce wider intervals, and conditional inference is more variable with extremely wide intervals for low signal strength.

\subsection{Extreme climate events}\label{sec:climate}
Next, we consider a real data application---the climate data application studied by \citet{zrnic2024} and \citet{zrnic2025}. The data contain hourly temperature measurements on a $32\times64$ grid of locations over the Earth. Following these papers, we model the yearly observations as i.i.d. multivariate Gaussian draws. We use the years 1979--1998 to estimate the covariance matrix and the years 1999--2018 for inference, taking $X$ to be the average of the latter 20 yearly observations. Following \citet{zrnic2024,zrnic2025}, we consider four inference targets:
\begin{itemize}
    \item Inference on the \textbf{warmest day}:  writing $X_i^{\mathrm{day}}$ to denote the 20-year average temperature across all locations on day $i$ at the time 11:00 UTC, we seek to perform inference on the mean temperature for day $J=\argmax_i X_i^{\mathrm{day}}$.
    \item Inference on the \textbf{coldest day}: defining $X_i^{\mathrm{day}}$ as above, we seek to perform inference on the mean temperature for day $J=\argmin_i X_i^{\mathrm{day}}$.
    \item Inference on the \textbf{warmest location}: we let $X_j^{\mathrm{loc}}$ be the 20-year average of the annual mean temperature at location $j$ averaged over all days and times, and seek to perform inference on the mean for location $J=\argmax_j X_j^{\mathrm{loc}}$.
    \item  Inference on the \textbf{coldest location}: defining $X_j^{\mathrm{loc}}$ as above, we seek to perform inference on the mean for location $J=\argmin_j X_j^{\mathrm{loc}}$.
\end{itemize}

For the day-level problems, the dimension is $d=365$ (i.e., the $365$ days of the year). For location-level problems, the dimension is $d=2048$, corresponding to the number of locations. Throughout, we use $\alpha=0.1$. In each case, inference procedures for inference on the coldest day or location (i.e., the minimum rather than the maximum) are defined analogously---i.e., the problem of inference on the minimum is exactly equivalent to the problem of inference on the maximum, by symmetry.

We compare the Cumulative-Gap interval with equal-tailed conditional inference, the Hybrid procedure of \citet{andrews2024}, simultaneous inference, LSI, and the grid-based Zoom correction. We follow the tuning choices in the experiments of \citet{zrnic2025}, using $\beta=0.01$ for the Hybrid procedure and $\nu=0.01$ for LSI. For each of the two sets of problems, all methods use the same estimate $\widehat\Sigma$ of the covariance of $X$, obtained by dividing the sample covariance of the 1979--1998 yearly observations by $20$. For simultaneous inference, we use the interval in \eqref{eq:general-sim}. For the Cumulative-Gap procedure, we set $\sigma_i^2=\widehat\Sigma_{ii}$, and also make use of additional covariance information in the form of the contrast variance
\[
 \Var(X_i-X_j)\approx\widehat\Sigma_{ii}+\widehat\Sigma_{jj}-2\widehat\Sigma_{ij}
\]
(which allows for a more refined construction of the Cumulative-Gap method---see \Cref{app:covariance}). For each set of problems, we take $\kappa=\max_i\sigma_i/\min_i\sigma_i$. This gives $\kappa\approx2.99$ for the day-level problems and $\kappa\approx16.26$ for the location-level problems. Since the covariance matrix is estimated rather than known, this experiment should be viewed as a plug-in implementation of the Gaussian procedures.

\begin{figure}[tbp]
\centering
\includegraphics[width=\textwidth]{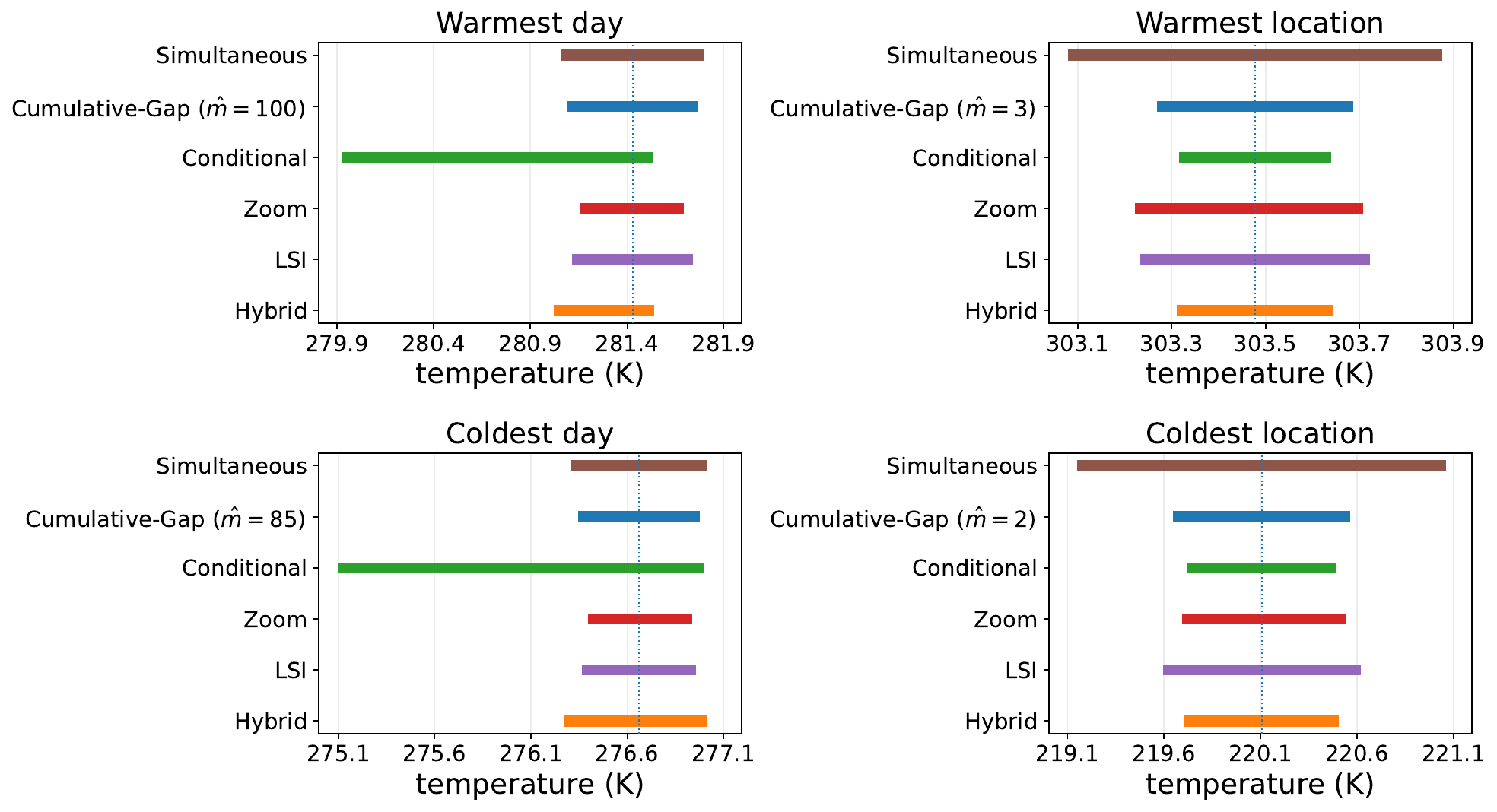}
\caption{Confidence intervals for the warmest and coldest day and location in the climate data, at level $1-\alpha=0.9$. The dotted vertical line marks the selected empirical temperature. The Cumulative-Gap labels report the selected multiplicity $\mh=\mh(X)$.}
\label{fig:climate}
\end{figure}

\Cref{fig:climate} shows two distinct effective-multiplicity regimes. For the warmest and coldest days, the Cumulative-Gap procedure selects $\mh(X)=100$ and $85$ out of $365$ candidates. The corresponding interval widths are approximately $0.67$ K and $0.63$ K, close to the simultaneous widths of $0.74$ K and $0.71$ K. Thus, although many dates are screened out, the remaining competitive set is still large enough that the simultaneous radius changes only modestly. Zoom is more effective in these two problems, with widths of approximately $0.53$ K and $0.54$ K. Conditional inference, by contrast, produces substantially wider and strongly asymmetric intervals, consistent with its sensitivity to close competition between the leading dates.

In contrast, the problems of inference on the warmest and coldest locations each exhibit much smaller selected multiplicity. Among $2048$ locations, the Cumulative-Gap procedure selects only $\mh(X)=3$ for the warmest location and $\mh(X)=2$ for the coldest location. Its widths are approximately $0.42$ K and $0.92$ K, respectively, compared with $0.80$ K and $1.91$ K for simultaneous inference, reductions of approximately $48\%$ and $52\%$. The Cumulative-Gap intervals are also about $15\%$ and $10\%$ shorter than LSI, respectively. For the warmest location, the Cumulative-Gap interval is shorter than Zoom ($0.42$ K versus $0.49$ K). For the coldest location, Zoom yields a slightly shorter interval ($0.85$ K versus $0.92$ K).

Overall, the experiment illustrates the distinction between ambient dimension and effective multiplicity in real data. The warmest and coldest day tasks retain a moderately large competitive set, while the warmest and coldest location tasks reduce from more than two thousand candidates to only a few. The resulting change in interval width closely tracks this difference in selected multiplicity.

\section{Discussion}\label{sec:discussion}

This paper introduces effective multiplicity as a measure of the number of coordinates that can plausibly be selected as the winner. By accounting for the concentration of winning probabilities, effective multiplicity provides a natural benchmark for inference that reflects the underlying selection problem rather than the ambient dimension. We develop a Cumulative-Gap procedure that adapts to this benchmark while maintaining uniform coverage and pointwise improvement over simultaneous inference. These results demonstrate that substantial reductions in multiplicity corrections are possible when only a small number of coordinates have appreciable winning probabilities.

To conclude, we discuss several interesting potential extensions of these results.

\paragraph{The role of symmetry.} An important distinction among the methods considered here is the symmetry of their intervals. Simultaneous inference, LSI, and the Cumulative-Gap procedure produce intervals symmetric about the observed winner $X_J$, whereas conditional inference, Hybrid, and Zoom generally produce asymmetric intervals. Since selecting the maximum favors upward fluctuations (i.e., $X_J$ is more likely to overestimate $\theta_J$), allowing different adjustments to the lower and upper endpoints may further reduce interval width. This flexibility may contribute to the strong performance of asymmetric methods in some settings, although conditional inference can also produce extremely wide intervals when the leading observations are close. Together, these observations highlight the potential benefits of combining adaptation to effective multiplicity with asymmetric adjustments that account for the direction of selection; we leave this as an open question for future work.

\paragraph{Alternative inference targets.}
In Section~\ref{sec:related}, we mentioned several alternative inference targets that are closely related to our goal of inference on $\theta_J$, which have been examined in some related works: namely, inference on the maximum mean, $\theta^* = \max_i \theta_i$, and inference on the index of the true winner, $j^* \in \argmax_i\theta_i$. Here we briefly present some results showing that the Cumulative-Gap method can also be used for inference on these alternative targets. For simplicity we will work in the setting $X\sim N(\theta,I_d)$.
\begin{proposition}\label{prop:alternative_inference_targets}
Under the setting and assumptions of Theorem~\ref{thm:identity} part (i), it holds that
\[\Pp_{\theta}\{\theta^*\in \Cgap(X)\} \geqslant 1-\alpha,\]
and moreover,
\[\Pp_{\theta}\{j^* \in \widehat{S}(X)\}\geqslant 1-\alpha\textnormal{ where }\widehat{S}(X) = \{i\in [d] : X_i \geqslant X_{(\mh(X))} \}.\]
\end{proposition}
In other words, the Cumulative-Gap interval automatically provides a confidence interval that is valid for coverage of $\theta^*=\max_i\theta_i$ as well as the original target $\theta_J$, and furthermore, the estimate $\mh(X)$ of effective multiplicity allows us to construct the set $\widehat{S}(X)$ (with size $|\widehat{S}(X)|=\mh(X)$) that is a confidence set for the true winner, $j^*$. These results suggest that the techniques developed in this paper are more broadly applicable for working in settings with low-dimensional effective multiplicity, and it would be interesting to consider other inference questions that could also be addressed with these techniques.

\paragraph{A monotonicity property.}
Since the aim is to perform inference on the unknown mean corresponding to the maximum observed value, $\theta_J$, it is natural to expect that we would have less uncertainty when $X_J$ has more separation away from the other values, $X_i$ for $i\neq J$. That is, it would be natural to expect a monotonicity property: for any $x\in\R^d$, if we decrease one or more of the non-winning observations, $x_i$ for $i\neq J(x)$, while leaving the winner $x_J$ unchanged, we would expect the resulting confidence interval $C(x)$ to be contained in the original interval. However, for some existing methods (namely, the conditional inference and Hybrid methods), this natural property is not theoretically guaranteed (see \Cref{app:monotonicity} for formal details). It is interesting to consider whether this type of property is important for capturing the relevant notion of effective multiplicity, or whether it is not needed; we may also ask whether there are other desired properties that an ideal confidence interval should satisfy as well, beyond the ones studied in this work.

\paragraph{Beyond the Gaussian setting.} Our work has focused on the Gaussian setting, where the data $X\in\R^d$ follows a multivariate normal distribution. (See Appendix~\ref{app:gaussian_assump} for a comparison to the assumptions of existing methods.) In real-data applications, it would be important to consider the case where $X$ is approximately Gaussian---we would commonly wish to perform inference on the winner in problems where $X$ is the sample mean of $n$ observations, or where $X$ is an estimated vector of coefficients in a regression, for instance. In such cases, the challenges inherent to applying the central limit theorem in high dimensions might be mitigated by the role played by effective multiplicity---that is, if the effective multiplicity is $m\ll d$, the validity of the method might rely primarily on approximate Gaussianity of some $m$-dimensional subvector of $X$ (low-dimensional) rather than on the entire data $X$ (high-dimensional). We leave this important extension as an open question for future work.

\section*{Acknowledgements}
The authors thank Aaditya Ramdas for helpful feedback. R.F.B.\ was partially supported by the Office of Naval Research via grant N00014-24-1-2544. Disclosure of AI use: GPT-5.6 Plus and GPT-6 Pro models were used for assistance in writing code for numerical experiments, suggesting relevant literature, polishing the manuscript and proof writing, and filling in details of existing proofs; the authors take full responsibility for the contents of the paper.

\bibliographystyle{plainnat}
\bibliography{Gaussian_Winner_References}

@article{panigrahi2023carving,
  title={Carving model-free inference},
  author={Panigrahi, Snigdha},
  journal={The Annals of Statistics},
  volume={51},
  number={6},
  pages={2318--2341},
  year={2023},
  publisher={Institute of Mathematical Statistics}
}

@article{zhang2024winners,
  title={Winners with confidence: Discrete argmin inference with an application to model selection},
  author={Zhang, Tianyu and Lee, Hao and Lei, Jing},
  journal={arXiv preprint arXiv:2408.02060},
  year={2024}
}

@article{andrews2024,
  author  = {Andrews, Isaiah and Kitagawa, Toru and McCloskey, Adam},
  title   = {Inference on Winners},
  journal = {The Quarterly Journal of Economics},
  year    = {2024},
  volume  = {139},
  number  = {1},
  pages   = {305--358},
  doi     = {10.1093/qje/qjad043}
}

@article{borell1975,
  author  = {Borell, Christer},
  title   = {The {Brunn--Minkowski} inequality in {Gauss} space},
  journal = {Inventiones Mathematicae},
  year    = {1975},
  volume  = {30},
  number  = {2},
  pages   = {207--216},
  doi     = {10.1007/BF01425510}
}

@article{fuentes2018,
  author  = {Fuentes, Claudio and Casella, George and Wells, Martin T.},
  title   = {Confidence intervals for the means of the selected populations},
  journal = {Electronic Journal of Statistics},
  year    = {2018},
  volume  = {12},
  number  = {1},
  pages   = {58--79},
  doi     = {10.1214/17-EJS1374}
}

@misc{kim2025,
  author        = {Kim, Ilmun and Ramdas, Aaditya},
  title         = {Locally minimax optimal confidence sets for the best model},
  year          = {2025},
  howpublished  = {arXiv preprint arXiv:2503.21639},
  note          = {Version 4},
  eprint        = {2503.21639},
  archivePrefix = {arXiv},
  url           = {https://arxiv.org/abs/2503.21639v4}
}

@article{lee2016,
  author  = {Lee, Jason D. and Sun, Dennis L. and Sun, Yuekai and Taylor, Jonathan E.},
  title   = {Exact post-selection inference, with application to the lasso},
  journal = {The Annals of Statistics},
  year    = {2016},
  volume  = {44},
  number  = {3},
  pages   = {907--927},
  doi     = {10.1214/15-AOS1371}
}

@article{prekopa1973,
  author  = {Pr{\'e}kopa, Andr{\'a}s},
  title   = {On logarithmic concave measures and functions},
  journal = {Acta Scientiarum Mathematicarum (Szeged)},
  year    = {1973},
  volume  = {34},
  pages   = {335--343},
  url     = {https://acta.bibl.u-szeged.hu/14411/}
}

@article{sidak1967,
  author  = {{\v{S}}id{\'a}k, Zbyn{\v{e}}k},
  title   = {Rectangular confidence regions for the means of multivariate normal distributions},
  journal = {Journal of the American Statistical Association},
  year    = {1967},
  volume  = {62},
  number  = {318},
  pages   = {626--633},
  doi     = {10.1080/01621459.1967.10482935}
}

@article{zrnic2024,
  author  = {Zrnic, Tijana and Fithian, William},
  title   = {Locally simultaneous inference},
  journal = {The Annals of Statistics},
  year    = {2024},
  volume  = {52},
  number  = {3},
  pages   = {1227--1253},
  doi     = {10.1214/24-AOS2391}
}

@article{zrnic2025,
  author  = {Zrnic, Tijana and Fithian, William},
  title   = {A flexible defense against the winner's curse},
  journal = {The Annals of Statistics},
  year    = {2025},
  volume  = {53},
  number  = {6},
  pages   = {2516--2535},
  doi     = {10.1214/25-AOS2553}
}

@article{garciarasines2023,
  author  = {Garc{\'i}a Rasines, Daniel and Young, G. Alastair},
  title   = {Splitting Strategies for Post-Selection Inference},
  journal = {Biometrika},
  volume  = {110},
  number  = {3},
  pages   = {597--614},
  year    = {2023},
  doi     = {10.1093/biomet/asac070}
}

@article{leiner2025,
  author  = {Leiner, James and Duan, Boyan and Wasserman, Larry and Ramdas, Aaditya},
  title   = {Data Fission: Splitting a Single Data Point},
  journal = {Journal of the American Statistical Association},
  volume  = {120},
  number  = {549},
  pages   = {135--146},
  year    = {2025},
  doi     = {10.1080/01621459.2023.2270748}
}

@InProceedings{LiKuelbs1998,
author="Li, Wenbo V.
and Kuelbs, James",
editor="Eberlein, Ernst
and Hahn, Marjorie
and Talagrand, Michel",
title="Some Shift Inequalities for Gaussian Measures",
booktitle="High Dimensional Probability",
year="1998",
publisher="Birkh{\"a}user Basel",
address="Basel",
pages="233--243",
isbn="978-3-0348-8829-5"
}

@misc{bakshi2026,
      title={Flexible Inference for Winners with Conditional Validity}, 
      author={Soham Bakshi and Lingjun Gao and Zijun Gao and Snigdha Panigrahi},
      year={2026},
      eprint={2607.18545},
      archivePrefix={arXiv},
      primaryClass={stat.ME},
      url={https://arxiv.org/abs/2607.18545}, 
}

\clearpage
\appendix
\crefalias{section}{appendix}
\crefalias{subsection}{appendix}
\crefname{appendix}{Appendix}{Appendices}
\Crefname{appendix}{Appendix}{Appendices}

\section{Estimating effective multiplicity}\label{app:calibration}

In this section, we examine the properties of the estimator $\mh(X)$: in particular, we aim to show that $\mh(X)$ is unlikely to underestimate the true effective multiplicity. This section focuses on the case of the identity covariance, $X\sim N(\theta,I_d)$; we will establish analogous results for the general case in Appendix~\ref{app:common-proof}.

\subsection{Preliminaries: Gaussian inequalities}
The proofs will use the Gaussian Isoperimetric Inequality \citep{borell1975}: for a measurable $A\subseteq\R^d$ and $r>0$, let $A_r=\{x:\dist(x,A)\leqslant r\}$. If $X\sim N(\theta,I_d)$, then
\begin{equation}\label{eqn:Gaussian_iso_ineq}
 \Pp_\theta\{X\in A_r\}\geqslant
 \Phi\left\{\Phi^{-1}\bigl(\Pp_\theta\{X\in A\}\bigr)+r\right\}.
\end{equation}
In particular, if $f:\R^d\to\R$ is $L$-Lipschitz and $a<b$, then
\begin{equation}\label{eqn:Gaussian_Lip}
 \Pp_\theta\{f(X)\leqslant b\}\geqslant
 \Phi\left\{\Phi^{-1}\bigl(\Pp_\theta\{f(X)\leqslant a\}\bigr)
       +\frac{b-a}{L}\right\}.
\end{equation}
We also use the Gaussian shift inequality \citep{LiKuelbs1998}: for a measurable $A\subseteq\R^d$ and $h\in\R^d$,
\begin{equation}\label{eqn:Gaussian_shift}
 \Pp_\theta\{X\in A+h\}\leqslant
 \Phi\left\{\Phi^{-1}\bigl(\Pp_\theta\{X\in A\}\bigr)+\|h\|_2\right\}.
\end{equation}

\subsection{An upper confidence bound}\label{app:em-ucb}
First, we will verify that $\mh(X)$ provides an upper confidence bound for the effective multiplicity, where the confidence level depends on the thresholds $b_1,b_2,\dots$ used in constructing $\mh(X)$.
Recall the definitions of $\mh(X)$ in~\eqref{eq:stop} and $\emult_{\mathbf{u}}(\theta)$ in Section~\ref{sec:ind-threshold-choice}.

\begin{proposition}\label{prop:UCB}
Fix any integer $m\geqslant 2$ and any sequences $\mathbf{b}=(b_1,b_2,\dots)$ and $\mathbf{u}=(u_1,u_2,\dots)$ satisfying $0\leqslant b_1\leqslant b_2\leqslant\dots$ and $\frac13\geqslant u_1\geqslant u_2\geqslant\dots>0$. Define, for $r\geqslant2$, $s\in[r-1]$, $t\in(0,\frac13]$ and $b\geqslant 0$,
\begin{align}\label{eq:g-definition}
 g_{r,s}(t,b)={}\binom{r-1}{s-1}\left[1-\Phi\left(\Phi^{-1}\left(1-\frac{t(r-s)}{r-1}\right)+b\right)\right]
 +\binom{r-1}{s}\left[1-\Phi\left(\Phi^{-1}\left(\frac{ts}{r-1}\right)+b\right)\right].
\end{align}
Then, for any $d\geqslant m$ and any $\theta\in\R^d$, if $\emult_{\mathbf{u}}(\theta)=m$, it holds that
\begin{equation}\label{eq:probability-constraints}
 \sum_{k=\ell}^{r-1}\binom{r-k}{s}\Pp_\theta\{\mh(X)=k\}\leqslant g_{r,s}(u_{r-1},b_\ell),
 \qquad 2\leqslant r\leqslant m,\quad \ell\in[r-1],\quad s\in[r-\ell].
\end{equation}
\end{proposition}
\noindent Here and below, we define $\binom{r}{s}=0$ when $s>r$.

With the bound~\eqref{eq:probability-constraints} in place, we can now show that $\mh(X)$ provides an upper confidence bound for the effective multiplicity.
\begin{corollary}\label{cor:em-ucb}
Fix any integer $m\geqslant 2$ and any sequences $\mathbf{b}=(b_1,b_2,\dots)$ and $\mathbf{u}=(u_1,u_2,\dots)$ satisfying $0\leqslant b_1\leqslant b_2\leqslant\dots$ and $\frac13\geqslant u_1\geqslant u_2\geqslant\dots>0$. Then, for any $d\geqslant m$ and any $\theta\in\R^d$,
\begin{equation}\label{eq:recursive-probability}
 \textnormal{If $\emult_{\mathbf{u}}(\theta)=m$, then}\qquad
 \Pp_\theta\{\mh(X)<m\}\leqslant\mathsf{LP}_m(\mathbf{b},\mathbf{u}),
\end{equation}
where for each $m\geqslant 2$ we define the linear program
\begin{multline}\label{eqn:define_LP}
 \mathsf{LP}_m(\mathbf{b},\mathbf{u})
 =\max_{p=(p_1,\dots,p_{m-1})}\Bigg\{\sum_{k=1}^{m-1}p_k:\ p_k\geqslant0\ \forall k\in[m-1],\\
 \sum_{k=\ell}^{r-1}\binom{r-k}{s}p_k\leqslant g_{r,s}(u_{r-1},b_\ell)
 \ \forall\ 2\leqslant r\leqslant m,\ \ell\in[r-1],\ s\in[r-\ell]\Bigg\}.
\end{multline}
\end{corollary}
\noindent Note that $\mathsf{LP}_m(\mathbf{b},\mathbf{u})$ depends only on the first $m-1$ entries of each sequence; abusing notation, we may sometimes write $\mathsf{LP}_m((b_1,\dots,b_{m-1}),\mathbf{u})$, if convenient. Throughout, we will also define $\mathsf{LP}_1(\mathbf{b},\mathbf{u})=0$, for completeness.
\begin{proof}
The feasible set contains the zero vector and is compact, since the constraint with $r=m$ and $\ell=s=1$ bounds every $p_k$. Thus the maximum exists.
Now suppose $\emult_{\mathbf{u}}(\theta)=m$, and write $p_k=\Pp_\theta\{\mh(X)=k\}$ for $k\in[m-1]$. By Proposition~\ref{prop:UCB}, the vector $(p_1,\dots,p_{m-1})$ is feasible for the linear program. Since $\Pp_\theta\{\mh(X)<m\}=\sum_{k=1}^{m-1}p_k$, we obtain~\eqref{eq:recursive-probability}.
\end{proof}

\subsection{Choosing the thresholds}\label{app:boundary-choice}
Fix $\alpha\in(0,1/2]$, and write
\begin{equation}\label{eq:ind-calibration}
 \eta_\alpha=\sqrt{1-\alpha}-(1-\alpha).
\end{equation}
Fix any sequence $\mathbf{u}$ satisfying
\begin{equation}\label{eqn:choose_u_seq_for_validity}
 \eta_\alpha= u_1>u_2>\dots>0.
\end{equation}
Starting with $b_0=0$, define recursively for $m=1,2,\dots$,
\begin{equation}\label{eqn:define_thresholds}
 b_m=\min\left\{b\geqslant b_{m-1}:\mathsf{LP}_{m+1}((b_1,\dots,b_{m-1},b),\mathbf{u})\leqslant\eta_\alpha-u_{m+1}\right\}.
\end{equation}
These thresholds depend only on $\alpha$ and $\mathbf{u}$.

\begin{corollary}\label{cor:choose_thresholds}
For any sequence $\mathbf{u}$ satisfying~\eqref{eqn:choose_u_seq_for_validity}, the thresholds in~\eqref{eqn:define_thresholds} are well-defined for every $m\geqslant1$ (i.e., the set is nonempty and the minimum exists). Consequently, the thresholds $b_m$ defined in~\eqref{eqn:define_thresholds} satisfy
\[\textnormal{If $\emult_{\mathbf{u}}(\theta)=m$, then}\qquad
 \Pp_\theta\{\mh(X)<m\}\leqslant \eta_\alpha-u_m,\]
 for all $d\geqslant m\geqslant1$ and all $\theta\in\R^d$.
\end{corollary}
\noindent This verifies that the thresholds constructed here satisfy~\eqref{eqn:b_m_satisfies__setup_for_theorem}, as desired---in other words, this choice of $b_1,b_2,\dots$ ensures that $\mh(X)$ provides an upper confidence bound for the effective multiplicity of $\theta$.

\subsubsection{Asymptotic scaling of the thresholds}
The thresholds $b_m$ defined above satisfy the following upper bound:
\begin{proposition}\label{prop:bm_upper_bd}
    Fix any sequence $\mathbf{u}$ satisfying~\eqref{eqn:choose_u_seq_for_validity}. Then the thresholds $b_1,b_2,\dots$ defined in~\eqref{eqn:define_thresholds} satisfy
    \[b_m \leqslant \max\{b_{m-1},b^*_m\}\quad \textnormal{for all $m\geqslant 1$},\]
    where $b^*_m>0$ is the unique value satisfying
    \[g_{m+1,1}(u_m,b^*_m) = u_m - u_{m+1},\]
    which obeys the bound
    \[b^*_m \leqslant \bPhi^{-1}\left(\frac{u_m-u_{m+1}}{m+1}\right) + \bPhi^{-1}\left(\min\left\{\frac{u_m}{m},1-u_m\right\}\right).\]
\end{proposition}
\noindent Here and throughout the appendix, we will write $\bPhi(t)=1-\Phi(t)$, for convenience.

In particular, if we choose $u_m = \frac{\eta_\alpha}{\sqrt{m}}$ (as we do in our simulations), this therefore means that
\[b^*_m \leqslant\bPhi^{-1}\left(\frac{\eta_\alpha(\frac{1}{\sqrt{m}}-\frac{1}{\sqrt{m+1}})}{m+1}\right) + \bPhi^{-1}\left(\min\left\{\frac{\eta_\alpha}{m\sqrt{m}},1-\frac{\eta_\alpha}{\sqrt{m}}\right\}\right)  \asymp \sqrt{\log m}\]
(if we treat $\alpha$ as a constant). By induction on $m$, this verifies that $b_m\lesssim \sqrt{\log m}$. In fact, this $\sqrt{\log m}$ scaling is optimal, by the following result:
\begin{proposition}\label{prop:bm_scaling_optimal}
Fix any $t\in(0,\frac12)$ and consider any sequence of dimensions $d_m\geqslant 2m$ as $m\to\infty$. Then there exist mean vectors $\theta^{(m)}\in\R^{d_m}$ with $\emult_t(\theta^{(m)})>m$ such that
\[
 \frac{X^{(m)}_{(1)}-X^{(m)}_{(m+1)}}{\sqrt{2\log m}}\pto1\textnormal{\quad where $X^{(m)}\sim N(\theta^{(m)},I_{d_m})$.}
\]
Consequently, if $\liminf_{m\to\infty}\frac{b_m}{\sqrt{\log m}} < 1$, then
\[
 \limsup_{m\to\infty}\sup_{d\geqslant m}
 \Bigg\{\sup_{\substack{\theta\in\R^d\\\emult_t(\theta)>m}}
 \Pp_\theta\{\mh(X)\leqslant m\}\Bigg\}=1.
\]
\end{proposition}
\noindent In other words, in order to bound $\Pp_\theta\{\mh(X)<\emult_t(\theta)\}$ uniformly away from one over all $d$ and $\theta$, it is necessary to use thresholds $b_m\gtrsim\sqrt{\log m}$.

\subsubsection{A computational shortcut}
Calculating the thresholds $b_m$ is computationally expensive, for large $m$. Concretely, given a choice of $b_1,b_2,\dots$, we note that it is inexpensive to provide a bound on $\Pp_\theta\{\mh(X)<m\}$ (for $\theta$ with $\emult_{\mathbf{u}}(\theta)=m$), since this can be computed via a linear program as in Corollary~\ref{cor:em-ucb}. However, our goal is actually an inverse of this problem: we would like to solve for values $b_1,b_2,\dots$ that satisfy a specific desired bound on these probabilities; this means that we need to evaluate $\mathsf{LP}_{m+1}$ many times to search for feasible values of $b_m$, which is expensive as $m$ grows large, as $\mathsf{LP}_{m+1}$ has $\mathcal{O}(m^3)$ constraints.

However, we can recall from Proposition~\ref{prop:bm_upper_bd} that we have an easy-to-compute upper bound on the $b_m$'s.
Since in practice, we are often interested in sharp inference when effective multiplicity is low, and are less concerned about optimizing performance for higher values of $m$, we can therefore use a mixed strategy for defining the thresholds: given a sequence $\mathbf{u}$, and fixing some $m_0 \geqslant 1$,
\begin{equation}\label{eqn:define_thresholds_with_tail}
\textnormal{Define $b_1,\dots,b_{m_0}$ as in~\eqref{eqn:define_thresholds}, then set $b_m = \max\{b_{m-1},b^*_m\}$ for all $m=m_0+1,m_0+2,\dots$,}\end{equation}
where $b^*_m$ is defined as in Proposition~\ref{prop:bm_upper_bd}. Since $\mh(X)$ is non-decreasing in $\mathbf{b}$, the result of Corollary~\ref{cor:choose_thresholds} holds for this choice of thresholds, as well.

In our simulation results, for computational efficiency, we use this mixed strategy, with $m_0 = 200$ (and with the sequence $u_m = \eta_\alpha/\sqrt{m}$, as stated above).

\section{Proof of Theorem~\ref{thm:identity}}\label{app:identity-proof}
\subsection{Proof of Part (i)}\label{app:coverage-proof}
For $d=1$, coverage is immediate. For $d\geqslant2$, we will distinguish between two cases, depending on whether $\theta$ has effective multiplicity $1$, or higher effective multiplicity---that is, whether $\emult_{\mathbf{u}}(\theta)=1$ or $\geqslant2$.

\subsubsection{Case 1: effective multiplicity 1} \label{app:coverage-proof-EM=1}
We first show that~\eqref{eqn:b_m_satisfies__setup_for_theorem} implies $b_1\geqslant2\bPhi^{-1}(\eta_\alpha)$. Suppose otherwise, and consider the two-dimensional model with $\theta'=(b_1/\sqrt2,0)$. Since $(X_1-X_2)/\sqrt2\sim N(b_1/2,1)$, we have
\[
 \Pp_{\theta'}\{J=2\}=\bPhi(b_1/2)>\eta_\alpha=u_1,
\]
and hence $\emult_{\mathbf{u}}(\theta')=2$. However,
\[
 \Pp_{\theta'}\{\mh(X)=1\}
 \geqslant\Pp_{\theta'}\{X_1-X_2\geqslant\sqrt2 b_1\}
 =\bPhi(b_1/2)>\eta_\alpha,
\]
contradicting~\eqref{eqn:b_m_satisfies__setup_for_theorem}.

Now suppose $\emult_{\mathbf{u}}(\theta)=1$, i.e., $\emult_{u_1}(\theta)=1$, so some fixed $j\in[d]$ satisfies $\Pp_\theta\{J\ne j\}\leqslant u_1= \eta_\alpha$. Write $X_{(1)}^{-j}=\max_{i\ne j}X_i$, and define subsets of $\R^2$ as follows:
\begin{align*}
 A_j&=\{(x,y): |x-\theta_j|\leqslant s_2(\alpha),\ y\geqslant x\},\\
 B_j&=\{(x,y): s_1(\alpha)<|x-\theta_j|\leqslant s_2(\alpha),\ y\leqslant x-\sqrt{2}\,b_1\}.
\end{align*}
If $\mh(X)\geqslant2$, the radius of $\Cgap(X)$ is at least $s_2(\alpha)$; if $\mh(X)=1$, it equals $s_1(\alpha)$. Thus we have
\begin{align*}
 \Pp_\theta\{\theta_J\in\Cgap(X)\}
 &\geqslant\Pp_\theta\{J=j,\ \theta_j\in\Cgap(X)\}\\
 &\geqslant\Pp_\theta\{|X_j-\theta_j|\leqslant s_1(\alpha),\ J=j\}
 +\Pp_\theta\{s_1(\alpha)<|X_j-\theta_j|\leqslant s_2(\alpha),\ J=j,\ \mh(X)\geqslant2\}\\
 &=\Pp_\theta\{|X_j-\theta_j|\leqslant s_2(\alpha),\ J=j\}
 -\Pp_\theta\{s_1(\alpha)<|X_j-\theta_j|\leqslant s_2(\alpha),\ J=j,\ \mh(X)=1\}\\
 &=\Pp_\theta\{|X_j-\theta_j|\leqslant s_2(\alpha)\}
 -\Pp_\theta\{(X_j,X_{(1)}^{-j})\in A_j\cup B_j\},
\end{align*}
where the last step follows since, when $J=j$, $\mh(X)=1$ if and only if $X_j-X_{(1)}^{-j}\geqslant\sqrt2 b_1$. Therefore,
since $\Pp_\theta\{|X_j-\theta_j|\leqslant s_2(\alpha)\} = \sqrt{1-\alpha}$ by definition of $s_2(\alpha)$,
\begin{align}\label{eq:singleton-decomposition}
 \Pp_\theta\{J=j,\ \theta_j\in\Cgap(X)\}
 &\geqslant\sqrt{1-\alpha}-\Pp_\theta\{(X_j,X_{(1)}^{-j})\in A_j\cup B_j\}\\
 &= (1-\alpha)+\eta_\alpha-\Pp_\theta\{(X_j,X_{(1)}^{-j})\in A_j\cup B_j\}.
\end{align}

The proof is then completed with the following lemma.

\begin{lemma}\label{lem:m=1_case}
Fix any $\alpha\in(0,1/2]$ and any $d\geqslant2$. If a fixed $j$ satisfies $\Pp_\theta\{J\ne j\}\leqslant \eta_\alpha$ and $b_1\geqslant2\bPhi^{-1}(\eta_\alpha)$, then
\begin{equation}\label{eq:ind-compensation}
 \Pp_\theta\{(X_j,X_{(1)}^{-j})\in A_j\cup B_j\}\leqslant\eta_\alpha.
\end{equation}
\end{lemma}

\subsubsection{Case 2: higher effective multiplicity}\label{app:coverage-proof-EM>=2}
Suppose $\emult_{\mathbf{u}}(\theta) = m \geqslant 2$. Then $\emult_{u_m}(\theta)=m$, since $m-1<\emult_{u_{m-1}}(\theta)\leqslant\emult_{u_m}(\theta)\leqslant m$.
By definition of effective multiplicity, we can choose a fixed $S\subseteq[d]$ with $|S|=m$ and $\Pp_\theta\{J\notin S\}\leqslant u_m$. Let $J_S=\argmax_{i\in S}X_i$, the winner within the subset of indices given by $S$.

The simultaneous coverage method \citep{sidak1967} ensures that $\theta_{J_S}\in X_{J_S}\pm s_m(\alpha)$ with probability at least $1-\alpha$. In fact, we can obtain a sharper bound on the noncoverage probability, as in the following lemma:
\begin{lemma}\label{lem:slack_for_m>=2}
For every fixed $S\subseteq[d]$ with $1\leqslant|S|\leqslant m$ and $m\geqslant2$,
\[
 \Pp_\theta\{|X_{J_S}-\theta_{J_S}|>s_m(\alpha)\}
 \leqslant\alpha-\eta_\alpha.
\]
\end{lemma}
\noindent On the event $\{J\in S,\mh(X)\geqslant m\}$, we must have $J=J_S$ and the radius of the confidence interval is at least $s_m(\alpha)$. Consequently,
\begin{align*}
 \Pp_\theta\{\theta_J\notin\Cgap(X)\}
 &\leqslant\Pp_\theta\{|X_{J_S}-\theta_{J_S}|>s_m(\alpha)\}
 +\Pp_\theta\{J\notin S\}+\Pp_\theta\{\mh(X)<m\}\\
 &\leqslant\alpha-\eta_\alpha+u_m+\Pp_\theta\{\mh(X)<m\}\\
 &\leqslant\alpha-\eta_\alpha+u_m+(\eta_\alpha-u_m)=\alpha,
\end{align*}
where the second inequality follows from Lemma~\ref{lem:slack_for_m>=2} along with the definition of 
effective multiplicity, and the third follows from~\eqref{eqn:b_m_satisfies__setup_for_theorem}.

\subsection{Proof of Part (ii)}
Part (ii) follows directly from the fact that $\mh(x)\leqslant d$, and $s_m(\alpha)\leqslant s_d(\alpha)$ for $m\leqslant d$.

\subsection{Proof of Part (iii)}
For Part (iii), let $t\in(0,1)$ be arbitrary and suppose $\emult_t(\theta)\leqslant k<d$. Choose a fixed $S\subseteq[d]$ with $|S|=k$ and $\Pp_\theta\{J\notin S\}\leqslant t$. By the definition of the normalized gaps,
\[
 \mh(X)>k\quad\Longrightarrow\quad
 \max_{i\in S}X_i-\max_{i\notin S}X_i<\sqrt2\,b_k.
\]
To verify this, we observe that if the difference were at least $\sqrt2\,b_k$, then the largest observation would lie in $S$ (i.e., $J\in S$ and so $X_{(1)} = \max_{i\in S}X_i$), the $(k+1)$st largest observation could not exceed $\max_{i\notin S}X_i$ (i.e., $X_{(k+1)}\leqslant \max_{i\not\in S}X_i$), and $\mathsf{Gap}_k(X)\geqslant b_k$ (which would then lead to $\mh(X)\leqslant k$, which is a contradiction). Set
\[
 A=\left\{x:\max_{i\in S}x_i<\max_{i\notin S}x_i\right\},\qquad
 B=\left\{x:\max_{i\in S}x_i<\max_{i\notin S}x_i+\sqrt2\,b_k\right\}.
\]
Since $B=A+\sqrt2\,b_k\ones_S$ and $\Pp_\theta\{X\in A\}=\Pp_\theta\{J\notin S\}\leqslant t$, the Gaussian shift inequality~\eqref{eqn:Gaussian_shift} gives
\[
 \Pp_\theta\{\mh(X)>k\}\leqslant\Pp_\theta\{X\in B\}
 \leqslant\Phi\left\{\Phi^{-1}(t)+b_k\sqrt{2k}\right\},
\]
as claimed in \eqref{eq:ind-adapt}.

\section{Proofs of results stated in \Cref{app:calibration,app:identity-proof}}

\subsection{Proof of Proposition~\ref{prop:UCB}}\label{app:proof-UCB}
If $b_1=0$, then $\mh(X)=1$, so~\eqref{eq:probability-constraints} holds immediately since $g_{r,s}(t,0)=\binom{r-1}{s}$ by~\eqref{eq:g-definition}. Hence we may assume $b_1>0$.

\paragraph{Step 1: partition the indices.}
First suppose $\emult_t(\theta)\geqslant r$ for some $2\leqslant r\leqslant d$ and $t\in(0,\frac13]$. Let $\pi_j=\Pp_\theta\{J=j\}$, and without loss of generality order the coordinates so that $\pi_1\geqslant\dots\geqslant\pi_d$. Then $\sum_{j=1}^d\pi_j=1$ and $\sum_{j=1}^{r-1}\pi_j<1-t$. We next need a lemma:
\begin{lemma}\label{lem:partition_r}
    Fix any $d\geqslant r\geqslant2$, any $t\in(0,\frac{r-1}{2r-1}]$, and any $\pi_1\geqslant\dots\geqslant \pi_d\geqslant0$ with $\sum_{j=1}^d \pi_j=1$. Suppose $\sum_{j=1}^{r-1}\pi_j<1-t$. Then there exists a partition $[d]=I_1\cup\dots\cup I_r$ such that $\sum_{j\in I_\ell}\pi_j\geqslant\frac{t}{r-1}$ for each $\ell=1,\dots,r$.
\end{lemma}
\noindent Now let $[d]=I_1\cup\dots\cup I_r$ be a partition as specified in this lemma (note that $t\leqslant1/3\leqslant(r-1)/(2r-1)$, so the assumption of the lemma holds). Define
\[
 N_\ell=\sum_{j=1}^r\ind\left\{\max_{i\in I_j}X_i\leqslant X_{(1)}-\sqrt2 b_\ell\right\},\qquad \ell\in[r-1].
\]

\paragraph{Step 2: bound the expectation of $\binom{N_\ell}{s}$.}
For any nonempty proper subset $S\subset[r]$, write $I_S=\bigcup_{j\in S}I_j$ and define the function
\[f_S(x)=x_{(1)}-\max_{j\in I_S}x_j.\]
Fix any $s\in[r-1]$. Then we can calculate
\[
 \sum_{S\subseteq[r],\,|S|=s}\ind\{f_S(X)\geqslant\sqrt2 b_\ell\}
 =\sum_{S\subseteq[r],\,|S|=s}\ind\left\{\max_{i\in I_j}X_i\leqslant X_{(1)}-\sqrt2 b_\ell\textnormal{ for all }j\in S\right\}
 =\binom{N_\ell}{s},
\]
by definition of $N_\ell$. Therefore,
\[\Ee_\theta\left[\binom{N_\ell}{s}\right]=\sum_{S\subseteq[r],\,|S|=s}\Pp_\theta\{f_S(X)\geqslant\sqrt2 b_\ell\}.\]
Define a probability vector $q=(q_1,\dots,q_r)$ with $q_j=\Pp_\theta\{J\in I_j\}=\sum_{i\in I_j}\pi_i$. Note that $\min_j q_j\geqslant t/(r-1)$, by construction. For any nonempty proper subset $S\subset[r]$,
\[\sum_{j\in S}q_j=\Pp_\theta\{J\in I_S\}=\Pp_\theta\{f_S(X)\leqslant0\}.\]
Moreover, $f_S$ is a $\sqrt2$-Lipschitz function of $x$ (since we can write $f_S(x)=\max\{0,\max_{j\notin I_S}x_j-\max_{j\in I_S}x_j\}$). Consequently, by the Gaussian Isoperimetric Inequality~\eqref{eqn:Gaussian_Lip}, taking the limit as the threshold approaches $\sqrt2 b_\ell$ from below,
\[\Pp_\theta\{f_S(X)\geqslant\sqrt2 b_\ell\}\leqslant1-\Phi\left(\Phi^{-1}\left(\sum_{j\in S}q_j\right)+b_\ell\right).\]
Summing over all subsets $S\subseteq [r]$ with size $s$, we obtain
\begin{equation}\label{eq:factorial-bound}
 \Ee_\theta\left[\binom{N_\ell}{s}\right]\leqslant\sum_{S\subseteq[r],\,|S|=s}\left[1-\Phi\left(\Phi^{-1}\left(\sum_{j\in S}q_j\right)+b_\ell\right)\right].
\end{equation}
Since $p\mapsto1-\Phi(\Phi^{-1}(p)+b_\ell)$ is convex on $(0,1)$ for $b_\ell>0$, the right-hand side is convex as a function of $q$. Under the constraints $\sum_j q_j=1$ and $\min_j q_j\geqslant t/(r-1)$, its maximum is attained at an extremal point, i.e., at the vector $q=(1-t,t/(r-1),\dots,t/(r-1))$ (or any permutation of this probability vector). There are $\binom{r-1}{s-1}$ subsets $S$ containing the first coordinate, for which $\sum_{j\in S}q_j=1-t(r-s)/(r-1)$, and $\binom{r-1}{s}$ remaining subsets, for which $\sum_{j\in S}q_j=ts/(r-1)$. Thus the right-hand side of~\eqref{eq:factorial-bound} is bounded by $g_{r,s}(t,b_\ell)$, by definition.

\paragraph{Step 3: bound the probabilities $\Pp_\theta\{\mh(X)=k\}$.}
Now suppose $\emult_{\mathbf{u}}(\theta)=m$. For any $2\leqslant r\leqslant m$, we have $\emult_{u_{r-1}}(\theta)\geqslant r$ (since otherwise we would have $\emult_{\mathbf{u}}(\theta)\leqslant r-1 < m$), so we can apply Steps 1 and 2 with $t=u_{r-1}$, that is,
\[\Ee_\theta\left[\binom{N_\ell}{s}\right]\leqslant g_{r,s}(u_{r-1},b_\ell)\]
for each $r=2,\dots,m$ and each $\ell,s\in[r-1]$. On the event $\{\mh(X)=k\}$, for $k\in[r-1]$, we have $X_{(1)}-X_{(k+1)}\geqslant\sqrt2 b_k$. Thus at most $k$ coordinates $X_i$ are strictly greater than $X_{(1)}-\sqrt2 b_k$, and therefore at least $r-k$ groups contain no values $X_i>X_{(1)}-\sqrt{2} b_k$, i.e., $N_k\geqslant r-k$ on this event---and since the thresholds are non-decreasing, it therefore holds that, for each $\ell\leqslant k$, if $\mh(X)=k$ then $N_\ell\geqslant r-k$. Since $n\mapsto\binom{n}{s}$ is a non-decreasing function, for any $s$, therefore $\binom{N_\ell}{s}\geqslant \binom{r-k}{s}\ind\{\mh(X)=k\}$. But the events $\{\mh(X)=k\}$ are disjoint, and therefore we may sum over $k$:
\[
 \binom{N_\ell}{s}\geqslant\sum_{k=\ell}^{r-1}\binom{r-k}{s}\ind\{\mh(X)=k\},
 \qquad \ell\in[r-1],\quad s\in[r-\ell].
\]
Taking expectations, and using the bound from Steps~1 and~2, completes the proof.

\subsection{Proof of Corollary~\ref{cor:choose_thresholds}}\label{app:proof-choose-thresholds}
We proceed by induction. Fix $\mathbf{u}$ satisfying~\eqref{eqn:choose_u_seq_for_validity}, and fix the first $m-1$ thresholds $b_1,\dots,b_{m-1}$; we now consider the problem of finding $b_m$. 

For $b\geqslant b_{m-1}$, the only constraint in $\mathsf{LP}_{m+1}((b_1,\dots,b_{m-1},b),\mathbf{u})$ that depends on $b$ is $p_m\leqslant g_{m+1,1}(u_m,b)$. Since $g_{m+1,1}(u_m,b)$ is strictly decreasing on $b\geqslant 0$, this means that $\mathsf{LP}_{m+1}((b_1,\dots,b_{m-1},b),\mathbf{u})$ is non-increasing in $b$. Moreover, we can observe that if $p=(p_1,\dots,p_m)$ is feasible for $\mathsf{LP}_{m+1}((b_1,\dots,b_{m-1},b),\mathbf{u})$, then $(p_1,\dots,p_{m-1},(p_m - \delta)_+)$ is feasible
for any $b'>b$ where $\delta= g_{m+1,1}(u_m,b) - g_{m+1,1}(u_m,b')$. Continuity of $b\mapsto g_{m+1,1}(u_m,b)$ therefore ensures that $\mathsf{LP}_{m+1}((b_1,\dots,b_{m-1},b),\mathbf{u})$ is continuous in $b$, as well.

For any feasible vector $(p_1,\dots,p_m)$, its first $m-1$ entries are feasible for $\mathsf{LP}_m(\mathbf{b},\mathbf{u})$, and $p_m\leqslant g_{m+1,1}(u_m,b)$. Hence
\begin{equation}\label{eq:recursive-bound}
 \mathsf{LP}_{m+1}((b_1,\dots,b_{m-1},b),\mathbf{u})\leqslant\mathsf{LP}_m(\mathbf{b},\mathbf{u})+g_{m+1,1}(u_m,b).
\end{equation}
By~\eqref{eq:recursive-bound} and induction on $m$, since $\lim_{b\to\infty} g_{m+1,1}(u_m,b)=0$, it holds that
\begin{align*}
 \limsup_{b\to\infty}\mathsf{LP}_{m+1}((b_1,\dots,b_{m-1},b),\mathbf{u})
 &\leqslant\mathsf{LP}_m(\mathbf{b},\mathbf{u})\\
 &\leqslant\eta_\alpha-u_m<\eta_\alpha-u_{m+1},
\end{align*}
where for $m=1$ we use $0\leqslant\eta_\alpha-u_1$. Hence the set in~\eqref{eqn:define_thresholds} is nonempty, and by continuity its minimum exists. This completes the induction. The probability bound follows from~\eqref{eq:recursive-probability} and the definition of $b_{m-1}$ in~\eqref{eqn:define_thresholds}, while for $m=1$, both sides are zero.

\subsection{Proof of Proposition~\ref{prop:bm_upper_bd}}
By definition, $b\mapsto g_{m+1,1}(u_m,b)$ is continuous and strictly decreasing, with $g_{m+1,1}(u_m,0)=m$ and $\lim_{b\to\infty}g_{m+1,1}(u_m,b)=0$. Since $0<u_m-u_{m+1}<m$, the value $b_m^*$ exists and is unique.

As in the proof of Corollary~\ref{cor:choose_thresholds}, $\mathsf{LP}_{m+1}((b_1,\dots,b_{m-1},b),\mathbf{u})$ is continuous and non-increasing in $b$, and by~\eqref{eq:recursive-bound},
\[\mathsf{LP}_{m+1}(\mathbf{b},\mathbf{u})\leqslant\mathsf{LP}_m(\mathbf{b},\mathbf{u})+g_{m+1,1}(u_m,b_m).\]
By the definition of $b_m$ in~\eqref{eqn:define_thresholds}, we either have $b_m=b_{m-1}$ or we have $\mathsf{LP}_{m+1}(\mathbf{b},\mathbf{u})=\eta_\alpha-u_{m+1}$ (otherwise, by continuity, a smaller $b_m\geqslant b_{m-1}$ would satisfy the constraint). In the latter case,
\[\eta_\alpha-u_{m+1}=\mathsf{LP}_{m+1}(\mathbf{b},\mathbf{u})\leqslant\mathsf{LP}_m(\mathbf{b},\mathbf{u})+g_{m+1,1}(u_m,b_m)\leqslant\eta_\alpha-u_m+g_{m+1,1}(u_m,b_m),\]
where for $m=1$ we use $\mathsf{LP}_1(\mathbf{b},\mathbf{u})=0=\eta_\alpha-u_1$. Thus $g_{m+1,1}(u_m,b_m)\geqslant u_m-u_{m+1}$, and since $b\mapsto g_{m+1,1}(u_m,b)$ is decreasing, $b_m\leqslant b_m^*$. Combining both cases, therefore,
\[b_m\leqslant\max\{b_{m-1},b_m^*\}.\]
Finally, we can calculate
    \begin{align*}u_m- u_{m+1}&=g_{m+1,1}(u_m,b^*_m)\\ 
    &=\left[1-\Phi\left(\Phi^{-1}(1-u_m)+b^*_m\right)\right]
 +m\left[1-\Phi\left(\Phi^{-1}\left(\frac{u_m}{m}\right)+b^*_m\right)\right]\\
    &\leqslant (m+1) \cdot \left[1-\Phi\left(\Phi^{-1}\left(\min\left\{1-u_m,\frac{u_m}{m}\right\}\right)+b^*_m\right)\right]\\
     &= (m+1) \cdot \bPhi\left(\Phi^{-1}\left(\min\left\{1-u_m,\frac{u_m}{m}\right\}\right)+b^*_m\right)\\
     &= (m+1) \cdot \bPhi\left(b^*_m - \bPhi^{-1}\left(\min\left\{1-u_m,\frac{u_m}{m}\right\}\right)\right),
 \end{align*}
which provides the bound on $b^*_m$.

\subsection{Proof of Proposition~\ref{prop:bm_scaling_optimal}}
Define
\[\theta^{(m)}=(\underbrace{0,\dots,0}_{\textnormal{$2m$ times}},\underbrace{-C,\dots,-C}_{\textnormal{$d_m-2m$ times}}),\]
for some $C>0$. By symmetry, the winning probabilities within the first $2m$ coordinates are equal, and each is at most $1/(2m)$. Since $C>0$, by monotonicity, each of the remaining coordinates has winning probability $\leqslant 1/(2m)$, as well. In particular,
\[\max_{|S|=m}\Pp_{\theta^{(m)}}\{J\in S\}\leqslant\frac{m}{2m}=\frac12<1-t,\]
meaning that $\emult_t(\theta^{(m)})>m$.

Next let $X^{\leqslant 2m}_{(1)}\geqslant\dots\geqslant X^{\leqslant 2m}_{(2m)}$ denote the order statistics of $X^{(m)}_1,\dots,X^{(m)}_{2m}$. These observations are i.i.d.\ standard Gaussian, and by standard Gaussian tail bounds and convergence of the sample quantile,
\[\frac{X^{\leqslant 2m}_{(1)}-X^{\leqslant 2m}_{(m+1)}}{\sqrt{2\log m}}\pto1.\]
Next, by choosing $C$ to be sufficiently large, we can ensure that $\Pp_{\theta^{(m)}}\{\min_{i\leqslant 2m}X^{(m)}_i > \max_{i>2m}X^{(m)}_i\}\geqslant 1-1/m$---that is, the first $2m$ values are all larger than the remaining $d_m-2m$ values (note that the choice of $C$ depends on $m$ and $d_m$). Consequently, $X^{(m)}_{(1)}-X^{(m)}_{(m+1)}=X^{\leqslant 2m}_{(1)}-X^{\leqslant 2m}_{(m+1)}$ with probability $\geqslant 1-1/m$, and so we have verified the first claim.

Finally, if $\liminf_{m\to\infty}b_m/\sqrt{\log m}<1$, then there exist $\varepsilon>0$ and a subsequence along which $b_m\leqslant(1-\varepsilon)\sqrt{\log m}$. Along this subsequence, by the first claim,
\[
 \Pp_{\theta^{(m)}}\{\mh(X^{(m)})\leqslant m\}
 \geqslant \Pp_{\theta^{(m)}}\{\mathsf{Gap}_m(X^{(m)})\geqslant b_m\}
 \longrightarrow1.
\]
Since $\emult_t(\theta^{(m)})>m$, this proves the second claim.

\subsection{Proof of Lemma~\ref{lem:m=1_case}}\label{app:singleton-proof}
Without loss of generality, we can assume $\theta_j=0$. Since the event $B_j$ decreases as $b_1$ increases, it suffices to consider $b_1=2\bPhi^{-1}(\eta_\alpha)$.

We first show that $b_1\geqslant\sqrt2 s_2(\alpha)$. Define $H(p)=\bPhi(\bPhi^{-1}(p)/\sqrt2)$ for $0<p\leqslant1/4$, with $H(0)=0$. Since $H'(p)=2^{-1/2}\exp\{(\bPhi^{-1}(p))^2/4\}$ is decreasing, $H$ is concave on $[0,1/4]$. Since $H(0)=0$, $H(1/16)>1/8$ and $H(1/4)>5/16$, concavity gives $H(p)\geqslant2p$ for $p\in[0,1/16]$ and $H(p)\geqslant p+1/16$ for $p\in[1/16,1/4]$. Thus, since $p+1/16-2p(1-2p)=4(p-1/8)^2\geqslant0$,
\[
 H(p)\geqslant\min\{2p,p+1/16\}\geqslant2p(1-2p).
\]
Taking $p=\bPhi(s_2(\alpha))$, we have $H(p)\geqslant2p(1-2p)=\eta_\alpha$, and hence
\[
 b_1=2\bPhi^{-1}(\eta_\alpha)\geqslant2\bPhi^{-1}(H(p))=\sqrt2 s_2(\alpha),
\]
as desired.

Write $Z=X_j$ and $T=X_{(1)}^{-j}$, so $Z\sim N(0,1)$ is independent of $T$. We compare the distribution of \(T\) with that of a Gaussian random variable. Let $U\sim N(0,1)$ be independent of $X$, and choose $t\in\R$ such that $\Pp\{U-t\leqslant-s_2(\alpha)\}=\Pp_\theta\{T\leqslant-s_2(\alpha)\}\in(0,1)$. Since $T$ is a $1$-Lipschitz function of $X_{-j}$, by \eqref{eqn:Gaussian_Lip},
\begin{align*}
 \Pp_\theta\{T\geqslant x\}&\leqslant\Pp\{U-t\geqslant x\}\qquad\textnormal{for }x\geqslant-s_2(\alpha),\\
 \Pp_\theta\{T\leqslant x\}&\leqslant\Pp\{U-t\leqslant x\}\qquad\textnormal{for }x\leqslant-s_2(\alpha).
\end{align*}
For any $t\in\R$, we define
\begin{align*}
 f(t)&=\Pp\{|Z|\leqslant s_2(\alpha),\ U-t\geqslant Z\},\\
 g(t)&=\Pp\{s_1(\alpha)<|Z|\leqslant s_2(\alpha),\ U-t\leqslant Z-\sqrt2 b_1\}.
\end{align*}
Since $Z$ is independent of both $T$ and $U$, and $Z\geqslant-s_2(\alpha)$ on $\{|Z|\leqslant s_2(\alpha)\}$, we obtain
\begin{align*}
 \Pp_\theta\{(Z,T)\in A_j\}
 &=\Ee_\theta\bigl[\ind\{|Z|\leqslant s_2(\alpha)\}\Pp_\theta\{T\geqslant Z\mid Z\}\bigr]\\
 &\leqslant\Pp\{|Z|\leqslant s_2(\alpha),\ U-t\geqslant Z\}=f(t).
\end{align*}
Similarly, since $Z-\sqrt2 b_1\leqslant-s_2(\alpha)$ on $\{s_1(\alpha)<|Z|\leqslant s_2(\alpha)\}$ by $b_1\geqslant \sqrt{2} s_2(\alpha)$, we obtain
\begin{align*}
 \Pp_\theta\{(Z,T)\in B_j\}
 &=\Ee_\theta\bigl[\ind\{s_1(\alpha)<|Z|\leqslant s_2(\alpha)\}\Pp_\theta\{T\leqslant Z-\sqrt2 b_1\mid Z\}\bigr]\\
 &\leqslant\Pp\{s_1(\alpha)<|Z|\leqslant s_2(\alpha),\ U-t\leqslant Z-\sqrt2 b_1\}=g(t).
\end{align*}

We now use the assumption \(\Pp_\theta\{J\neq j\}\leqslant \eta_\alpha\) to obtain a second bound on \(\Pp_\theta\{(Z,T)\in A_j\}\). By the comparison of the distribution functions of $T$ and $U-t$,
\[
 \Pp_\theta\{Z<-s_2(\alpha),T\geqslant Z\}\geqslant\Pp\{Z<-s_2(\alpha),U-t\geqslant Z\}.
\]
Since $\{J\ne j\}=\{T\geqslant Z\}$ up to a null set, we have
\[
 \Pp_\theta\{(Z,T)\in A_j\}\leqslant
 \eta_\alpha-\Pp\{Z<-s_2(\alpha),U-t\geqslant Z\}=\eta_\alpha - Q(t)
\]
where we write $Q(t)=\Pp\{Z<-s_2(\alpha),U-t\geqslant Z\}$. The proof is then completed with the following lemma:
\begin{lemma}
Let $Z,U\sim N(0,1)$ be i.i.d., and let $f(t),g(t),Q(t)$ be defined as above. Then
for every $t\in\R$,
\begin{equation}\label{eq:singleton-reduction}
 \min\{f(t),\eta_\alpha-Q(t)\}+g(t)\leqslant\eta_\alpha.
\end{equation}
\end{lemma}
\begin{proof}
Note that $f(t)$ and $Q(t)$ are decreasing in $t$, while $g(t)$ is increasing in $t$.
Let $t_0=b_1/\sqrt2=\sqrt2 \;\bPhi^{-1}(\eta_\alpha)\geqslant s_2(\alpha)$.

\noindent \textbf{Case 1: $t\leqslant t_0$.}

We have
\[
 Q(t_0)=\Ee\bigl[\ind\{Z<-s_2(\alpha)\}\bPhi(Z+t_0)\bigr]\geqslant \bPhi(s_2(\alpha))\bPhi(t_0-s_2(\alpha)).
\]
Also, $\Pp\{s_1(\alpha)<Z\leqslant s_2(\alpha)\}=\Pp\{-s_2(\alpha)\leqslant Z<-s_1(\alpha)\}=\eta_\alpha/2$, so
\begin{align*}
 g(t_0)&=\Ee\bigl[\ind\{s_1(\alpha)<|Z|\leqslant s_2(\alpha)\}\bPhi(t_0-Z)\bigr]\\
 &\leqslant\frac{\eta_\alpha}{2}\{\bPhi(t_0-s_2(\alpha))+\bPhi(t_0)\}\\
 &\leqslant\frac{\eta_\alpha}{2}\{1+2\bPhi(s_2(\alpha))\}\bPhi(t_0-s_2(\alpha))\\
 &\leqslant \bPhi(s_2(\alpha))\bPhi(t_0-s_2(\alpha))\leqslant Q(t_0),
\end{align*}
where we use the fact that, by log-concavity of $\bPhi$, the function $x\mapsto\bPhi(x)/\bPhi(x-s_2(\alpha))$ is nonincreasing. Thus, since $t_0\geqslant s_2(\alpha)$,
\[
 \frac{\bPhi(t_0)}{\bPhi(t_0-s_2(\alpha))}
 \leqslant\frac{\bPhi(s_2(\alpha))}{\bPhi(0)}
 =2\bPhi(s_2(\alpha)).
\]
We also use $\eta_\alpha=2\bPhi(s_2(\alpha))\{1-2\bPhi(s_2(\alpha))\}$. For every $t\leqslant t_0$ we have
\[
 \eta_\alpha-Q(t)+g(t)\leqslant \eta_\alpha-Q(t_0)+g(t_0)\leqslant\eta_\alpha.
\]
Thus~\eqref{eq:singleton-reduction} holds for $t\leqslant t_0$.

\noindent \textbf{Case 2: $t>t_0$.}

We know from above that $g(t_0)\leqslant Q(t_0)$, and so we have
\[
 f(t_0)+g(t_0)\leqslant f(t_0)+Q(t_0)\leqslant\Pp\{U-Z\geqslant t_0\}=\bPhi(t_0/\sqrt2)=\eta_\alpha.
\]
For $t\geqslant t_0$, we will show that $f(t)\leqslant\eta_\alpha-g(t)$.

Since $\Pp\{s_1(\alpha)<|Z|\leqslant s_2(\alpha)\}=2\{\Phi(s_2(\alpha))-\Phi(s_1(\alpha))\}=\eta_\alpha$, we can write
\begin{align*}
 f(t)&=\Ee\bigl[\ind\{|Z|\leqslant s_2(\alpha)\}\bPhi(Z+t)\bigr],\\
 \eta_\alpha-g(t)&=\Ee\bigl[\ind\{s_1(\alpha)<|Z|\leqslant s_2(\alpha)\}\bPhi(Z+t-\sqrt2 b_1)\bigr].
\end{align*}
Both functions are strictly positive for finite $t$. Differentiating and using the fact that the Gaussian hazard rate $x\mapsto\phi(x)/\bPhi(x)$ is strictly increasing (where $\phi$ is the standard normal density), we obtain
\begin{align*}
 f'(t)&=-\Ee\left[\ind\{|Z|\leqslant s_2(\alpha)\}\bPhi(Z+t)\frac{\phi(Z+t)}{\bPhi(Z+t)}\right]
 <-f(t)\frac{\phi(t-s_2(\alpha))}{\bPhi(t-s_2(\alpha))},\\
 -g'(t)&=-\Ee\left[\ind\{s_1(\alpha)<|Z|\leqslant s_2(\alpha)\}\bPhi(Z+t-\sqrt2 b_1)
 \frac{\phi(Z+t-\sqrt2 b_1)}{\bPhi(Z+t-\sqrt2 b_1)}\right]
 >-\{\eta_\alpha-g(t)\}\frac{\phi(t-s_2(\alpha))}{\bPhi(t-s_2(\alpha))},
\end{align*}
where for the second inequality we use $Z-\sqrt2 b_1\leqslant s_2(\alpha)-\sqrt2 b_1\leqslant-s_2(\alpha)$ on the range of integration. Consequently,
\[
 \frac{d}{dt}\log f(t)<\frac{d}{dt}\log\{\eta_\alpha-g(t)\},
\]
so $f(t)/\{\eta_\alpha-g(t)\}$ is strictly decreasing. Since $f(t_0)\leqslant\eta_\alpha-g(t_0)$, we have $f(t)\leqslant\eta_\alpha-g(t)$ for $t\geqslant t_0$. This completes the proof of~\eqref{eq:singleton-reduction}.
\end{proof}

\subsection{Proof of Lemma~\ref{lem:slack_for_m>=2}}\label{app:independent-error}
We prove the stronger bound
\begin{equation}\label{eq:ind-fixed-error}
 \Pp_\theta\{|X_{J_S}-\theta_{J_S}|>s_m(\alpha)\}\leqslant1-(1-\bPhi(s_m(\alpha)))^m+\bPhi(s_m(\alpha))^m,
\end{equation}
where $\bPhi(s_m(\alpha))=\{1-(1-\alpha)^{1/m}\}/2$ by definition of $s_m(\alpha)$.
Write $\ell=|S|$ and $Z_i=X_i-\theta_i$ for $i\in S$.
We first show that, for every $s\geqslant0$,
\begin{equation}\label{eq:ind-error}
 \Pp_\theta\{|Z_{J_S}|>s\}
 \leqslant1-\Phi(s)^\ell+\bPhi(s)^\ell.
\end{equation}
The case $\ell=1$ is immediate. Now we consider $\ell\geqslant 2$.
For $t\in[0,1]$, let
$J_t=\argmax_{i\in S}(t\theta_i+Z_i)$ and
$R(t)=\Pp\{|Z_{J_t}|>s\}$.
Conditioning on $Z_i$ for each $i\in S$ in turn, we obtain
\[
 R(t)=\sum_{i\in S} \Pp\{J_t=i,|Z_i|>s\}= \sum_{i\in S}\int_{|z|>s}\phi(z)
 \prod_{k\in S\setminus\{i\}}
 \Phi\{z+t(\theta_i-\theta_k)\}\,\mathsf{d}z.
\]
We may differentiate under the integral since each derivative of the product is bounded uniformly in $t$ and the remaining factor $\phi(z)$ is integrable. We can then calculate
\[R'(t) = \sum_{i\in S}\sum_{j\in S\setminus\{i\}}\int_{|z|>s}\phi(z) \cdot (\theta_i-\theta_j)\phi(z+t(\theta_i-\theta_j))\cdot
 \prod_{k\in S\setminus\{i,j\}}
 \Phi\{z+t(\theta_i-\theta_k)\}\,\mathsf{d}z.\]
Consider the two terms in this summation that are indexed
by $(i,j)$ and $(j,i)$. For $\theta_i>\theta_j$, write
$h=t(\theta_i-\theta_j)$. After a change of variables
in the second term, the sum of the two terms is
\[
 (\theta_i-\theta_j)
 \int_\R\phi(z)\phi(z+h)H(z)
 \{\ind_{\{|z|>s\}}-\ind_{\{|z+h|>s\}}\}\,\mathsf{d}z,
\]
where
\[
 H(z)=\prod_{k\in S\setminus\{i,j\}}
 \Phi\{z+t(\theta_i-\theta_k)\}.
\]
By the change of variables $z\mapsto-h-z$ on
$[-h/2,\infty)$, this equals
\[
 (\theta_i-\theta_j)
 \int_{-\infty}^{-h/2}\phi(z)\phi(z+h)
 \{\ind_{\{|z|>s\}}-\ind_{\{|z+h|>s\}}\}
 \{H(z)-H(-h-z)\}\,\mathsf{d}z
 \leqslant0,
\]
since $|z|\geqslant|z+h|$ for $z\leqslant-h/2$
and $H$ is non-decreasing. Pairs with $\theta_i=\theta_j$
contribute zero. Thus $R'(t)\leqslant0$ and
\[
 R(1)\leqslant R(0)
 =\Pp\left\{\left|\max_{i\in S}Z_i\right|>s\right\}
 =1-\Phi(s)^\ell+\bPhi(s)^\ell,
\]
which proves \eqref{eq:ind-error}, with equality when
all $\theta_i$, $i\in S$, are equal.

Taking $s=s_m(\alpha)$, note that
$1-(1-\bPhi(s_m(\alpha)))^\ell+\bPhi(s_m(\alpha))^\ell$ is non-decreasing in $\ell$,
since its increment is
\begin{align}\label{eq:ind-error-monotonicity} 
 \bPhi(s_m(\alpha))(1-\bPhi(s_m(\alpha)))\{(1-\bPhi(s_m(\alpha)))^{\ell-1}-\bPhi(s_m(\alpha))^{\ell-1}\}
 \geqslant0.
\end{align}
Since $\ell\leqslant m$, it follows that
\[
 \Pp_\theta\{|Z_{J_S}|>s_m(\alpha)\}
 \leqslant1-(1-\bPhi(s_m(\alpha)))^m+\bPhi(s_m(\alpha))^m.
\]
Finally, using $(x+y)^p\geqslant x^p+y^p$ for
$x,y\geqslant0$ and $p\geqslant1$, we have
\begin{align*}
    (1-\bPhi(s_m(\alpha)))^m
 &=\{\bPhi(s_m(\alpha))^2+(1-2\bPhi(s_m(\alpha)))\}^{m/2}\\
 &\geqslant \bPhi(s_m(\alpha))^m+(1-2\bPhi(s_m(\alpha)))^{m/2}\\
 &=\bPhi(s_m(\alpha))^m+\sqrt{1-\alpha}.
\end{align*}
Therefore,
\begin{equation}\label{eq:ind-error-bound}
 1-(1-\bPhi(s_m(\alpha)))^m+\bPhi(s_m(\alpha))^m
 \leqslant1-\sqrt{1-\alpha}=\alpha-\eta_\alpha,
\end{equation}
as claimed.

\subsection{Proof of Lemma~\ref{lem:partition_r}}
We split into two cases. In both cases, we set $\pi_i=0$ for all integers $i>d$ for convenience. First suppose $\pi_1 \geqslant \frac{t}{r-1}$. Define a partition
\[I_1 = \{1\}, \quad I_2 = \{2, r+1, 2r, 3r-1,\dots\}, \quad I_3 = \{3, r+2, 2r+1, 3r,\dots \}, \quad\dots \quad I_r = \{r, 2r-1,3r-2,\dots\}.\]
Then, by monotonicity of the $\pi_i$'s we have
\[\sum_{i\in I_\ell\setminus\{\ell\}} \pi_i \leqslant \sum_{i\in I_r}\pi_i \leqslant \sum_{i\in I_\ell} \pi_i\quad \forall \ \ell=2,\dots,r-1.\]
We then have
\[1 =  \sum_{i\geqslant 1}\pi_i = \pi_1 + \sum_{\ell=2}^r\sum_{i\in I_\ell}\pi_i
\leqslant \pi_1 + \sum_{\ell=2}^{r-1} \left(\pi_\ell + \sum_{i\in I_r}\pi_i\right) + \sum_{i\in I_r}\pi_i.\]
Consequently,
\[
 \sum_{i\in I_r}\pi_i \geqslant \frac{1-\sum_{\ell=1}^{r-1}\pi_\ell}{r-1} > \frac{t}{r-1}.
\]
Since $\sum_{i\in I_\ell}\pi_i \geqslant \sum_{i\in I_r}\pi_i$ for each $\ell=2,\dots,r-1$ by construction,
and $\sum_{i\in I_1}\pi_i = \pi_1 \geqslant \frac{t}{r-1}$ by assumption, this completes the proof for this case.

\noindent Next, suppose instead that $\pi_1 < \frac{t}{r-1}$. In this case, define a partition
\[I_1 = \{1,r+1,2r+1,\dots\}, \quad I_2 = \{2, r+2, 2r+2,\dots\}, \quad\dots \quad I_r = \{r, 2r,3r,\dots\}.\]
By monotonicity of the $\pi_i$'s we have
\[\sum_{i\in I_\ell\setminus\{\ell\}} \pi_i \leqslant \sum_{i\in I_r}\pi_i \leqslant \sum_{i\in I_\ell} \pi_i\quad \forall \ \ell=1,\dots,r-1.\]
Then
\[1 =  \sum_{i\geqslant 1}\pi_i = \sum_{\ell=1}^r\sum_{i\in I_\ell}\pi_i
\leqslant \sum_{\ell=1}^{r-1} \left(\pi_\ell + \sum_{i\in I_r}\pi_i\right) + \sum_{i\in I_r}\pi_i.\]
We therefore have
\[
 \sum_{i\in I_r}\pi_i \geqslant \frac{1-\sum_{\ell=1}^{r-1}\pi_\ell}{r} > \frac{1-(r-1)\cdot\frac{t}{r-1}}{r}
 = \frac{1-t}{r} \geqslant \frac{t}{r-1},
\]
where the strict inequality holds since $\pi_i\leqslant \pi_1 < \frac{t}{r-1}$ in this case, while the last step holds since $t\leqslant \frac{r-1}{2r-1}$ by assumption.

\section{Proof of Theorem~\ref{thm:general}}\label{app:common-proof}

In this section, we extend the results of Appendices~\ref{app:calibration} and~\ref{app:identity-proof} to general Gaussian covariance under the marginal variance bounds~\eqref{eqn:assume_sigmas}.

\subsection{Additional covariance information}\label{app:covariance}
Let $\tau_{ij}=\tau_{ji}>0$ be known deterministic bounds satisfying
\begin{equation}\label{eq:contrast-upper}
 \sqrt{\Var(X_i-X_j)}\leqslant\tau_{ij}\leqslant \sigma_i+\sigma_j,\qquad i\ne j.
\end{equation}
A choice requiring only marginal information is $\tau_{ij}=\sigma_i+\sigma_j$. More generally, we can always take the minimum of any available positive upper bound on the contrast standard deviation and $\sigma_i+\sigma_j$. If symmetric lower bounds $\sigma_{ij}\leqslant\Sigma_{ij}$ are known, we can take
\begin{equation}\label{eq:tau}
 \tau_{ij}=\sqrt{\sigma_i^2+\sigma_j^2-2\max\{\sigma_{ij},-\sigma_i\sigma_j\}},
\end{equation}
whenever this is positive. If $\Sigma$ is known, we can take $\tau_{ij}=\sqrt{\Var(X_i-X_j)}$ whenever this is positive. For a zero contrast variance, any $\tau_{ij}\in(0,\sigma_i+\sigma_j]$ can be used.

Throughout Appendices~\ref{app:common-proof} and~\ref{app:general-lemmas}, ties are resolved using the same fixed ordering of the indices, including when selecting a winner within a subset of indices. For $1\leqslant m<d$, define
\[
 \mathsf{Gap}_m^\tau(x)=\text{the $m$th smallest value in }
 \left\{\frac{x_{J(x)}-x_i}{\tau_{J(x)i}}:i\ne J(x)\right\},
\]
and set
\[
 \mh^\tau(x)=\min\left(\{m<d:\mathsf{Gap}_m^\tau(x)\geqslant b_m\}\cup\{d\}\right).
\]
The resulting confidence interval is
\begin{equation}\label{eq:tau-procedure}
 \Cgap^\tau(X)=[X_J-\sigma_Js_{\mh^\tau(X)}(\alpha),\ X_J+\sigma_Js_{\mh^\tau(X)}(\alpha)].
\end{equation}
We prove a more general version of Theorem~\ref{thm:general}, with $\mh^\tau$ and $\Cgap^\tau$ in place of $\mh$ and $\Cgap$ throughout. For Part (i), we fix a choice of $\tau$ satisfying~\eqref{eq:contrast-upper} for each $d$, $\sigma$ and $\Sigma$ satisfying~\eqref{eqn:assume_sigmas}, and require~\eqref{eqn:b_m_satisfies__setup_for_theorem__general_Sigma} with $\mh$ replaced by $\mh^\tau$ for these choices. Taking $\tau_{ij}=\sigma_i+\sigma_j$ recovers Theorem~\ref{thm:general}.

\subsection{An upper confidence bound}\label{app:general-ucb}
Recall the definition of $\emult_{\mathbf{u}}(\theta,\Sigma)$ in Section~\ref{sec:general-threshold-choice}.
We first establish the analogue of Proposition~\ref{prop:UCB}, using the same definition of $g_{r,s}$ as in~\eqref{eq:g-definition}.
\begin{proposition}\label{thm:crossing}
Fix any integer $m\geqslant 2$ and any sequences $\mathbf{b}=(b_1,b_2,\dots)$ and $\mathbf{u}=(u_1,u_2,\dots)$ satisfying $0\leqslant b_1\leqslant b_2\leqslant\dots$ and $\frac13\geqslant u_1\geqslant u_2\geqslant\dots>0$. Then, for any $d\geqslant m$, $\theta\in\R^d$, and any $\Sigma$, $\sigma$ and $\tau$ satisfying~\eqref{eqn:assume_sigmas} and~\eqref{eq:contrast-upper}, if $\emult_{\mathbf{u}}(\theta,\Sigma)=m$, it holds that
\begin{equation}\label{eq:general-probability-constraints}
 \sum_{k=\ell}^{r-1}\binom{r-k}{s}\Pp_{\theta,\Sigma}\{\mh^\tau(X)=k\}\leqslant g_{r,s}(u_{r-1},b_\ell),
 \qquad 2\leqslant r\leqslant m,\quad \ell\in[r-1],\quad s\in[r-\ell].
\end{equation}
\end{proposition}

\noindent Since~\eqref{eq:general-probability-constraints} gives the same constraints as~\eqref{eq:probability-constraints}, the proof of Corollary~\ref{cor:em-ucb} applies directly, giving, for every $d\geqslant m>1$, $\theta\in\R^d$, and any $\Sigma$, $\sigma$ and $\tau$ satisfying~\eqref{eqn:assume_sigmas} and~\eqref{eq:contrast-upper},
\begin{equation}\label{eq:general-UCB}
 \textnormal{If $\emult_{\mathbf{u}}(\theta,\Sigma)=m$, then}\qquad
 \Pp_{\theta,\Sigma}\{\mh^\tau(X)<m\}\leqslant\mathsf{LP}_m(\mathbf{b},\mathbf{u}),
\end{equation}
where $\mathsf{LP}_m(\mathbf{b},\mathbf{u})$ is defined exactly as in~\eqref{eqn:define_LP}.

\subsection{Choosing the thresholds}\label{app:general-thresholds}
Fix $\alpha\in(0,1/2]$ and $\kappa\geqslant1$. Let $\eta_\alpha$ be as in~\eqref{eq:ind-calibration} and $E_m$ be as in~\eqref{eq:define_Em} for $m\geqslant2$.

In Lemma~\ref{lem:fixed-error} below, we show that $E_m$ bounds the noncoverage probability for the winner within a fixed set of $m\geqslant2$ coordinates, and that $E_m$ is non-increasing in $m$. Since $E_2\leqslant3\bPhi(s_2(\alpha))<\alpha$, we have $\alpha-E_2>0$.
Fix any sequence $\mathbf{u}$ satisfying~\eqref{eq:general-calibration}. Starting with $b_0=0$, define recursively for $m=1,2,\dots$,
\begin{equation}\label{eq:general-threshold-recursion}
 b_m=\min\left\{b\geqslant b_{m-1}:\mathsf{LP}_{m+1}((b_1,\dots,b_{m-1},b),\mathbf{u})\leqslant\alpha-E_{m+1}-u_{m+1}\right\}.
\end{equation}
These thresholds depend only on $\alpha$, $\kappa$, and $\mathbf{u}$.

\begin{corollary}\label{cor:general-choose-thresholds}
For any sequence $\mathbf{u}$ satisfying~\eqref{eq:general-calibration}, the thresholds in~\eqref{eq:general-threshold-recursion} are well-defined for every $m\geqslant1$ (i.e., the set is nonempty and the minimum exists). Consequently, the thresholds $b_m$ defined in~\eqref{eq:general-threshold-recursion} satisfy
\begin{equation}\label{eq:general-threshold-validity}
 \textnormal{If $\emult_{\mathbf{u}}(\theta,\Sigma)=m$, then}\qquad
 \Pp_{\theta,\Sigma}\{\mh^\tau(X)<m\}\leqslant\alpha-E_m-u_m,
\end{equation}
for all $d\geqslant m\geqslant2$, all $\theta\in\R^d$, and all $\Sigma$, $\sigma$ and $\tau$ satisfying~\eqref{eqn:assume_sigmas} and~\eqref{eq:contrast-upper}.
\end{corollary}

\noindent Corollary~\ref{cor:general-choose-thresholds} shows that the same thresholds satisfy~\eqref{eq:general-threshold-validity} simultaneously for all choices of contrast bounds satisfying~\eqref{eq:contrast-upper}. We use these thresholds in our experiment in Section~\ref{sec:climate}, with the computational shortcut described below. Since $\tau_{ij}\leqslant\sigma_i+\sigma_j$, we have $\mh^\tau(X)\leqslant\mh(X)$ and hence $\Cgap^\tau(X)\subseteq\Cgap(X)$. Thus, additional covariance information can yield narrower confidence intervals without changing the thresholds.

\subsubsection{Asymptotic scaling of the thresholds}
As for the setting of independent noise, we can again calculate an upper bound on the $b_m$'s:
\begin{proposition}\label{prop:bm_upper_bd_general}
    Fix any sequence $\mathbf{u}$ satisfying~\eqref{eq:general-calibration}. Then the thresholds $b_1,b_2,\dots$ defined in~\eqref{eq:general-threshold-recursion} satisfy
    \[b_m\leqslant\max\{b_{m-1},b_m^*\}\quad \textnormal{for all $m\geqslant1$},\]
    where $b_m^*>0$ is the unique value satisfying
    \[
    g_{m+1,1}(u_m,b_m^*)=u_m-u_{m+1},
    \]
    and obeys the same upper bound as in Proposition~\ref{prop:bm_upper_bd}.
\end{proposition}

\noindent Recall that $b_m$ depends on $\alpha$, $\kappa$, and $\mathbf{u}$, while $b_m^*$ depends only on $u_m$ and $u_{m+1}$.

In particular, if we choose $u_m=u_1/\sqrt m$ (as we do in our experiments), then $b_m\lesssim\sqrt{\log m}$ by the same argument as in the independent case and this scaling is optimal. Indeed, for any fixed $t\in(0,1/2)$, we can apply the example in Proposition~\ref{prop:bm_scaling_optimal} with $\Sigma=I_{d_m}$, $\sigma_i=1$ and $\tau_{ij}=2$, in which case
\[
 \frac{\mathsf{Gap}_m^\tau(X^{(m)})}{\sqrt{\log m}}
 =\frac{X^{(m)}_{(1)}-X^{(m)}_{(m+1)}}{2\sqrt{\log m}}\pto\frac{1}{\sqrt2}.
\]
Thus, by the same subsequence argument as in the proof of Proposition~\ref{prop:bm_scaling_optimal}, if $\liminf_{m\to\infty}b_m/\sqrt{\log m}<1/\sqrt2$, then
\[
 \limsup_{m\to\infty}\Pp_{\theta^{(m)},I_{d_m}}\{\mh^\tau(X^{(m)})\leqslant m\}=1,
\]
even though $\emult_t(\theta^{(m)},I_{d_m})>m$.

\subsubsection{A computational shortcut}
As before, to avoid the computational cost of computing the optimal $b_m$ as in~\eqref{eq:general-threshold-recursion} for large $m$, we can apply a mixed strategy, as follows: for some fixed $m_0\geqslant1$,
\begin{equation}\label{eqn:define_thresholds_with_tail_general}
\textnormal{Define $b_1,\dots,b_{m_0}$ as in~\eqref{eq:general-threshold-recursion}, then set $b_m=\max\{b_{m-1},b_m^*\}$ for all $m=m_0+1,m_0+2,\dots$.}
\end{equation}
Since $\mh^\tau(X)$ is non-decreasing in $\mathbf{b}$, the result of Corollary~\ref{cor:general-choose-thresholds} holds for this choice of thresholds, as well. In our real data experiment in Section~\ref{sec:climate}, we use $m_0=200$ and $u_m=u_1/\sqrt m$, with $u_1$ defined in~\eqref{eq:general-calibration}.

\subsection{Proof of Part (i)}\label{app:general-coverage-proof}
Fix $\alpha\in(0,1/2]$, $\kappa\geqslant1$ and a sequence $\mathbf{u}$ satisfying~\eqref{eq:general-calibration}. For each $d$, $\sigma$ and $\Sigma$ satisfying~\eqref{eqn:assume_sigmas}, fix a choice of $\tau$ satisfying~\eqref{eq:contrast-upper}. Suppose that a sequence of thresholds $0\leqslant b_1\leqslant b_2\leqslant\dots$ satisfies~\eqref{eq:general-threshold-validity} for every such model and every $\theta\in\R^d$ (given this choice of $\tau$). For $d=1$, coverage is immediate. For $d\geqslant2$, we will distinguish between two cases, depending on whether $\emult_{\mathbf{u}}(\theta,\Sigma)=1$ or $\geqslant2$.

\subsubsection{Case 1: effective multiplicity 1}
We first show that~\eqref{eq:general-threshold-validity} implies
\[
 b_1\geqslant\bPhi^{-1}(\eta_\alpha/2)+\bPhi^{-1}(\eta_\alpha).
\]
Note that $E_2\geqslant1-\sqrt{1-\alpha}$ by~\eqref{eq:define_Em}, since $3\bPhi(s_2(\alpha))\geqslant1-\sqrt{1-\alpha}$ and $-\frac12\log(1-\alpha)\geqslant1-\sqrt{1-\alpha}$. Thus $\alpha-E_2\leqslant\eta_\alpha$.

Consider the two-dimensional model $X=(\delta+Z,-\delta-Z)$, where $Z\sim N(0,1)$ and $0<\delta<\bPhi^{-1}(\eta_\alpha/2)$. Taking $\sigma_1=\sigma_2=1$, this model satisfies~\eqref{eqn:assume_sigmas} for every $\kappa\geqslant1$. Moreover, since $\sqrt{\Var(X_1-X_2)}=2=\sigma_1+\sigma_2$, we necessarily have $\tau_{12}=2$ by~\eqref{eq:contrast-upper}. Since
\[
 \Pp_{\theta,\Sigma}\{J=2\}=\bPhi(\delta)>\eta_\alpha/2\geqslant u_1,
\]
we have $\emult_{\mathbf{u}}(\theta,\Sigma)=2$. Moreover, $\mathsf{Gap}_1^\tau(X)=|\delta+Z|$, so by~\eqref{eq:general-threshold-validity},
\[
 \bPhi(b_1-\delta)\leqslant\Pp_{\theta,\Sigma}\{\mh^\tau(X)=1\}
 \leqslant\alpha-E_2-u_2<\eta_\alpha.
\]
Letting $\delta\uparrow\bPhi^{-1}(\eta_\alpha/2)$ gives the desired lower bound on $b_1$.

Now suppose $\emult_{\mathbf{u}}(\theta,\Sigma)=1$, i.e., $\emult_{u_1}(\theta,\Sigma)=1$, so some fixed $j\in[d]$ satisfies $\Pp_{\theta,\Sigma}\{J\ne j\}\leqslant u_1\leqslant\eta_\alpha/2$. If $\Sigma_{jj}=0$, coordinate $j$ is covered whenever it wins, and the noncoverage probability is at most $u_1<\alpha$. Otherwise, write $Z=(X_j-\theta_j)/\sqrt{\Sigma_{jj}}$, and define the events
\begin{align*}
 A_j&=\{|Z|\leqslant s_2(\alpha),\ J\ne j\},\\
 B_j&=\{s_1(\alpha)<|Z|\leqslant s_2(\alpha),\ J=j,\ \mathsf{Gap}_1^\tau(X)\geqslant b_1\}.
\end{align*}
On the event $\{|Z|\leqslant s_2(\alpha),J=j\}\setminus B_j$, we have $|X_j-\theta_j|\leqslant\sigma_j s_{\mh^\tau(X)}(\alpha)$, since $\sqrt{\Sigma_{jj}}\leqslant\sigma_j$. Thus
\begin{align*}
 \Pp_{\theta,\Sigma}\{\theta_J\in \Cgap^\tau(X)\}
 &\geqslant\Pp_{\theta,\Sigma}\{|Z|\leqslant s_2(\alpha),J=j\}
 -\Pp_{\theta,\Sigma}\{B_j\}\\
 &=\sqrt{1-\alpha}-\Pp_{\theta,\Sigma}\{A_j\cup B_j\}.
\end{align*}
We use the following lemma.
\begin{lemma}\label{thm:singleton-general}
Fix any $\alpha\in(0,1/2]$ and any $d\geqslant2$. Under~\eqref{eqn:assume_sigmas} and~\eqref{eq:contrast-upper}, if a fixed $j$ satisfies $\Sigma_{jj}>0$ and $\Pp_{\theta,\Sigma}\{J\ne j\}\leqslant\eta_\alpha/2$, then, for every $b_1\geqslant \bPhi^{-1}(\eta_\alpha/2)+\bPhi^{-1}(\eta_\alpha)$, with $A_j$ and $B_j$ defined above,
\begin{equation}\label{eq:compensation-general}
 \Pp_{\theta,\Sigma}\{A_j\cup B_j\}\leqslant\eta_\alpha.
\end{equation}
\end{lemma}
Applying the lemma and using $\sqrt{1-\alpha}-\eta_\alpha=1-\alpha$ completes the proof of coverage in this case.

\subsubsection{Case 2: higher effective multiplicity}
Suppose $\emult_{\mathbf{u}}(\theta,\Sigma)=m\geqslant 2$. Then $\emult_{u_m}(\theta,\Sigma)=m$, since $m-1<\emult_{u_{m-1}}(\theta,\Sigma)\leqslant\emult_{u_m}(\theta,\Sigma)\leqslant m$.
By definition of effective multiplicity, we can choose a fixed $S\subseteq[d]$ with $|S|=m$ and $\Pp_{\theta,\Sigma}\{J\notin S\}\leqslant u_m$. Let $J_S=\argmax_{i\in S}X_i$.

As in the independent case, we use a sharper bound on the noncoverage probability for the winner within $S$.
\begin{lemma}\label{lem:fixed-error}
Under~\eqref{eqn:assume_sigmas}, for every fixed $S\subseteq[d]$ with $1\leqslant|S|\leqslant m$ and $m\geqslant2$,
\begin{equation}\label{eq:fixed-error}
 \Pp_{\theta,\Sigma}\{|X_{J_S}-\theta_{J_S}|>\sigma_{J_S}s_m(\alpha)\}
 \leqslant E_m,
\end{equation}
where $E_m$ is defined in~\eqref{eq:define_Em}. Moreover, $E_m$ is non-increasing in $m$.
\end{lemma}
On the event $\{J\in S,\mh^\tau(X)\geqslant m\}$, we have $J=J_S$ and the reported radius is at least $\sigma_Js_m(\alpha)$. Consequently,
\begin{align}\label{eq:general-error-decomposition}
 \Pp_{\theta,\Sigma}\{\theta_J\notin \Cgap^\tau(X)\}
 &\leqslant\Pp_{\theta,\Sigma}\{|X_{J_S}-\theta_{J_S}|>\sigma_{J_S}s_m(\alpha)\}
 +\Pp_{\theta,\Sigma}\{J\notin S\}+\Pp_{\theta,\Sigma}\{\mh^\tau(X)<m\}\notag\\
 &\leqslant E_m+u_m+\Pp_{\theta,\Sigma}\{\mh^\tau(X)<m\}\notag\\
 &\leqslant E_m+u_m+(\alpha-E_m-u_m)=\alpha,
\end{align}
where the second inequality follows from Lemma~\ref{lem:fixed-error} along with the definition of effective multiplicity, and the third follows from~\eqref{eq:general-threshold-validity}.

\subsection{Proof of Part (ii)}
Part (ii) follows directly from $\mh^\tau(x)\leqslant d$ and $s_m(\alpha)\leqslant s_d(\alpha)$ for $m\leqslant d$.

\subsection{Proof of Part (iii)}\label{app:shifts}
Suppose $\Sigma\in\calK(\kappa,\rho;\sigma)$ as defined in~\eqref{eq:contrast-lower}, with the given variance bounds $\sigma_1^2,\dots,\sigma_d^2$. Let $t\in(0,1)$ and suppose $\emult_t(\theta,\Sigma)\leqslant k<d$. Choose a fixed $S\subseteq[d]$ with $|S|=k$ and $\Pp_{\theta,\Sigma}\{J\notin S\}\leqslant t$. Write $T=\max_{i\ne j}\tau_{ij}$. If $\max_{i\in S}X_i-\max_{i\notin S}X_i\geqslant b_kT$, then $J\in S$ and every coordinate outside $S$ has normalized gap at least $b_k$. Hence $\mathsf{Gap}_k^\tau(X)\geqslant b_k$, and so
\[
 \mh^\tau(X)>k\quad\Longrightarrow\quad
 \max_{i\in S}X_i-\max_{i\notin S}X_i<b_kT.
\]
Set
\[
 A=\left\{x:\max_{i\in S}x_i<\max_{i\notin S}x_i\right\},\qquad
 B=\left\{x:\max_{i\in S}x_i<\max_{i\notin S}x_i+b_kT\right\}.
\]
Then $\Pp_{\theta,\Sigma}\{X\in A\}\leqslant t$ and $B=A+b_kT\ones_S$.

Let $P_d=I_d-d^{-1}\ones\ones^\top$ be the orthogonal projection onto $\ones^\perp$, and write $\Gamma=P_d\Sigma P_d$. Both $A$ and $B$ are invariant to adding a constant to all coordinates. Thus $B=A+h$, where $h=b_kTP_d\ones_S$, and membership in $A$ or $B$ depends only on $P_dX$. Since $\Sigma\in\calK(\kappa,\rho;\sigma)$, $\Gamma$ is positive definite on $\ones^\perp$, with all eigenvalues on this subspace at least $\rho(\min_i\sigma_i)^2$. Consequently,
\[
 h^\top\Gamma^{-1}h\leqslant\frac{\|h\|_2^2}{\rho(\min_i\sigma_i)^2}
 \leqslant\frac{b_k^2T^2 k}{\rho(\min_i\sigma_i)^2},
\]
where the inverse is taken on $\ones^\perp$. Applying $\Gamma^{-1/2}$ on this subspace to $P_dX$ gives a Gaussian vector with identity covariance on $\ones^\perp$, and the sets $A$ and $B$ after projection and transformation differ by a shift of length $\sqrt{h^\top\Gamma^{-1}h}$. By the Gaussian shift inequality~\eqref{eqn:Gaussian_shift},
\begin{align*}
 \Pp_{\theta,\Sigma}\{\mh^\tau(X)>k\}
 \leqslant\Pp_{\theta,\Sigma}\{X\in B\}
 \leqslant\Phi\left\{\Phi^{-1}(t)+\frac{b_kT}{\min_i\sigma_i}\sqrt{k/\rho}\right\}.
\end{align*}
By~\eqref{eq:contrast-upper} and~\eqref{eqn:assume_sigmas}, we have $T\leqslant2\max_i\sigma_i\leqslant2\kappa\min_i\sigma_i$, so for $\Sigma\in\calK(\kappa,\rho;\sigma)$,
\[
 \Pp_{\theta,\Sigma}\{\mh^\tau(X)>k\}
 \leqslant\Phi\left\{\Phi^{-1}(t)+2\kappa b_k\sqrt{k/\rho}\right\}.
\]

\section{Additional proofs for general Gaussian covariance}\label{app:general-lemmas}

\subsection{Proof of Lemma~\ref{thm:singleton-general}}\label{app:conditional-geometry}
Recall that $Z=(X_j-\theta_j)/\sqrt{\Sigma_{jj}}$.

\paragraph{Step 1: bound the conditional probability of a large gap.}
Define
\[
 F(z)=\Pp\{J=j\mid Z=z\},\qquad
 F_{b_1}(z)=\Pp\{J=j,\mathsf{Gap}_1^\tau(X)\geqslant b_1\mid Z=z\}.
\]
By Gaussian regression, we can write
\[
 X_i-\theta_i=\frac{\Sigma_{ij}}{\sqrt{\Sigma_{jj}}}Z+\ell_i^\top W,
 \qquad i\ne j,
\]
where $W$ is standard Gaussian and independent of $Z$. Conditional on $Z=z$, the event $J=j$ is given by the inequalities
\[
 \ell_i^\top W\leqslant\theta_j-\theta_i+
 \frac{\Sigma_{jj}-\Sigma_{ij}}{\sqrt{\Sigma_{jj}}}z,
 \qquad i\ne j,
\]
with strict inequalities for indices having higher priority than $j$. These inequalities define a convex set in $(z,w)$, so Pr\'ekopa's theorem~\citep{prekopa1973} implies that $F$ is log-concave.

For $F_{b_1}(z)$, we require $X_j-X_i\geqslant b_1\tau_{ij}$ for every $i\ne j$, which already ensures $J=j$ since $b_1>0$.

Write $q(z)=1-F(z)$. For $b\geqslant0$, let $h_b(v)=\Phi(\Phi^{-1}(v)+b)$ for $0<v<1$, with $h_b(0)=0$ and $h_b(1)=1$. This function is increasing and concave, since $h_b'(v)=\exp\{-b\Phi^{-1}(v)-b^2/2\}$.

By~\eqref{eq:contrast-upper}, each contrast $(X_j-X_i)/\tau_{ij}$ is $1$-Lipschitz in $(Z,W)$, since the norm of its linear coefficient is $\sqrt{\Var(X_j-X_i)}/\tau_{ij}\leqslant1$. If all these contrasts are at least $b_1$ at $(z,w)$, they are strictly positive at $(t,w')$ whenever $(z-t)^2+\|w-w'\|_2^2<b_1^2$. Thus, if $(z-t)^2+r^2\leqslant b_1^2$, the $a$-enlargement of the set defining $F_{b_1}(z)$ is contained in the set defining $F(t)$ for every $0<a<r$. Applying~\eqref{eqn:Gaussian_iso_ineq} and letting $a\uparrow r$ gives $F(t)\geqslant h_r(F_{b_1}(z))$. Since $h_r$ is increasing and $h_r(1-h_r(v))=1-v$, it follows that
\begin{equation}\label{eq:erosion}
 1-F_{b_1}(z)\geqslant h_r(q(t))
 \qquad\text{whenever }r>0,\quad (z-t)^2+r^2\leqslant b_1^2.
\end{equation}

Write $x=\bPhi^{-1}(\eta_\alpha)$ and $y=\bPhi^{-1}(\eta_\alpha/2)$. As shown at the beginning of Appendix~\ref{app:singleton-proof}, $s_2(\alpha)\leqslant\sqrt2 x$. Since $0<x<y$, we have
\[
 b_1^2\geqslant(x+y)^2\geqslant 2x^2+y^2\geqslant s_2(\alpha)^2+y^2.
\]
Thus we may take $r=b_1$ in~\eqref{eq:erosion} when $t=z$, and $r=y$ whenever $|z-t|\leqslant s_2(\alpha)$.

\paragraph{Step 2: compare the two probabilities.}
Since $\Pp\{s_1(\alpha)<|Z|\leqslant s_2(\alpha)\}=\eta_\alpha$, it suffices to show that
\[
 \Pp\{A_j\}=\int_{-s_2(\alpha)}^{s_2(\alpha)}q(z)\phi(z)\,\mathsf{d}z
 \leqslant\int_{s_1(\alpha)<|z|\leqslant s_2(\alpha)}\{1-F_{b_1}(z)\}\phi(z)\,\mathsf{d}z
 =\eta_\alpha-\Pp\{B_j\}.
\]
If $q(0)\geqslant\eta_\alpha/2$, then~\eqref{eq:erosion} with $t=0$ gives $1-F_{b_1}(z)\geqslant h_y(\eta_\alpha/2)=1/2$ throughout $|z|\leqslant s_2(\alpha)$. The claim follows since $\Pp\{A_j\}\leqslant\Pp\{J\ne j\}\leqslant\eta_\alpha/2$.

Suppose now that $q(0)<\eta_\alpha/2$. We prove the inequality separately on each side of zero. On the negative side we need
\begin{equation}\label{eq:scalar-compensation}
 \int_{-s_2(\alpha)}^0 q(z)\phi(z)\,\mathsf{d}z
 \leqslant\int_{-s_2(\alpha)}^{-s_1(\alpha)}\{1-F_{b_1}(z)\}\phi(z)\,\mathsf{d}z.
\end{equation}

By log-concavity of $F$, the maximum of $q$ on any closed bounded interval occurs at an endpoint. In particular, if $z<t<0$ and $q(t)>q(0)$, then $q(z)\geqslant q(t)$ by applying this observation to $[z,0]$. To bound $q$ on $[-s_1(\alpha),0]$ and $1-F_{b_1}$ on $[-s_2(\alpha),-s_1(\alpha))$, respectively, set
\[
 v=\max\{q(-s_1(\alpha)),q(0)\},\qquad
 c=\min\left\{\frac{\sqrt{1-\alpha}}{\eta_\alpha}v,1-v\right\}.
\]
Note that $c\leqslant1-\eta_\alpha$ by the first term if $v\leqslant\eta_\alpha$ (since $\sqrt{1-\alpha}\leqslant1-\eta_\alpha$) and by the second otherwise. We claim that for $-s_2(\alpha)\leqslant z<-s_1(\alpha)$,
\begin{equation}\label{eq:scalar-unit}
 1-F_{b_1}(z)\geqslant c,\qquad h_{b_1}(v)\geqslant c.
\end{equation}
If $v\leqslant\eta_\alpha/2$, apply~\eqref{eq:erosion} with $r=y$ and $t$ the endpoint attaining $v$. Since $b_1\geqslant y$, both quantities are at least $h_y(v)\geqslant v/\eta_\alpha$ by concavity and $h_y(\eta_\alpha/2)=1/2$. Otherwise $q(-s_1(\alpha))=v>q(0)$, so $q(z)\geqslant v$. By~\eqref{eq:erosion} with $t=z$, both quantities are then at least $h_{b_1}(\eta_\alpha/2)\geqslant1-\eta_\alpha$.

If $q(z)\geqslant1-c$ at any such $z$, then $q(z)\geqslant\eta_\alpha>q(0)$, so $q(t)\geqslant1-c$ for all $t<-s_2(\alpha)$. Hence
\[
 \int_{-s_2(\alpha)}^0 q(z)\phi(z)\,\mathsf{d}z
 \leqslant\frac{\eta_\alpha}{2}-(1-c)\bPhi(s_2(\alpha))
 \leqslant\frac{\eta_\alpha}{2}c,
\]
where we used $\Pp\{J\ne j\}\leqslant\eta_\alpha/2\leqslant\bPhi(s_2(\alpha))$. This proves~\eqref{eq:scalar-compensation} by~\eqref{eq:scalar-unit}.

Otherwise $q(z)<1-c$ throughout $[-s_2(\alpha),-s_1(\alpha))$. Since $q(0)<1-c$, the endpoint bound on $[-s_2(\alpha),0]$ gives $v<1-c$, so $c=\sqrt{1-\alpha}\,v/\eta_\alpha$.

By~\eqref{eq:scalar-unit} and the identity $h_b(1-h_b(v))=1-v$, we have $h_{b_1}(1-c)\geqslant1-v$. Concavity therefore gives $h_{b_1}(u)-u\geqslant c-v$ for $v\leqslant u\leqslant1-c$. Using~\eqref{eq:erosion} with $t=z$ when $q(z)\geqslant v$ and~\eqref{eq:scalar-unit} otherwise, we obtain
\[
 1-F_{b_1}(z)-q(z)\geqslant c-v,\qquad -s_2(\alpha)\leqslant z<-s_1(\alpha).
\]
Integrating proves~\eqref{eq:scalar-compensation}, since
\[
 \frac{\eta_\alpha}{2}(c-v)=\frac{1-\alpha}{2}v
 \geqslant\int_{-s_1(\alpha)}^0 q(z)\phi(z)\,\mathsf{d}z.
\]
Applying the same argument to $q(-z)$ and $F_{b_1}(-z)$ and adding the two inequalities proves~\eqref{eq:compensation-general}.

\subsection{Proof of Lemma~\ref{lem:fixed-error}}\label{app:fixed-set}
We first prove that
\begin{equation}\label{eq:general-fixed-error-sharp}
 \Pp_{\theta,\Sigma}\{|X_{J_S}-\theta_{J_S}|>\sigma_{J_S}s_m(\alpha)\}
 \leqslant(m+1)\bPhi(s_m(\alpha))-\bPhi(\kappa s_m(\alpha)).
\end{equation}
\paragraph{Step 1: the case of two coordinates.}
Let $(Y_1,Y_2)$ be centered jointly Gaussian with $\Var(Y_i)\leqslant\sigma_i^2$. For any fixed $c\in\R$, let $K=1$ if $Y_1-Y_2\geqslant c$ and $K=2$ otherwise. We first show that for $s\geqslant1$,
\begin{equation}\label{eq:pair-error}
 \Pp\{|Y_K|>\sigma_K s\}
 \leqslant3\bPhi(s)-\bPhi\left(s\frac{\max(\sigma_1,\sigma_2)}{\min(\sigma_1,\sigma_2)}\right).
\end{equation}
The bound holds for either deterministic rule for resolving ties. We may assume $\sigma_1\geqslant\sigma_2$ by relabeling the coordinates (and changing the sign of $c$ if necessary). Write $D=Y_1-Y_2$. If $\Var(D)=0$, selection is deterministic, and the error probability is at most $2\bPhi(s)$. Otherwise, writing $f_D$ for the density of $D$, Gaussian regression gives
\[
 Y_i\mid D=x\sim N(\beta_i x,\omega^2),\qquad i=1,2,
\]
where the conditional variance is the same for both coordinates because their regression residuals coincide, and
\[
 \beta_1-\beta_2=1,\qquad
 \beta_1^2-\beta_2^2=\frac{\Var(Y_1)-\Var(Y_2)}{\Var(D)}.
\]
Let $g_i(x)=\Pp\{|Y_i|>\sigma_i s\mid D=x\}$. The functions $g_i$ are even, and
\[
 T(c):=\Pp\{|Y_K|>\sigma_Ks\}
 =\int_c^\infty g_1(x)f_D(x)\,\mathsf{d}x+\int_{-\infty}^c g_2(x)f_D(x)\,\mathsf{d}x.
\]
If $\Var(Y_1)<\Var(Y_2)$, then $|\beta_1|<|\beta_2|$ and $\sigma_1\geqslant\sigma_2$, so $g_1\leqslant g_2$ and $T(c)\leqslant\Pp\{|Y_2|>\sigma_2s\}\leqslant2\bPhi(s)$. If $\Var(Y_2)=0$, we also have $T(c)\leqslant2\bPhi(s)$ by the marginal bound for $Y_1$.

Suppose then that $\Var(Y_1)\geqslant\Var(Y_2)>0$. Since $|\beta_1|\geqslant|\beta_2|$,
\[
 g_1(x)\geqslant\Pp\{|Y_2|>\sigma_1s\mid D=x\},\qquad
 \{g_2(x)-g_1(x)\}_+\leqslant\Pp\{\sigma_2s<|Y_2|\leqslant\sigma_1s\mid D=x\}.
\]
By symmetry, $T(0)\leqslant2\bPhi(s)$. For $c\geqslant0$, we have
\[
 T(c)=T(0)+\int_0^c(g_2(x)-g_1(x))f_D(x)\,\mathsf{d}x,
\]
while for $c<0$,
\[
 T(c)=\Pp\{|Y_1|>\sigma_1s\}+\int_{-\infty}^c(g_2(x)-g_1(x))f_D(x)\,\mathsf{d}x.
\]
Since $g_2-g_1$ and $f_D$ are even, both cases give
\begin{align*}
 T(c)&\leqslant2\bPhi(s)+\frac12\int_\R\{g_2(x)-g_1(x)\}_+f_D(x)\,\mathsf{d}x\\
 &\leqslant2\bPhi(s)+\frac12\Pp\{\sigma_2s<|Y_2|\leqslant\sigma_1s\}.
\end{align*}
For any $\lambda\geqslant1$, the function $x\mapsto\bPhi(x)-\bPhi(\lambda x)$ is non-increasing on $[1,\infty)$, since $\log\lambda\leqslant(\lambda^2-1)/2$ implies $\lambda\phi(\lambda x)\leqslant\phi(x)$ for $x\geqslant1$. Taking $\lambda=\sigma_1/\sigma_2$ and using $\sigma_2s/\sqrt{\Var(Y_2)}\geqslant s\geqslant1$, we obtain
\[
 \frac12\Pp\{\sigma_2s<|Y_2|\leqslant\sigma_1s\}
 \leqslant\bPhi(s)-\bPhi(\sigma_1s/\sigma_2).
\]
This proves~\eqref{eq:pair-error}.

\paragraph{Step 2: bound the noncoverage probability within $S$.}
If $|S|=1$, the noncoverage probability is at most $2\bPhi(s_m(\alpha))\leqslant(m+1)\bPhi(s_m(\alpha))-\bPhi(\kappa s_m(\alpha))$. For $|S|\geqslant2$, let $j\in S$ have the largest mean within $S$, taking the index with highest priority in case of a tie. Write $Z_i=X_i-\theta_i$, and for each $i\in S$ define
\[
 A_i=\{J_S=i,\ |Z_i|>\sigma_i s_m(\alpha)\}.
\]
For $i\ne j$, the event $J_S=i$ implies $Z_i-Z_j\geqslant\theta_j-\theta_i\geqslant0$. By our choice of $j$, reflecting $Z\mapsto-Z$ takes the event $\{J_S=i,Z_i<-\sigma_i s_m(\alpha)\}$ into $\{J_S\ne i,Z_i>\sigma_i s_m(\alpha)\}$. Hence by symmetry,
\[
 \Pp\{A_i\}\leqslant\Pp\{Z_i>\sigma_i s_m(\alpha)\}\leqslant \bPhi(s_m(\alpha)),\qquad i\ne j.
\]
Fix any $i\in S\setminus\{j\}$. Selection of either $i$ or $j$ within $S$ implies its selection from the pair $(i,j)$. Since $s_m(\alpha)\geqslant s_2(\alpha)>1$ for $\alpha\leqslant1/2$, applying~\eqref{eq:pair-error} to this pair gives
\[
 \Pp\{A_i\}+\Pp\{A_j\}\leqslant3\bPhi(s_m(\alpha))-\bPhi(\kappa s_m(\alpha)).
\]
Combining these bounds yields
\begin{align*}
 \Pp\{|X_{J_S}-\theta_{J_S}|>\sigma_{J_S}s_m(\alpha)\}
 &=\sum_{i\in S}\Pp\{A_i\}\\
 &\leqslant3\bPhi(s_m(\alpha))-\bPhi(\kappa s_m(\alpha))+(|S|-2)\bPhi(s_m(\alpha))\\
 &\leqslant(m+1)\bPhi(s_m(\alpha))-\bPhi(\kappa s_m(\alpha)).
\end{align*}

\paragraph{Step 3: bound the right-hand side of~\eqref{eq:general-fixed-error-sharp}.}
Since $(1+x/2)(1-e^{-x})\leqslant x$ for $x\geqslant0$ (by differentiation), taking $x=-\log(1-\alpha)/m$ gives
\[
 m\bPhi(s_m(\alpha))\leqslant-\frac12\log(1-\alpha)(1-\bPhi(s_m(\alpha))).
\]
Since $\bPhi(s_m(\alpha))-\bPhi(\kappa s_m(\alpha))\leqslant \bPhi(s_m(\alpha))$, we obtain
\[
 (m+1)\bPhi(s_m(\alpha))-\bPhi(\kappa s_m(\alpha))\leqslant-\frac12\log(1-\alpha)
 +\left(1+\frac12\log(1-\alpha)\right)\{\bPhi(s_m(\alpha))-\bPhi(\kappa s_m(\alpha))\}.
\]
We also have $(m+1)\bPhi(s_m(\alpha))-\bPhi(\kappa s_m(\alpha))\leqslant(m+1)\bPhi(s_m(\alpha))$. Combining these two bounds gives~\eqref{eq:fixed-error}.

By the monotonicity of $x\mapsto\bPhi(x)-\bPhi(\kappa x)$ on $[1,\infty)$ established in Step 1, $\bPhi(s_m(\alpha))-\bPhi(\kappa s_m(\alpha))$ is non-increasing in $m$. We next show that $(m+1)\bPhi(s_m(\alpha))$ is non-increasing in $m$. Define $f(x)=(x+1)\{1-(1-\alpha)^{1/x}\}$ for $x\geqslant2$. Then $f'(x)\leqslant0$ is equivalent to $(1-\alpha)^{-1/x}-1+\frac{\log(1-\alpha)}{x}\leqslant-\frac{\log(1-\alpha)}{x^2}$. By Taylor's theorem,
\[
 (1-\alpha)^{-1/x}-1+\frac{\log(1-\alpha)}{x}\leqslant\frac{\{\log(1-\alpha)\}^2(1-\alpha)^{-1/x}}{2x^2}
 \leqslant\frac{\{\log(1-\alpha)\}^2}{2x^2\sqrt{1-\alpha}}\leqslant-\frac{\log(1-\alpha)}{x^2},
\]
where the last inequality holds since $-\log(1-\alpha)\leqslant\log2<2\sqrt{1-\alpha}$. Thus $f$ is non-increasing and so is $(m+1)\bPhi(s_m(\alpha))=f(m)/2$. Since $0<-\log(1-\alpha)/2<1$, both terms in the minimum defining $E_m$ are non-increasing in $m$.

\subsection{Proof of Proposition~\ref{thm:crossing}}\label{app:general-crossing}
If $b_1=0$, then $\mh^\tau(X)=1$, so~\eqref{eq:general-probability-constraints} holds immediately since $g_{r,s}(t,0)=\binom{r-1}{s}$ by~\eqref{eq:g-definition}. Hence we may assume $b_1>0$.

\paragraph{Step 1: partition the indices.}
First suppose $\emult_t(\theta,\Sigma)\geqslant r$ for some $2\leqslant r\leqslant d$ and $t\in(0,\frac13]$. By Lemma~\ref{lem:partition_r}, we can choose a partition $[d]=I_1\cup\dots\cup I_r$ such that $\Pp_{\theta,\Sigma}\{J\in I_j\}\geqslant t/(r-1)$ for each $j=1,\dots,r$. For positive thresholds $b_1,\dots,b_{r-1}$, define
\[
 N_\ell=\sum_{j:J\notin I_j}\ind\left\{X_J-X_i\geqslant b_\ell\tau_{Ji}\textnormal{ for every }i\in I_j\right\},\qquad \ell\in[r-1].
\]

\paragraph{Step 2: bound the expectations of $\binom{N_\ell}{s}$.}
Write $\Sigma=AA^\top$ and $X=\theta+AW$, where $W\sim N(0,I_d)$, and let $a_i^\top$ be row $i$ of $A$. By~\eqref{eq:contrast-upper}, $\|a_i-a_j\|_2\leqslant\tau_{ij}$.
For any nonempty proper subset $S\subset[r]$, write $I_S=\bigcup_{j\in S}I_j$ and $B_S=\{w:J(\theta+Aw)\in I_S\}$. Suppose that at $W=w$ all the groups indexed by $S$ are counted by $N_\ell$. For any $w'\in B_S$, write $i=J(\theta+Aw')$ and $j=J(\theta+Aw)$. Then $i\in I_S$, $j\notin I_S$, and
\[
 b_\ell\tau_{ji}\leqslant\theta_j-\theta_i+(a_j-a_i)^\top w
 \leqslant(a_j-a_i)^\top(w-w')\leqslant\tau_{ji}\|w-w'\|_2.
\]
Thus $\dist(w,B_S)\geqslant b_\ell$. Applying~\eqref{eqn:Gaussian_iso_ineq} to $W$ at radii $a<b_\ell$ and taking $a\uparrow b_\ell$ gives
\[
 \Pp_{\theta,\Sigma}\{\textnormal{all groups indexed by $S$ are counted by }N_\ell\}
 \leqslant1-\Phi\left(\Phi^{-1}\left(\sum_{j\in S}q_j\right)+b_\ell\right),
\]
where $q_j=\Pp_{\theta,\Sigma}\{J\in I_j\}$. Summing over all subsets $S\subseteq[r]$ of size $s$ gives
\[
 \Ee_{\theta,\Sigma}\left[\binom{N_\ell}{s}\right]
 \leqslant\sum_{S\subseteq[r],\,|S|=s}\left[1-\Phi\left(\Phi^{-1}\left(\sum_{j\in S}q_j\right)+b_\ell\right)\right]
 \leqslant g_{r,s}(t,b_\ell),
\]
where the last inequality follows from the convexity argument in Step 2 of Appendix~\ref{app:proof-UCB}, since $\min_j q_j\geqslant t/(r-1)$.

\paragraph{Step 3: bound the probabilities $\Pp_{\theta,\Sigma}\{\mh^\tau(X)=k\}$.}
Now suppose $\emult_{\mathbf{u}}(\theta,\Sigma)=m$. For any $2\leqslant r\leqslant m$, we have $\emult_{u_{r-1}}(\theta,\Sigma)\geqslant r$, so we can apply Steps 1 and 2 with $t=u_{r-1}$. On the event $\{\mh^\tau(X)=k\}$, for $k\in[r-1]$, we have $\mathsf{Gap}_k^\tau(X)\geqslant b_k$. Thus at most $k-1$ indices other than $J$ have normalized gaps smaller than $b_k$. Including the group containing $J$, at most $k$ groups fail to be counted by $N_k$, so $N_k\geqslant r-k$. Since the thresholds are non-decreasing, $N_\ell\geqslant N_k\geqslant r-k$ for every $\ell\leqslant k$ on this event. The events $\{\mh^\tau(X)=k\}$ are disjoint, so
\[
 \binom{N_\ell}{s}\geqslant\sum_{k=\ell}^{r-1}\binom{r-k}{s}\ind\{\mh^\tau(X)=k\},
 \qquad \ell\in[r-1],\quad s\in[r-\ell].
\]
Taking expectations and using the bound from Step 2 gives~\eqref{eq:general-probability-constraints}.

\subsection{Proof of Corollary~\ref{cor:general-choose-thresholds}}\label{app:general-proof-choose-thresholds}
Fix $\mathbf{u}$ satisfying~\eqref{eq:general-calibration}. The argument in Appendix~\ref{app:proof-choose-thresholds} up to and including~\eqref{eq:recursive-bound} applies unchanged, since the linear program is the same. In particular, for fixed $b_1,\dots,b_{m-1}$, the objective value is continuous and non-increasing in $b\geqslant b_{m-1}$.

We proceed by induction. For $m=1$, $\mathsf{LP}_1(\mathbf{b},\mathbf{u})=0\leqslant\alpha-E_2-u_1$ by~\eqref{eq:general-calibration}. For $m\geqslant2$, the definition of $b_{m-1}$ and Lemma~\ref{lem:fixed-error} give $\mathsf{LP}_m(\mathbf{b},\mathbf{u})\leqslant\alpha-E_m-u_m\leqslant\alpha-E_{m+1}-u_m$. Thus in either case, by~\eqref{eq:recursive-bound},
\begin{equation}\label{eq:general-recursive-bound}
 \mathsf{LP}_{m+1}((b_1,\dots,b_{m-1},b),\mathbf{u})
 \leqslant\alpha-E_{m+1}-u_m+g_{m+1,1}(u_m,b).
\end{equation}
Since $g_{m+1,1}(u_m,b)\to0$ as $b\to\infty$ and $u_m>u_{m+1}$, the set in~\eqref{eq:general-threshold-recursion} is nonempty and its minimum exists by continuity. This completes the induction. The probability bound follows from~\eqref{eq:general-UCB} and the definition of $b_{m-1}$ in~\eqref{eq:general-threshold-recursion}.

\subsection{Proof of Proposition~\ref{prop:bm_upper_bd_general}}
The existence, uniqueness, and upper bound for $b_m^*$ follow as in the proof of Proposition~\ref{prop:bm_upper_bd}. Taking $b=\max\{b_{m-1},b_m^*\}$ gives $g_{m+1,1}(u_m,b)\leqslant u_m-u_{m+1}$. Hence~\eqref{eq:general-recursive-bound} gives
\[
 \mathsf{LP}_{m+1}((b_1,\dots,b_{m-1},b),\mathbf{u})\leqslant\alpha-E_{m+1}-u_{m+1}.
\]
Thus $b$ is feasible in~\eqref{eq:general-threshold-recursion}, so $b_m\leqslant b$.

\section{Details for comparison with existing methods}\label{app:comparison}
In this section, we give details on the existing methods described in Section~\ref{sec:existing}: simultaneous inference, conditional inference, Hybrid inference, LSI, and Zoom. Recall that in Table~\ref{tab:method-comparison}, we stated that conditional inference and Hybrid inference may fail to satisfy pointwise improvement over simultaneous inference (i.e., do not satisfy the aim~\eqref{eqn:goal_pointwise}), and that all five of these existing methods may fail to adapt to effective multiplicity (i.e., do not satisfy the aim~\eqref{eq:adapt-goal}). Here we give formal results to justify these claims.

In Appendices~\ref{app:comparison-definitions}--\ref{app:monotonicity}, we assume that $X\sim N(\theta,I_d)$, $d>1$, and $0<\alpha\leqslant1/2$, and prove the comparisons in Section~\ref{sec:em-framework} and the monotonicity results discussed in Section~\ref{sec:discussion}. In Appendix~\ref{app:gaussian_assump}, we discuss the role of Gaussianity in these methods and the challenges of extending them to non-Gaussian settings.

\subsection{The procedures of different methods}\label{app:comparison-definitions}
We use the simultaneous interval in \eqref{eq:sim} and the LSI interval in Section~\ref{sec:existing}. For the latter, write
\begin{equation}\label{eq:LSI}
 r_{\mathrm{LSI}}(X)=\min\{s_{|\widehat\Gamma_\nu(X)|}(\alpha-\nu),s_d(\alpha)\},
 \qquad \widehat\Gamma_\nu(X)=\{i:X_i\geqslant X_J-4s_d(\nu)\}.
\end{equation}

\paragraph{Conditional and Hybrid inference.}
For an observation with a unique winner, write $g=X_{(1)}-X_{(2)}>0$. For a candidate mean $X_J+v$, the conditional CDF at $X_J$ is
\[
 F_g(v)=\frac{\Phi(-v)-\Phi(-g-v)}{\bPhi(-g-v)}.
\]
The equal-tailed conditional interval \citep{lee2016} is
\begin{equation}\label{eq:conditional-ci}
 \Ccond(X)=\{X_J+v:\alpha/2\leqslant F_g(v)\leqslant1-\alpha/2\}.
\end{equation}
The CDF $F_g(v)$ is continuous and strictly decreasing in $v$ by the monotone likelihood ratio of the truncated normal family. Its limits as $v\to-\infty$ and $v\to\infty$ are one and zero, respectively, by the Gaussian tail bounds.

For Hybrid inference \citep{andrews2024}, fix $\beta\in(0,\alpha)$. Conditioning additionally on the selected observation being within $s_d(\beta)$ of the candidate mean restricts the selected observation to $[\max\{X_J-g,X_J+v-s_d(\beta)\},X_J+v+s_d(\beta)]$. The corresponding CDF is
\begin{equation}\label{eq:hybrid-cdf}
 H_{g,s_d(\beta)}(v)=\frac{\Phi(-v)-\Phi(\max\{-g-v,-s_d(\beta)\})}
 {\Phi(s_d(\beta))-\Phi(\max\{-g-v,-s_d(\beta)\})},\qquad -s_d(\beta)<v<s_d(\beta).
\end{equation}
The equal-tailed Hybrid interval is
\begin{equation}\label{eq:hybrid-ci}
 \Chyb(X)=\{X_J+v:|v|<s_d(\beta),\ \frac{\alpha-\beta}{2(1-\beta)}\leqslant H_{g,s_d(\beta)}(v)\leqslant1-\frac{\alpha-\beta}{2(1-\beta)}\}.
\end{equation}
Here $H_{g,s_d(\beta)}$ is continuous and strictly decreasing, with limits one and zero as $v\downarrow-s_d(\beta)$ and $v\uparrow s_d(\beta)$, respectively. For a fixed truncation interval containing $X_J$ in its interior, increasing the candidate mean strictly decreases the CDF at $X_J$ by the monotone likelihood ratio property. Both truncation endpoints are non-decreasing in $v$, and increasing either endpoint can only decrease the CDF further. Thus the endpoints of both intervals are uniquely determined by their respective CDF equations. The Hybrid interval has coverage at least $1-\alpha$ and is contained in $[X_J-s_d(\beta),X_J+s_d(\beta)]$ \citep[Propositions~5--6]{andrews2024}.

\paragraph{Zoom inference.}
For a candidate mean vector $\vartheta$, the Zoom test uses coordinatewise tolerances $\max\{r,(\max_i\vartheta_i-\vartheta_j)/2\}$, with $r$ chosen so that the reference rejection probability is $\alpha$. By \citet[Lemma~3.1]{zrnic2025}, to determine whether a candidate value $t$ for $\theta_J$ belongs to the projection, it suffices to consider
\begin{equation}\label{eq:zoom-candidate}
 \vartheta_J=t,\qquad \vartheta_j=\min\{(2X_j+t)/3,t\},\quad j\ne J.
\end{equation}
Under independence, the reference rejection probability at radius $r$ is therefore
\begin{equation}\label{eq:zoom-product}
 p_X(t,r)=1-\{1-2\bPhi(r)\}
 \prod_{j\ne J}\left[1-2\bPhi\left(\max\{r,(t-X_j)_+/3\}\right)\right].
\end{equation}
For fixed $t$, this is continuous and strictly decreasing in $r\geqslant0$, from one to zero (in the limit). Consequently, the projection is
\[
 \widehat C_{\mathrm{Zoom}}(X)=\{t:p_X(t,|X_J-t|)\geqslant\alpha\},
\]
and $\Czoom(X)$ is its interval hull. The projection is closed by continuity and contains $X_J$.

\subsection{Pointwise comparison with simultaneous inference}\label{app:pointwise-comparison}
The simultaneous and LSI intervals satisfy \eqref{eqn:goal_pointwise} by their definitions, and the Cumulative-Gap interval satisfies it by \Cref{thm:identity}. For Zoom, \eqref{eq:zoom-product} gives
\[
 p_X(t,r)\leqslant1-\{1-2\bPhi(r)\}^d.
\]
If $|X_J-t|>s_d(\alpha)$, then $p_X(t,|X_J-t|)<\alpha$, so the projection and its interval hull are contained in $[X_J-s_d(\alpha),X_J+s_d(\alpha)]$.

For the other two methods, fix $R>0$. As $g\downarrow0$,
\begin{align}\label{eq:comparison-small-gap}
 F_g(-R)&=\frac{\Phi(R)-\Phi(R-g)}{\bPhi(R-g)}\longrightarrow0,\notag\\
 H_{g,r}(-R)&=\frac{\Phi(R)-\Phi(R-g)}{\Phi(r)-\Phi(R-g)}\longrightarrow0
 \quad (r>R).
\end{align}
The latter convergence is uniform over $r\geqslant r_0$ for any fixed $r_0>R$, since the denominator is at least $\Phi(r_0)-\Phi(R)>0$ and the displayed expression holds for all sufficiently small $g$. By the strict decrease of the CDFs, the lower endpoint of each interval lies below $X_J-R$ for sufficiently small $g$ (for Hybrid, provided $s_d(\beta)>R$). Taking $R=s_d(\alpha)$, which is strictly smaller than $s_d(\beta)$, proves that both methods can violate \eqref{eqn:goal_pointwise}. Such gaps occur with positive probability under every Gaussian mean vector.

\subsection{Effective multiplicity adaptation under the block-signal model}\label{app:comparison-theorem}
Write $X_i=(\theta_{c,d})_i+Z_i$, where $Z_1,\ldots,Z_d$ are independent standard normal variables. We fix $k$ and let $d>k$ tend to infinity, with $\nu$ and $\beta$ held fixed.

\begin{theorem}[Block-signal comparison]\label{thm:block}
Fix $k\geqslant1$, $c\geqslant 0$, and $0<\nu,\beta<\alpha$. Along \eqref{eq:block}, the following statements hold.
\begin{enumerate}
\item If $c>1$, all signal observations exceed all null observations with probability tending to one,
\[
 \Pp\{J\in [k]\}\longrightarrow1,\qquad
 \Pp\{J=j\}\longrightarrow1/k\quad(j\in [k]),
\]
and $(X_{(1)}-X_{(k+1)})/\Phi^{-1}(1-1/d)\pto c-1$. For every fixed $t\in(0,1/k)$, $\emult_t(\theta_{c,d})=k$ eventually. The Cumulative-Gap interval satisfies
\[
 \Pp\{\Cgap(X)\subseteq[X_J-s_k(\alpha),X_J+s_k(\alpha)]\}\longrightarrow1.
\]
If $0\leqslant c<1$, then $\Pp\{J\in[k]\}\to0$ and, for every fixed $t\in(0,1)$, $\emult_t(\theta_{c,d})/d\to1-t$.
\item The simultaneous radius diverges. 
\item For $k=1$, $\Ccond(X)$ fails containment in $[X_J-s_1(\alpha),X_J+s_1(\alpha)]$ almost surely for every $d>1$, while for $c>1$,
\[
 \inf\Ccond(X)-X_J\pto -s_1(\alpha),\qquad
 \sup\Ccond(X)-X_J\pto s_1(\alpha).
\]
For $k\geqslant2$, $c>1$, and every finite $R>0$,
\begin{equation}\label{eq:conditional-failure}
 \begin{aligned}
 &\liminf_{d\to\infty}\Pp\{\inf\Ccond(X)<X_J-R\}>0,\\
 &\liminf_{d\to\infty}\Pp\{\sup\Ccond(X)-\inf\Ccond(X)>R\}>0.
\end{aligned}
\end{equation}
\item For $k=1$ and $c>1$, the Hybrid interval satisfies
\begin{equation}\label{eq:hybrid-single}
 \inf \Chyb(X)-X_J\pto -s_1\left(\frac{\alpha-\beta}{1-\beta}\right),\qquad
 \sup \Chyb(X)-X_J\pto s_1\left(\frac{\alpha-\beta}{1-\beta}\right)>s_1(\alpha).
\end{equation}
For $k\geqslant2$, $c>1$, and every finite $R>0$,
\begin{equation}\label{eq:hybrid-failure}
\begin{aligned}
 &\liminf_{d\to\infty}\Pp\{\inf\Chyb(X)<X_J-R\}>0,\\
 &\liminf_{d\to\infty}\Pp\{\sup\Chyb(X)-\inf\Chyb(X)>R\}>0.
\end{aligned}
\end{equation}
\item If $1<c<5$, then $|\widehat\Gamma_\nu(X)|\pto\infty$ and $r_{\mathrm{LSI}}(X)\pto\infty$. If $c>5$, then
\[
 \Pp\{\widehat\Gamma_\nu(X)=[k]\}\longrightarrow1,\qquad
 r_{\mathrm{LSI}}(X)\pto s_k(\alpha-\nu)>s_k(\alpha).
\]
For every $c>1$, including $c=5$, $\Pp\{r_{\mathrm{LSI}}(X)>s_k(\alpha)\}\to1$.
\item If $1<c<\sqrt{17}$, then
\begin{equation}\label{eq:zoom-divergence}
 \Pp\!\left\{X_J-\frac{4c}{17}\Phi^{-1}(1-1/d)\in\widehat C_{\mathrm{Zoom}}(X)\right\}\longrightarrow1.
\end{equation}
If $c>\sqrt{17}$, then for every $\varepsilon>0$,
\begin{equation}\label{eq:zoom-weak}
 \Pp\{\Czoom(X)\subseteq[X_J-s_k(\alpha)-\varepsilon,X_J+s_k(\alpha)+\varepsilon]\}
 \longrightarrow1.
\end{equation}
For every $c>1$,
\begin{equation}\label{eq:zoom-exact-failure}
 \liminf_{d\to\infty}\Pp\{\Czoom(X)\nsubseteq[X_J-s_k(\alpha),X_J+s_k(\alpha)]\}
 \geqslant\Pp\!\left\{\max_{j\leqslant k}Z_j-\min_{j\leqslant k}Z_j<4s_k(\alpha)\right\}>0.
\end{equation}
For $k=1$, exact containment fails for every finite sample and every $d>1$.
\end{enumerate}
\end{theorem}

\begin{proof}
\leavevmode\par
\paragraph{Part (i).}
The Mills bounds
\[
 \frac{x}{1+x^2}\phi(x)\leqslant\bPhi(x)\leqslant\frac{\phi(x)}x,\qquad x>0,
\]
and $\bPhi(\Phi^{-1}(1-1/d))=1/d$ give $\Phi^{-1}(1-1/d)\sim\sqrt{2\log d}$ and
\begin{equation}\label{eq:tail-ratio}
 d\bPhi(a\,\Phi^{-1}(1-1/d))\longrightarrow
 \begin{cases}0,&a>1,\\ \infty,&a<1.\end{cases}
\end{equation}
For $a\leqslant0$, the latter assertion follows from $\bPhi(a\,\Phi^{-1}(1-1/d))\geqslant1/2$. By a union bound and independence,
\begin{equation}\label{eq:null-max}
 \frac{\max_{j>k}Z_j}{\Phi^{-1}(1-1/d)}\pto1,
\end{equation}
since for $0<\varepsilon<1$,
\[
 \Pp\{\max_{j>k}Z_j\leqslant(1-\varepsilon)\Phi^{-1}(1-1/d)\}
 \leqslant\exp\{-(d-k)\bPhi((1-\varepsilon)\Phi^{-1}(1-1/d))\}\to0.
\]
Also, for fixed $a<1$, the number of null observations exceeding $a\,\Phi^{-1}(1-1/d)$ is binomial with mean tending to infinity and variance at most its mean, so it diverges in probability. For any fixed $0<\nu<1$, we have
\begin{equation}\label{eq:sim-tail-scale}
 s_d(\nu)/\Phi^{-1}(1-1/d)\longrightarrow1,
\end{equation}
since $\bPhi\{s_d(\nu)\}=\{-\log(1-\nu)+o(1)\}/(2d)$.

Both the minimum and maximum of the $k$ signal observations, divided by $\Phi^{-1}(1-1/d)$, converge in probability to $c$. By \eqref{eq:null-max}, if $c>1$, all signals exceed all nulls with probability tending to one, and
\[
 \frac{X_{(1)}-X_{(k+1)}}{\Phi^{-1}(1-1/d)}\pto c-1.
\]
Exchangeability gives $\Pp\{J=j\}=\Pp\{J\in[k]\}/k\to1/k$ for $j\in[k]$, while the total null winning probability tends to zero. Hence for fixed $0<t<1/k$, the $k$ signals together have winning probability at least $1-t$ for sufficiently large $d$, and no set of $k-1$ indices does. This proves $\emult_t(\theta_{c,d})=k$ eventually. Since $\mathsf{Gap}_k(X)=(X_{(1)}-X_{(k+1)})/\sqrt{2}\pto\infty$ and $b_k$ is bounded independently of $d$, we have $\Pp\{\mh(X)\leqslant k\}\to1$, proving the claim for Cumulative-Gap.

If $0\leqslant c<1$, \eqref{eq:null-max} implies $p_d:=\Pp\{J\in[k]\}\to0$. Each null coordinate wins with probability $(1-p_d)/(d-k)$. Thus, for any fixed $t\in(0,1)$ and sufficiently large $d$,
\[
 \frac{(d-k)(1-t-p_d)}{1-p_d}\leqslant\emult_t(\theta_{c,d})
 \leqslant\left\lceil\frac{(d-k)(1-t)}{1-p_d}\right\rceil.
\]
The lower bound follows by allowing the entire signal winning probability in any candidate set; the upper bound follows by taking a set of null coordinates. Dividing by $d$ proves the claim.

\paragraph{Parts (ii)--(iv).}
By \eqref{eq:sim-tail-scale}, $s_d(\alpha)\to\infty$ and $s_d(\beta)\to\infty$. For conditional inference at any finite gap $g>0$,
\[
 F_g(-s_1(\alpha))=1-\frac{\alpha/2}{\bPhi(s_1(\alpha)-g)}<1-\alpha/2.
\]
Thus the lower endpoint is strictly below $X_J-s_1(\alpha)$. If $k=1$ and $c>1$, part (i) gives $g=X_{(1)}-X_{(2)}\pto\infty$. For each fixed $v$, both $F_g(v)$ and $H_{g,s_d(\beta)}(v)$ converge in probability to $\Phi(-v)$. By bracketing their respective level roots using strict monotonicity, the endpoint offsets from $X_J$ converge in probability to $\pm s_1(\alpha)$ and $\pm s_1\left(\frac{\alpha-\beta}{1-\beta}\right)$, respectively. Since $(\alpha-\beta)/(1-\beta)<\alpha$, this proves the claims for $k=1$.

For $k\geqslant2$ and $c>1$, with probability tending to one the two largest observations are signals, and their gap is the gap between the largest two of $Z_1,\ldots,Z_k$. This latter gap has strictly positive probability of lying in any nonempty open subinterval of $(0,\infty)$. By the Mills bounds in part (i), for $a\in\{1/2,1\}$,
\[
 F_g(-a/g)=1-\frac{\bPhi(a/g)}{\bPhi(a/g-g)}
 \longrightarrow 1-e^{-a}\in(1/4,3/4)
 \qquad\text{as }g\downarrow0.
\]
For any fixed $R>0$, choose a closed interval of positive length in $(0,1/(2R))$ on which both CDF values lie in $(1/4,3/4)$. By~\eqref{eq:hybrid-cdf}, $H_{g,s_d(\beta)}(-a/g)\to F_g(-a/g)$ uniformly over this interval, since $g$ is bounded away from zero and $s_d(\beta)\to\infty$. Since $(\alpha-\beta)/(1-\beta)<\alpha\leqslant1/2$, it follows from~\eqref{eq:conditional-ci} and~\eqref{eq:hybrid-ci} that, for all sufficiently large $d$, whenever $g$ lies in this interval, both $\Ccond(X)$ and $\Chyb(X)$ contain
\[
 [X_J-1/g,X_J-1/(2g)].
\]
Since $1/(2g)>R$, this proves~\eqref{eq:conditional-failure} and~\eqref{eq:hybrid-failure}.

\paragraph{Part (v).}
For $c>1$, part (i) and \eqref{eq:sim-tail-scale} give
\[
 \frac{X_J-4s_d(\nu)}{\Phi^{-1}(1-1/d)}\pto c-4.
\]
If $1<c<5$, choose $a\in(c-4,1)$. With probability tending to one, every null coordinate exceeding $a\,\Phi^{-1}(1-1/d)$ belongs to $\widehat\Gamma_\nu(X)$. The number of such coordinates diverges in probability, and hence both radii in the minimum in \eqref{eq:LSI} diverge. If $c>5$, \eqref{eq:null-max} implies that all nulls are excluded with probability tending to one. For every $c>1$, the range of the signal observations is $O_\Pp(1)$ while $s_d(\nu)\to\infty$, so all signals are retained with probability tending to one. Consequently, for $c>5$, $\widehat\Gamma_\nu(X)=[k]$ with probability tending to one and $r_{\mathrm{LSI}}(X)\pto s_k(\alpha-\nu)$. For every $c>1$, including $c=5$, the two radii in \eqref{eq:LSI} exceed $s_k(\alpha)$ with probability tending to one, since $s_k(\alpha-\nu)>s_k(\alpha)$ and $s_d(\alpha)\to\infty$.

\paragraph{Part (vi).}
For the lower and upper candidates $t=X_J-r$ and $t=X_J+r$, the nonwinning coordinate thresholds in \eqref{eq:zoom-product} are respectively
\begin{equation}\label{eq:zoom-thresholds}
 \max\{r,(X_J-X_j-r)_+/3\},\qquad
 \max\{r,(X_J-X_j+r)/3\}.
\end{equation}
The second is at least the first, and the first is at least $(X_J-X_j)/4$. Thus $p_X(X_J+r,r)\leqslant p_X(X_J-r,r)$.

First suppose $1<c<\sqrt{17}$, and take $R_d=(4c/17)\Phi^{-1}(1-1/d)$. Choose $\varepsilon>0$ such that $(4c/17)^2+(c/17+\varepsilon)^2<1$. By part (i), with probability tending to one,
\[
 X_J-4R_d\leqslant(c/17+\varepsilon)\Phi^{-1}(1-1/d).
\]
Let $N_d$ be the number of null observations exceeding the right hand side. By the Mills bounds,
\[
 \Ee(N_d)\bPhi(R_d)
 =(d-k)\bPhi((c/17+\varepsilon)\Phi^{-1}(1-1/d))\bPhi(R_d)
 =d^{1-(c/17+\varepsilon)^2-(4c/17)^2+o(1)}\to\infty.
\]
Since $N_d$ is binomial with mean tending to infinity, $N_d\bPhi(R_d)\pto\infty$. For the lower candidate $X_J-R_d$, every counted null coordinate has gap at most $4R_d$, so its threshold in \eqref{eq:zoom-thresholds} is $R_d$. Hence, with probability tending to one,
\[
 p_X(X_J-R_d,R_d)\geqslant1-\{1-2\bPhi(R_d)\}^{N_d}\pto1.
\]
In particular, the candidate belongs to the projection with probability tending to one, proving \eqref{eq:zoom-divergence}.

Now suppose $c>\sqrt{17}$. Write $Y_d=\max_{j\leqslant k}X_j$, which is independent of the null observations, and fix $\varepsilon>0$. On $\{J\in[k]\}$ we have $X_J=Y_d$, and by \eqref{eq:zoom-thresholds}, for every $r\geqslant s_k(\alpha)+\varepsilon$,
\begin{align}\label{eq:zoom-lower-uniform}
 p_X(Y_d+r,r)&\leqslant p_X(Y_d-r,r)\notag\\
 &\leqslant1-\{1-2\bPhi(s_k(\alpha)+\varepsilon)\}^k
       +\sum_{j>k}2\bPhi((Y_d-X_j)/4).
\end{align}
The first term on the last line is strictly smaller than $\alpha$. For the second term, by independence and Gaussian convolution,
\[
 \Ee\{2\bPhi((Y_d-X_j)/4)\mid Y_d\}=2\bPhi(Y_d/\sqrt{17}),\qquad j>k.
\]
Choose $\delta>0$ with $c-\delta>\sqrt{17}$. On $Y_d\geqslant(c-\delta)\Phi^{-1}(1-1/d)$, the conditional expectation of the sum is at most
\[
 2d\bPhi((c-\delta)\Phi^{-1}(1-1/d)/\sqrt{17})\longrightarrow0
\]
by \eqref{eq:tail-ratio}. Since $Y_d/\Phi^{-1}(1-1/d)\pto c$, Markov's inequality implies that the sum converges to zero in probability. Also $\Pp\{J\in[k]\}\to1$. Hence with probability tending to one the bound in \eqref{eq:zoom-lower-uniform} is strictly below $\alpha$ for every $r\geqslant s_k(\alpha)+\varepsilon$, which proves \eqref{eq:zoom-weak}.

Finally, suppose $c>1$. On the event
\[
 \{J\in[k],\ \max_{j\leqslant k}Z_j-\min_{j\leqslant k}Z_j<4s_k(\alpha)\},
\]
the $k$ signal thresholds for $t=X_J-s_k(\alpha)$, $r=s_k(\alpha)$ all equal $s_k(\alpha)$. These $k$ coordinates alone have rejection probability $1-\{1-2\bPhi(s_k(\alpha))\}^k=\alpha$. Each of the remaining $d-k$ independent coordinates has a finite threshold, so $p_X(X_J-s_k(\alpha),s_k(\alpha))>\alpha$. By continuity, $p_X(X_J-r,r)>\alpha$ for some $r>s_k(\alpha)$, and $X_J-r$ belongs to the projection. This proves \eqref{eq:zoom-exact-failure} since $\Pp\{J\in[k]\}\to1$ and $\Pp\{\max_{j\leqslant k}Z_j-\min_{j\leqslant k}Z_j<4s_k(\alpha)\}>0$. When $k=1$, the same argument holds for every observation in dimension $d>1$, using the winning coordinate alone and the strictly positive reference tail probabilities of the other coordinates.
\end{proof}

For any $c>1$, set $t_d=\Pp_{\theta_{c,d}}\{J\notin[k]\}$. Then $t_d\to0$ and $\emult_{t_d}(\theta_{c,d})\leqslant k$. Parts (ii)--(vi) of \Cref{thm:block} show that each of the five comparison procedures extends beyond $[X_J-s_k(\alpha),X_J+s_k(\alpha)]$ with probability bounded away from zero as $d\to\infty$. Hence none of these procedures satisfies~\eqref{eqn:adapt_goal_block_example}, and hence none satisfies~\eqref{eq:adapt-goal}.

\subsection{Monotonicity}\label{app:monotonicity}
\begin{definition}[Monotonicity]\label{def:monotonicity}
A confidence interval $C$ is \emph{monotone} if, whenever $x,x'\in\R^d$ are in its domain and satisfy
\[
 J(x)=J(x')=j,\qquad x_j=x'_j,\qquad x_i\leqslant x'_i\quad\text{for all }i\ne j,
\]
we have $C(x)\subseteq C(x')$. We say that $C$ is \emph{weakly monotone} if, for all such $x,x'$, we have $\operatorname{Leb}(C(x))\leqslant\operatorname{Leb}(C(x'))$, where $\operatorname{Leb}$ denotes Lebesgue measure.
\end{definition}

\begin{proposition}\label{prop:monotonicity}
The Cumulative-Gap, simultaneous, LSI, and Zoom intervals are monotone. The equal-tailed conditional interval is weakly monotone, but may fail to be monotone. The Hybrid interval may fail to be weakly monotone.
\end{proposition}

\begin{proof}
Fix $x,x'$ as in \Cref{def:monotonicity}. For the Cumulative-Gap interval, $\mathsf{Gap}_m(x)\geqslant \mathsf{Gap}_m(x')$ for every $m$, so $\mh(x)\leqslant\mh(x')$ and hence $\Cgap(x)\subseteq\Cgap(x')$. The simultaneous interval remains unchanged, and the LSI radius cannot decrease since $\widehat\Gamma_\nu(x)\subseteq\widehat\Gamma_\nu(x')$. For Zoom, \eqref{eq:zoom-product} gives $p_x(t,r)\leqslant p_{x'}(t,r)$ for every $t,r$, so containment holds for the projections and hence for their interval hulls.

For conditional inference, fix the winning observation $x_j$ and let $g$ vary. At either endpoint $\mu$, with $u=x_j-\mu$, the ratio $\bPhi(u)/\bPhi(u-g)$ is constant, equal to $\alpha/2$ at the lower endpoint and $1-\alpha/2$ at the upper endpoint. Let $h(u)=\phi(u)/\bPhi(u)$ be the standard normal hazard function. Differentiating the endpoint equation gives
\[
 \frac{d\mu}{dg}=\frac{h(u-g)}{h(u)-h(u-g)}>0,
\]
since $h$ is strictly increasing. Moreover, $h'(u)=h(u)(h(u)-u)$ and
\[
 (\log h)''(u)=h'(u)-1=-\Var(Z\mid Z>u)<0,\qquad Z\sim N(0,1).
\]
Hence $h(u)/h(u-g)$ decreases strictly with $u$, so the endpoint derivative is larger for larger $u$. Since the lower endpoint has larger $u$, the interval width decreases strictly with $g$. This verifies weak monotonicity, since decreasing the non-winning observations while holding $x_j$ fixed can only increase $g$ or leave it unchanged. However, whenever $g$ increases strictly, the upper endpoint moves to the right, so the new interval is not contained in the original one. Thus monotonicity fails to hold.

For Hybrid inference, take $x=(0,-g,\ldots,-g)\in\R^d$ with $g>0$. By~\eqref{eq:hybrid-cdf}, $H_{g,s_d(\beta)}(v)\to0$ as $g\downarrow0$ for every fixed $v\in(-s_d(\beta),s_d(\beta))$. Both endpoint offsets therefore tend to $-s_d(\beta)$ as $g\downarrow0$. The interval has positive width for every $g>0$, so increasing $g$ from a sufficiently small positive value can increase the width. This violates weak monotonicity.
\end{proof}

\subsection{The Gaussianity assumption}\label{app:gaussian_assump}
In Section~\ref{sec:discussion}, we discussed the role of the Gaussianity assumption in our method: it is a key ingredient for calculating the thresholds that define our method, and therefore relaxing this assumption is an important challenge. In particular, in practice, the data $X\in\R^d$ may be given by a sample mean of $n$ observations, or by the fitted coefficient vector in a high-dimensional regression with sample size $n$. In both settings, a central limit theorem (CLT) result might imply that $X$ is approximately Gaussian in low dimensions ($d\ll n$) but may fail in high dimensions ($d\gg n$); developing a version of the method that is valid under approximately Gaussian data is therefore an important challenge.

Here we briefly compare to other methods, in terms of the extent to which they rely on the assumption of Gaussianity. Conditional selective inference \citep{lee2016} and Hybrid inference \citep{andrews2024} both have constructions that rely heavily on Gaussianity, similar to our method. Concretely, both methods use the conditional distribution of $X_j\mid X_{-j}$, which is given by a Gaussian distribution (and consequently, the conditional distribution $X_j\mid X_{-j}; J=j$, which conditions also on $j$ being the winner, is a truncated Gaussian distribution). In particular, this is challenging to extend beyond the Gaussian setting, particularly for the setting of regression (see \citet{panigrahi2023carving} for work in this area). In contrast, the Zoom and LSI methods \citep{zrnic2024,zrnic2025} rely on the distribution of $X$ in a different way: LSI assumes access to simultaneous tail bounds on the noise, i.e., to (bounds on) the probability $\Pp\{\max_{i\in[d]} |X_i-\theta_i|>v\}$, while Zoom assumes additional information, $\Pp\{ |X_i-\theta_i|>v_i\textnormal{ for any $i\in[d]$}\}$, where the thresholds $v_1,\dots,v_d$ may vary. These quantities require certain knowledge of the data distribution but may be bounded without assuming Gaussianity.

\section{Proofs of results for alternative inference targets}\label{app:maximum}
In this section we prove the results stated in Section~\ref{sec:discussion}, providing inference for the maximum mean $\theta^*=\max_i\theta_i$ and the maximizing index $j^*\in\argmax_i \theta_i$. 

\subsection{Proof of Proposition~\ref{prop:alternative_inference_targets}}
Fix any $j^*\in\argmax_i\theta_i$, and let $m=\emult_{\mathbf{u}}(\theta)$. Let $S\subseteq[d]$ consist of the indices of the $m$ largest means, with $j^*\in S$. By the definition of $m$ and~\eqref{eqn:b_m_satisfies__setup_for_theorem}, we have
\[
 \Pp_\theta\{J\notin S\}\leqslant u_m,
 \qquad
 \Pp_\theta\{\mh(X)<m\}\leqslant\sqrt{1-\alpha}-(1-\alpha)-u_m.
\]

\paragraph{Inference on the maximum mean.} First we prove the claim for inference on $\theta^* = \max_i \theta_i = \theta_{j^*}$.

For $d=1$, the result is immediate. If $d\geqslant 2$ and $m=1$, then $S=\{j^*\}$ and $\theta^*=\theta_{j^*}$. Appendix~\ref{app:coverage-proof-EM=1} shows that $\Pp_\theta\{J=j^*,\,\theta^*\in\Cgap(X)\}\geqslant1-\alpha$, which gives the desired result.

From this point on, then, we can assume $d\geqslant m\geqslant2$. Write $\delta_i=\theta^*-\theta_i$ for $i\in S$. By independence,
\[
 \Pp_\theta\left\{\left|\max_{i\in S}X_i-\theta^*\right|>s_m(\alpha)\right\}
 =1-\prod_{i\in S}\Phi(s_m(\alpha)+\delta_i)+\prod_{i\in S}\Phi(-s_m(\alpha)+\delta_i).
\]
Fix any $i\in S\setminus\{j^*\}$. As a function of $\delta_i\geqslant0$, the right-hand side above can be written as
\[
1-A\Phi(s_m(\alpha)+\delta_i)+B\Phi(-s_m(\alpha)+\delta_i),
\]
where
\[
A=\prod_{\ell\in S\setminus\{i\}}\Phi(s_m(\alpha)+\delta_\ell),
\qquad
B=\prod_{\ell\in S\setminus\{i\}}\Phi(-s_m(\alpha)+\delta_\ell).
\]
Its partial derivative with respect to $\delta_i$ is
\[
-A\phi(s_m(\alpha)+\delta_i)+B\phi(-s_m(\alpha)+\delta_i)
=\phi(s_m(\alpha)+\delta_i)(Be^{2s_m(\alpha)\delta_i}-A).
\]
Since $Be^{2s_m(\alpha)\delta_i}-A$ is increasing in $\delta_i$, the derivative can only change sign from negative to positive. Hence the supremum is attained at $\delta_i=0$ or in the limit $\delta_i\to+\infty$. Applying this argument to each $i\in S\setminus\{j^*\}$, it suffices to consider the case where $\delta_i=0$ for $k$ indices $i$ (i.e., $k$ means $\theta_i$ are equal to $\theta^*$), and the remaining $m-k$ values of $\delta_i$ tend to $+\infty$ (i.e., $m-k$ means $\theta_i$ tend to $-\infty$), for some $1\leqslant k\leqslant m$. Thus,
\[
\begin{aligned}
\Pp_\theta\left\{\left|\max_{i\in S}X_i-\theta^*\right|>s_m(\alpha)\right\}
&\leqslant \max_{1\leqslant k\leqslant m}
\left\{1-\Phi(s_m(\alpha))^k+\bPhi(s_m(\alpha))^k\right\}\\
&=1-\Phi(s_m(\alpha))^m+\bPhi(s_m(\alpha))^m\\
&\leqslant 1-\sqrt{1-\alpha},
\end{aligned}
\]
where the last two steps follow from \eqref{eq:ind-error-monotonicity} and \eqref{eq:ind-error-bound} respectively.

On the event $\{J\in S,\ \mh(X)\geqslant m\}$, we have $X_J=\max_{i\in S}X_i$ and $s_{\mh(X)}(\alpha)\geqslant s_m(\alpha)$. Consequently,
\[
\begin{aligned}
\Pp_\theta\{\theta^*\notin \Cgap(X)\}
&\leqslant \Pp_\theta\left\{\left|\max_{i\in S}X_i-\theta^*\right|>s_m(\alpha)\right\}
+\Pp_\theta\{J\notin S\}+\Pp_\theta\{\mh(X)<m\}\\
&\leqslant 1-\sqrt{1-\alpha}+\sqrt{1-\alpha}-(1-\alpha)=\alpha.
\end{aligned}
\]

\paragraph{Inference on the index.} Next we prove the claim for inference on $j^*$. If $m=1$, then since we must have $J\in\widehat{S}(X)$,
\[\Pp_\theta\{j^*\not\in\widehat{S}(X)\} \leqslant \Pp_\theta\{J\neq j^*\}\leqslant u_1<\alpha.\]

From this point on, we consider the case $m\geqslant 2$. On the event $\{J\in S,\mh(X)\geqslant m\}$, if $j^*\notin\widehat S(X)$, then $\mh(X)<d$ and $X_{j^*}\leqslant X_{(\mh(X)+1)}$. By~\eqref{eq:ind-gap}, \eqref{eq:stop} and the monotonicity of the thresholds,
\[
 \max_{i\in S}(X_i-X_{j^*})=X_J-X_{j^*}
 \geqslant\sqrt{2}b_{\mh(X)}
 \geqslant\sqrt{2}b_m.
\]
Write $Z=(X_i-\theta_i)_{i\in S}$, so that $Z\sim N(0,I_m)$. Since $\theta_i\leqslant\theta_{j^*}$ for all $i\in S$, on this event we have
\[
 Z_{(1)}-Z_{j^*}=\max_{i\in S}(Z_i-Z_{j^*})
 \geqslant\max_{i\in S}(X_i-X_{j^*})
 \geqslant\sqrt2 b_m.
\]
Consequently,
\begin{equation}\label{eq:optimal-index-noncoverage}
 \Pp_\theta\{j^*\notin\widehat S(X)\}
 \leqslant\sqrt{1-\alpha}-(1-\alpha)+\Pp\{Z_{(1)}-Z_{j^*}\geqslant\sqrt2 b_m\}.
\end{equation}

To bound the last probability, let $r=\emult_{\mathbf{u}}(0_m)$. Since each coordinate of $Z$ wins with probability $1/m$, we have $r/m\geqslant1-u_r>1/2$, and hence $2\leqslant r\leqslant m$.

If $Z_{j^*}\geqslant Z_{(r)}$ and $Z_{(1)}-Z_{j^*}\geqslant\sqrt2 b_m$, then
\[
 \mathsf{Gap}_{r-1}(Z)
 =\frac{Z_{(1)}-Z_{(r)}}{\sqrt2}
 \geqslant\frac{Z_{(1)}-Z_{j^*}}{\sqrt2}
 \geqslant b_m\geqslant b_{r-1},
\]
so $\mh(Z)<r$ by~\eqref{eq:stop}. Thus, by exchangeability and~\eqref{eqn:b_m_satisfies__setup_for_theorem} applied in dimension $m$ with all means zero and the same thresholds,
\[
\begin{aligned}
 \Pp\{Z_{(1)}-Z_{j^*}\geqslant\sqrt2 b_m\}
 &\leqslant\Pp\{Z_{j^*}<Z_{(r)}\}+\Pp\{\mh(Z)<r\}\\
 &\leqslant1-\frac{r}{m}+(\sqrt{1-\alpha}-(1-\alpha)-u_r)
 \leqslant\sqrt{1-\alpha}-(1-\alpha).
\end{aligned}
\]

Combining this bound with~\eqref{eq:optimal-index-noncoverage}, we obtain
\[
 \Pp_\theta\{j^*\notin\widehat S(X)\}
 \leqslant2\left(\sqrt{1-\alpha}-(1-\alpha)\right)
 =\alpha-\left(1-\sqrt{1-\alpha}\right)^2
 \leqslant\alpha.
\]

\end{document}